\documentclass[aps,pra,twocolumn,superscriptaddress,nofootinbib,longbibliography]{revtex4-2}

\usepackage{amsmath,amssymb,amsthm,bm}
\usepackage{mathrsfs}
\usepackage{graphicx}
\usepackage{flafter}
\usepackage{booktabs}
\usepackage[colorlinks=true,linkcolor=blue,citecolor=blue,urlcolor=blue]{hyperref}

\newtheorem{theorem}{Theorem}
\newtheorem{proposition}{Proposition}[section]
\newtheorem{lemma}[proposition]{Lemma}
\newtheorem{corollary}[proposition]{Corollary}
\theoremstyle{definition}
\newtheorem{definition}[proposition]{Definition}
\theoremstyle{remark}
\newtheorem{remark}[proposition]{Remark}
\newcommand{\Rel}{\operatorname{Re}}
\newcommand{\braket}[2]{\langle #1|#2\rangle}
\newcommand{\HA}{\mathcal H_A}
\newcommand{\HB}{\mathcal H_B}
\newcommand{\Vodd}{V_{\rm odd}}
\newcommand{\Tr}{\operatorname{tr}}
\newcommand{\Img}{\operatorname{Im}}
\newcommand{\ket}[1]{|#1\rangle}
\newcommand{\bra}[1]{\langle #1|}
\newcommand{\Neg}{\mathcal N}

\hypersetup{
  pdftitle={Quantum Undercurrents: Hidden Schmidt Circulation in Stationary States},
  pdfauthor={Qian-Rui Lee and Daw-Wei Wang},
  bookmarksnumbered=true,bookmarksopen=true,bookmarksopenlevel=1
}
\makeatletter
\newcommand{\ArxivTocLinks}{%
  \hypersetup{linktoc=all,linkcolor=blue}%
  \let\ArxivOriginalPageNumber\set@tocdim@pagenum
  \def\set@tocdim@pagenum##1##2{%
    \ArxivOriginalPageNumber##1{{\hypersetup{linkcolor=black}##2}}}%
}
\newcommand{\ArxivContents}{%
  \begingroup
    \global\let\ArxivSupplementEntries\@empty
    \ArxivTocLinks
    \def\l@f@section{\addpenalty{\@secpenalty}\addvspace{4.8pt plus .6pt}}%
    \let\ArxivSectionEntry\l@section
    \let\ArxivDetailEntry\l@subsection
    \let\l@subsection\@gobbletwo
    \let\l@subsubsection\@gobbletwo
    \phantomsection\label{nav:contents}%
    \tableofcontents
  \endgroup
}
\DeclareRobustCommand{\ArxivTocDetails}{\let\l@section\ArxivDetailEntry}
\DeclareRobustCommand{\ArxivTocSections}{\let\l@section\ArxivSectionEntry}
\newcommand{\ArxivSupplementEntries}{}
\def\ArxivSectionLevel{section}
\newcommand{\ArxivCollectSupplementLine}[4]{%
  \def\ArxivCurrentLevel{#1}%
  \ifx\ArxivCurrentLevel\ArxivSectionLevel
    \g@addto@macro\ArxivSupplementEntries{\contentsline{section}{#2}{#3}{#4}}%
  \fi
}
\DeclareRobustCommand{\ArxivTocSupplement}{\let\contentsline\ArxivCollectSupplementLine}
\DeclareRobustCommand{\ArxivTocRange}[2]{%
  \def\l@section##1##2{%
    \ArxivSectionEntry{##1}{\llap{\hyperref[#1]{\pageref*{#1}}--\hyperref[#2]{\pageref*{#2}}}}%
    \let\l@section\ArxivSectionEntry}%
}
\newcommand{\ArxivSupplementContents}{%
  \par\addvspace{6pt}%
  \noindent\makebox[\linewidth][c]{%
    \begin{minipage}{.72\linewidth}
      \ArxivTocLinks
      {\centering\normalfont\small\bfseries CONTENTS\par}%
      \smallskip
      \def\l@f@section{\addvspace{1pt}}%
      \toc@pre
      \ArxivSupplementEntries
      \smallskip
      {\raggedleft\footnotesize\hyperref[nav:contents]{Back to main contents}\par}%
    \end{minipage}}%
  \par%
}
\newcommand{\ArxivAppendixLevels}{%
  \def\toclevel@section{2}%
  \def\toclevel@subsection{3}%
  \def\toclevel@subsubsection{4}%
  \hypersetup{bookmarksdepth=4}%
}
\newcommand{\ArxivDisplaySpacing}{%
  \setlength{\abovedisplayskip}{9pt plus 2pt minus 4pt}%
  \setlength{\belowdisplayskip}{9pt plus 2pt minus 4pt}%
}
\newcommand{\ArxivSupplementHeading}{%
  \begingroup
    \def\toclevel@section{0}%
    \addcontentsline{toc}{section}{\protect\numberline{}Supplemental Material}%
  \endgroup
}
\makeatother

\begin{document}

\title{Quantum Undercurrents: Hidden Schmidt Circulation in Stationary States}

\author{Qian-Rui Lee}
\thanks{\href{mailto:liqianrui369@gmail.com}{liqianrui369@gmail.com}\quad\href{https://orcid.org/0009-0009-2250-2419}{ORCID 0009-0009-2250-2419}}
\affiliation{Department of Physics, National Tsing Hua University, Hsinchu 30013, Taiwan}
\author{Daw-Wei Wang}
\affiliation{Department of Physics, National Tsing Hua University, Hsinchu 30013, Taiwan}
\affiliation{Center for Theory and Computation, National Tsing Hua University, Hsinchu 30013, Taiwan}
\affiliation{Center for Quantum Technology, National Tsing Hua University, Hsinchu 30013, Taiwan}

\date{December 17, 2026}

\begin{abstract}
A local phase flip can reveal probability currents hidden from both marginals of a stationary bipartite state. In finite dimensions, these quantum undercurrents circulate among a reduced state's full eigenspaces (blocks) without changing their populations. At the instant we flip one block, neither marginal changes. We then monitor another fixed block under the original Hamiltonian. Multiplying its initial population slope by $\hbar/2$ gives its pre-flip current into the flipped block. A nonzero slope certifies both a quantum undercurrent and discord on the measured subsystem. Even at fixed Hamiltonian, marginals, and nonzero discord on that subsystem, the same test yields opposite slopes for two separable stationary states and zero for a third. Full dephasing in the measured marginal's eigenbasis maps all three to one stationary state with unchanged marginals. The current magnitude and interaction strength give lower bounds on interblock coherence and pure-state entanglement entropy. For two distinguishable particles on a translation-invariant triangle, the ordering of three distinct interaction energies fixes the direction of Gibbs-state momentum circulation in every total-momentum sector at any finite positive temperature. Joint position snapshots and calibrated energies for each relative displacement yield the circulation summed over sectors. At zero hopping, a classical site mixture carries momentum circulation within one block but no undercurrent. When independent measurements resolve three distinct single-particle momentum probabilities, the snapshots reveal a quantum undercurrent and its direction.
\end{abstract}
\maketitle
\ArxivContents
\begingroup

\section{Introduction}\label{sec:intro}

In a stationary bipartite system, every fixed local measurement has time-independent outcome probabilities. In finite dimensions, each distinct eigenvalue of a reduced density matrix selects a full eigenspace, which we call a block. A current could circulate from block 1 to 2 to 3 and back to 1, with inflow balancing outflow at each block. Reversing the cycle would preserve all three probabilities. We call such balanced circulation a quantum undercurrent. Given the joint Hamiltonian $H$ and both reduced states $\rho_A$ and $\rho_B$, can we tell whether probability flows between two specified blocks of $A$ and, if so, in which direction?

\phantomsection\label{par:intro-projector}The same Hamiltonian and marginals can support opposite currents. We use the Hamiltonian projector current of Bacciagaluppi and Dickson~\cite{BacciagaluppiDickson1997} (Appendix~\ref{app:projector-correspondence}). Related currents enter Bell-type and modal dynamics~\cite{Durr2005,Hollowood2014}. The full eigenspaces of $\rho_A$ fix the projectors even at degeneracy. In Fig.~\ref{fig:1}, two stationary pure states are complex conjugates in a product basis in which $H$ is real. Conjugation reverses every current, while tracing out either qutrit erases the relative phases that distinguish the states. Even the presence of a current can be hidden. We construct three separable stationary states with a common Hamiltonian, identical marginals, and equal nonzero quantum discord~\cite{OllivierZurek2002,Modi2012} for measurements on $A$. In one state, the probability current between blocks 1 and 2 of $A$ vanishes. In another, probability flows from block 2 to block 1, and in the third it flows from block 1 to block 2 at the same rate. Even when $H$ is known, the marginals $\rho_A$ and $\rho_B$ cannot distinguish these possibilities. We call this limitation \emph{marginal blindness}.

\begin{figure*}[t]
\centering
\includegraphics[width=\textwidth]{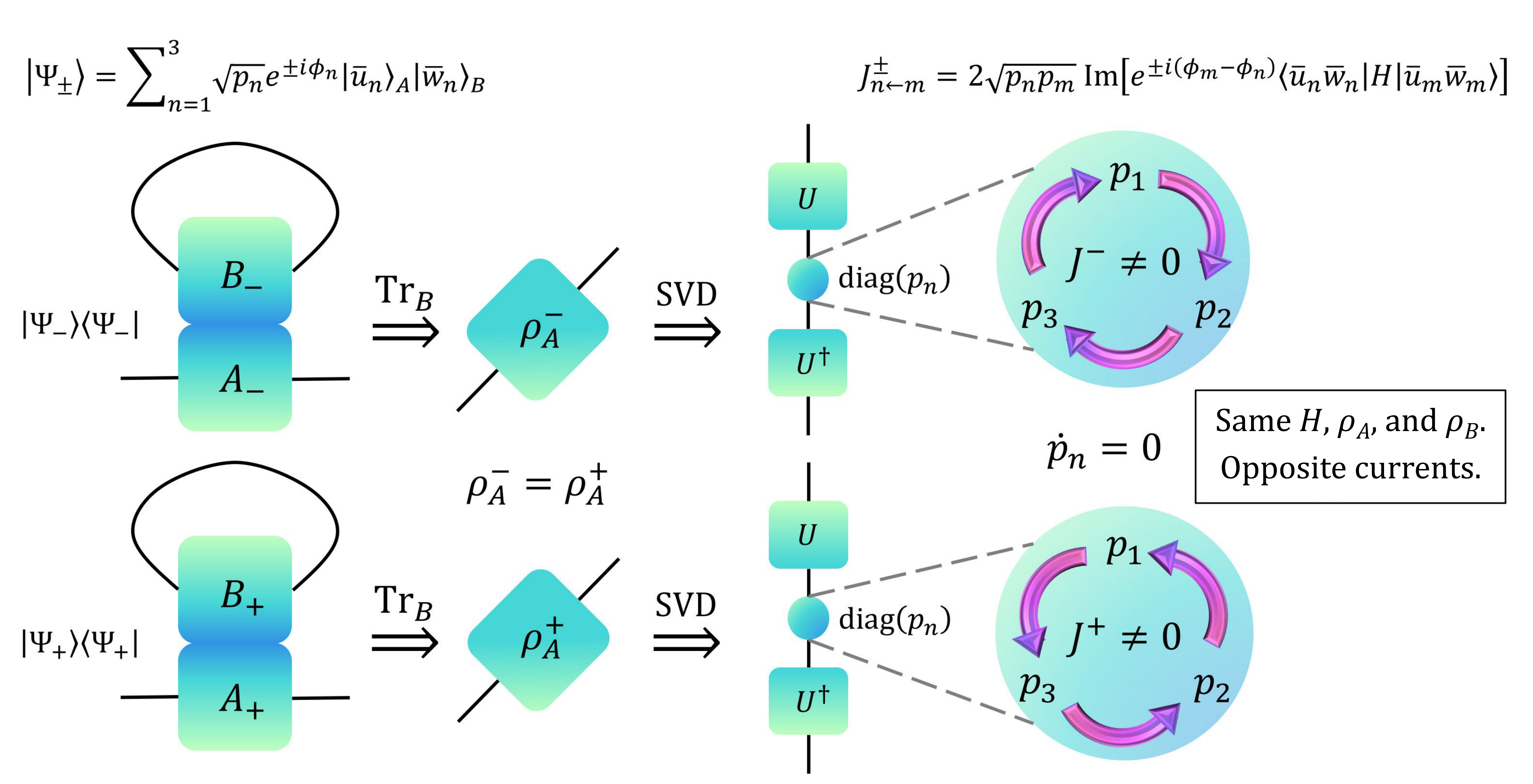}
\caption{Opposite stationary currents at the same Hamiltonian and marginals. Upper and lower rows show the conjugate dark pair of Sec.~\ref{sec:internal}. Tracing over $B$ gives the same $\rho_A$ in both rows. The singular values of this positive operator are the probabilities $p_n$. Their square roots are the Schmidt amplitudes. The $B$ marginals also coincide. Phases $\pm\phi_n$ refer to a common paired basis. Dashed lines match the weights. Arrows give the current directions obtained from the joint state and $H$. In each channel inflow equals outflow.}
\label{fig:1}
\end{figure*}

Can we distinguish these three cases by perturbing $A$ and following its evolution? Gessner and Breuer~\cite{Gessner2011,Gessner2013} proposed detecting discord by comparing how reduced states evolve with and without prior local dephasing. Full~dephasing in the eigenbasis of $\rho_A$ removes the coherences that distinguish our three states. It maps them to a common stationary joint state with the original marginals. The reduced states with and without dephasing thus coincide at every delay. In a separate test, we flip the phase of block 1 in each original state. This reverses the sign of each coherence linking block 1 to the others without changing its magnitude. Under $H$, the probability of block 2 has zero initial slope in one case, rises in another, and falls in the third (Table~\ref{tab:matched-states}).

\phantomsection\label{par:intro-dephasing}An initial rise reveals that probability had been flowing from block 2 to block 1. Before the pulse, block 2 receives as much probability from block 3 as it sends to block 1 [Fig.~\ref{fig:dark-readout}(a)]. Flipping block 1 reverses the flow from 2 to 1, so both currents now enter block 2. More generally, we flip block $\alpha$ and monitor a different block $\beta$ defined before the pulse. For a stationary input, the initial slope of the monitored probability is $2J_{\alpha\leftarrow\beta}/\hbar$, where $J_{\alpha\leftarrow\beta}$ is the pre-flip current from $\beta$ to $\alpha$ (Proposition~\ref{prop:kick}). A nonzero slope reveals a quantum undercurrent and certifies discord on $A$. Full dephasing across all blocks gives zero initial slope. Dephasing only between $\alpha$ and its complement gives an equal mixture of the original and flipped states~\cite{Johansen2007} and hence half the phase-flip slope (Appendix~\ref{app:kick-comparison}).

Earlier work quantified the effect of local unitaries on the joint state at fixed marginals~\cite{Gharibian2009} and related the response of a driven qubit to geometric discord~\cite{Giampaolo2013}. For the conjugate pair in Fig.~\ref{fig:1}, flipping block 1 changes both joint states by the same Hilbert--Schmidt distance, yet the initial slopes for block 2 have opposite signs. For this observable, the flip is equivalent to a Hamiltonian quench (Sec.~\ref{sec:kick}\,A). Related proposals infer equilibrium lattice currents from density changes after a quench~\cite{Killi2012,KilliTrotzky2012}.

Experiments have measured photon circulation in a three-qubit ring~\cite{Roushan2017} and currents on individual optical-lattice bonds~\cite{Impertro2024}. In a two-species ring after an interaction quench, Morales-Molina \textit{et al.}~\cite{MoralesMolina2012} related one species' particle current to interspecies entanglement through its site coherence. These currents describe transport between sites. On a ring, interactions can couple different momentum modes, allowing probability to circulate among them even in a stationary state. When does this circulation constitute a quantum undercurrent? We study two distinguishable particles on a translation-invariant triangle with a distinct interaction energy for each relative displacement. We prove that the ordering of these three energies fixes a common direction of Gibbs-state momentum circulation across all total-momentum sectors at any finite positive temperature [Eq.~\eqref{eq:thermal-exact}].

A joint position snapshot gives the relative displacement of each observed pair. The calibrated interaction energies assign a weight to each displacement. The mean weight gives the circulation around the stationary momentum cycle [Eq.~\eqref{eq:snapshot}]. Translation symmetry makes each marginal diagonal in momentum, so modes with equal probabilities belong to the same block. For example, when neither particle can hop, the Gibbs state is a classical mixture of site pairs whose probabilities depend only on their relative displacement. At any fixed displacement, each particle is equally likely to occupy any of the three sites. Each marginal therefore equals $\mathbf{1}_3/3$, and all three momentum modes belong to a single block. The nonzero momentum circulation lies entirely within this block, so there is no quantum undercurrent. If independent measurements resolve three distinct momentum probabilities, each mode spans a complete block and the same position readout gives a signed quantum undercurrent.

\section{Stationary currents at fixed marginals}\label{sec:internal}

How can we assign a direction to a \emph{quantum undercurrent} when every marginal block has constant probability? The simplest case is a pure state. Its Schmidt weights give the channel probabilities, and their rates of change tell us how the currents between channels balance.

Consider a finite-dimensional system $\mathcal H_A\otimes\mathcal H_B$ with Hamiltonian $H$, and set $\hbar=1$. The joint state $\rho$ has marginals $\rho_A=\Tr_B\rho$ and $\rho_B=\Tr_A\rho$. For a pure state $\rho=|\Psi\rangle\langle\Psi|$ with distinct nonzero Schmidt weights $p_n$, write

\begin{equation}
|\Psi\rangle=\sum_n\sqrt{p_n}\,|u_n\rangle_A|w_n\rangle_B .
\label{eq:schmidt}
\end{equation}

Here $p_n$ is the probability of finding $A$ in $|u_n\rangle$. Its rate of change follows from $\dot\rho=-i[H,\rho]$. Projecting onto $\Pi_n=|u_n\rangle\langle u_n|\otimes\mathbf 1_B$ gives $\dot p_n=2\Img\langle\Psi|\Pi_n H|\Psi\rangle$. The derivative of the local eigenprojector has only off-diagonal blocks between its subspace and its complement, so its trace against $\rho_A$ vanishes. Inserting Eq.~\eqref{eq:schmidt} gives

\begin{equation}
\begin{aligned}
\dot p_n &= \sum_m J_{n\leftarrow m},\\
J_{n\leftarrow m}
 &=2\sqrt{p_np_m}\,\Img
 \langle u_nw_n|H|u_mw_m\rangle .
\end{aligned}
\label{eq:channel}
\end{equation}

A positive $J_{n\leftarrow m}$ means that probability flows from channel $m$ into channel $n$. The weights determine the prefactor in Eq.~\eqref{eq:channel}. To see where the sign comes from, fix the phases of the local basis vectors $|\bar u_n\rangle$ and $|\bar w_n\rangle$ and write the joint-state phases explicitly.

\begin{equation*}
\begin{aligned}
|\Psi\rangle
 &=\sum_n\sqrt{p_n}\,e^{i\theta_n}|\bar u_n\rangle_A|\bar w_n\rangle_B,\\
\bar h_{nm}
 &=\langle\bar u_n\bar w_n|H|\bar u_m\bar w_m\rangle,\\
J_{n\leftarrow m}
 &=2\sqrt{p_np_m}\,\Img
 \!\left[e^{i(\theta_m-\theta_n)}\bar h_{nm}\right].
\end{aligned}
\end{equation*}

Absorbing $e^{i\theta_n}$ into $|w_n\rangle=e^{i\theta_n}|\bar w_n\rangle$ and taking $|u_n\rangle=|\bar u_n\rangle$ recovers Eq.~\eqref{eq:schmidt} with nonnegative coefficients and leaves the current unchanged. Figure~\ref{fig:1} compares two different preparations in the \emph{same} paired basis. There $\bar h_{nm}$ is real, so changing the phases from $+\phi_n$ to $-\phi_n$ reverses every current while leaving both marginals unchanged.

For a mixed state or a marginal with repeated eigenvalues, we can still ask how much probability flows between two eigenspaces of $A$. Write $\rho_A=\sum_\alpha p_\alpha P_\alpha$, where $P_\alpha$ projects onto the full eigenspace of the distinct eigenvalue $p_\alpha$. This eigenspace is block $\alpha$. With $\Pi_\alpha=P_\alpha\otimes\mathbf 1_B$, the current from block $\beta$ to block $\alpha$ is

\begin{equation}
J_{\alpha\leftarrow\beta}
 =2\Img\Tr(\rho\,\Pi_\alpha H\Pi_\beta).
\label{eq:J}
\end{equation}

This pair of blocks is an \emph{edge}. Exchanging source and destination reverses the sign of its current. Rotating the basis within either block leaves the current unchanged. If block $\alpha$ has dimension $d_\alpha$, its total probability is $q_\alpha=\Tr(\rho\Pi_\alpha)=d_\alpha p_\alpha$. Adding the currents into this block gives

\begin{equation}
\dot q_\alpha=\sum_\beta J_{\alpha\leftarrow\beta}.
\label{eq:continuity}
\end{equation}

In a stationary state, $[H,\rho]=0$, so the left-hand side of Eq.~\eqref{eq:continuity} vanishes for every block. At each block the total inflow therefore equals the total outflow. With just two occupied blocks there is only one current to balance, so it must vanish. With three, probability can flow from 1 to 2, from 2 to 3, and from 3 back to 1 at the same rate. More generally, any nonzero stationary block current belongs to a cycle through at least three occupied blocks. This balanced circulation between complete marginal eigenspaces is the \emph{quantum undercurrent}. Such a circulation contributes zero to the rate of any differentiable function of the marginal spectrum at fixed multiplicities. The subsystem entropy $S(\rho_A)=-\Tr(\rho_A\ln\rho_A)$, with natural logarithms, is one example (Appendix~\ref{app:cycles}).

In a Gibbs state on the triangle at weak flux (Sec.~\ref{sec:converse}), two of the three eigenvalues of $\rho_A$ differ by only $1.13\times10^{-8}$. The signed currents from the corresponding blocks into the third block are approximately $-0.1587t$ and $+0.1587t$, where $t$ is the hopping scale. At zero added flux the pair forms a single block. The net current into the remaining block vanishes at both settings, so identifying the quantum undercurrent at weak flux requires resolving the small splitting. More generally, we can compare the net current into the same well-separated block across stationary preparations by using the projector onto the entire pair in Eq.~\eqref{eq:J}. As long as the pair remains isolated from the rest of the spectrum, this projector varies continuously through degeneracy, so the net current varies continuously with the joint state and the Hamiltonian.

If a block splits during time evolution, Eq.~\eqref{eq:continuity} gives the rate of change of the total probability of all the levels that emerge from it. Only currents between this group and the remaining blocks contribute to that rate. For a block of fixed multiplicity, $\dot p_\alpha=\dot q_\alpha/d_\alpha$. A zero-weight block carries no current. For a pure state, the paired Schmidt blocks of $A$ and $B$ give identical currents. For a mixed state the two subsystems can give different currents.

What selects the current in Eq.~\eqref{eq:J}? Equation~\eqref{eq:continuity} alone would allow us to add any circulation with zero net flow at every block~\cite{GambettaWiseman2004}. Equation~\eqref{eq:J} specifies the Hamiltonian projector current~\cite{BacciagaluppiDickson1997,Durr2005} for the complete marginal blocks. Only the interaction $H_{AB}$ in $H=H_A\otimes\mathbf 1_B+\mathbf 1_A\otimes H_B+H_{AB}$ contributes (Proposition~\ref{app:prop:local}). When the local spectral projectors vary smoothly, their motion contributes zero to the current between each pair (Appendix~\ref{app:projector-correspondence}). Section~\ref{sec:kick} shows how to read out one component of the undercurrent. Flip the phase of block $\alpha$ in a stationary state, then monitor the probability of a different original block $\beta$ under the same Hamiltonian. Its initial slope is $2J_{\alpha\leftarrow\beta}$, twice the pre-flip current from the monitored block into the flipped block.

Equation~\eqref{eq:J} shows how two stationary states can have identical marginals and opposite currents. Let $\rho$ be stationary under $H$, and suppose a product antiunitary $\Theta=\Theta_A\otimes\Theta_B$ preserves $H$, with each local factor preserving its own marginal. Then $\rho'=\Theta\rho\Theta^{-1}$ is stationary under the same Hamiltonian and has the same marginal blocks. On each edge, the transformation complex conjugates the trace in Eq.~\eqref{eq:J}, reversing its imaginary part. Thus

\begin{equation*}
J_{\alpha\leftarrow\beta}[\rho']=-J_{\alpha\leftarrow\beta}[\rho].
\end{equation*}

The sign of any nonzero block current distinguishes $\rho$ from $\rho'$, even though the two states have identical marginals.

\phantomsection\label{par:energy-degeneracy}Under these symmetry conditions, a pure energy eigenstate can carry an undercurrent only if its energy is degenerate (Corollary~\ref{app:cor:pure}). If every energy is nondegenerate, $\Theta$ preserves each energy projector and hence every stationary mixture of them. In that case Eq.~\eqref{eq:J} gives zero current between every pair of blocks.

\emph{A minimal stationary pair.} Two qutrits have local levels $a=1,2,3$. The paired states $|aa\rangle=|a\rangle_A|a\rangle_B$ span $\mathcal H_{\mathrm{pair}}$ inside their nine-dimensional joint space. Define

\begin{equation}
\begin{gathered}
\mathbf v=(1,2,3)^T/\sqrt{14},\qquad |V\rangle=\sum_{a=1}^3v_a|aa\rangle,\\
H=\Delta|V\rangle\langle V|,\qquad \Delta>0.
\end{gathered}
\label{eq:dark-H}
\end{equation}

Its matrix on $\mathcal H_{\mathrm{pair}}$ is $h=\Delta\mathbf v\mathbf v^T$, with $h_{ab}=\langle aa|H|bb\rangle=\Delta v_av_b$; $H$ vanishes on the orthogonal complement. Bold symbols denote coordinate vectors, their indexed components are scalars, and kets denote physical states.

Choose real orthonormal vectors $\mathbf x,\mathbf y\perp\mathbf v$ with $\mathbf x\times\mathbf y=\mathbf v$. The two coefficient vectors and their paired states are

\begin{equation}
\begin{aligned}
\mathbf c_\pm&=(\mathbf x\pm i\mathbf y)/\sqrt2,\\
c_{\pm,a}&\equiv(\mathbf c_\pm)_a=(x_a\pm iy_a)/\sqrt2,\\
|\Psi_\pm\rangle&=\sum_{a=1}^3c_{\pm,a}|aa\rangle.
\end{aligned}
\label{eq:dark-states}
\end{equation}

Thus $c_{\pm,a}$ is the complex probability amplitude of $|aa\rangle$, whereas $\sqrt{p_a}=|c_{\pm,a}|$ is its nonnegative Schmidt coefficient. Since $\mathbf v^T\mathbf c_\pm=0$, both states obey $H|\Psi_\pm\rangle=0$. They are orthogonal dark states spanning the two-dimensional zero-energy subspace within $\mathcal H_{\mathrm{pair}}$. Completeness of the real frame gives $x_a^2+y_a^2=1-v_a^2$, and hence

\begin{equation}
\begin{gathered}
p_a=|c_{\pm,a}|^2=\frac{1-v_a^2}{2},\\
(p_1,p_2,p_3)=\frac{(13,10,5)}{28}.
\end{gathered}
\label{eq:dark-weights}
\end{equation}

Both marginal density matrices are diagonal with these entries in their respective fixed local bases, for either sign.

In this fixed paired basis, the current retains the phases of the coefficients:

\begin{equation}
J_{a\leftarrow b}^{\pm}
=2\Img\!\left(c_{\pm,a}^*h_{ab}c_{\pm,b}\right).
\label{eq:dark-current}
\end{equation}

The real coupling $h_{ab}$ multiplies a generally complex joint coherence. In the positive-coefficient Schmidt convention of Eq.~\eqref{eq:channel}, the same phases enter the Schmidt vectors and their Hamiltonian matrix elements. With the chosen orientation,

\begin{equation}
J_{1\leftarrow2}^{\pm}=J_{2\leftarrow3}^{\pm}=J_{3\leftarrow1}^{\pm}
=\pm\frac{3\Delta}{7\sqrt{14}}.
\label{eq:dark-cycle}
\end{equation}

All three weights are distinct. Each spectral block has zero net current, and complex conjugation reverses every edge (Fig.~\ref{fig:1}).

\phantomsection\label{par:marginal-info}

On the paired subspace, the isometry $|aa\rangle\mapsto|a\rangle$ gives a single particle with real hoppings $\Delta v_a v_b$ and preserves the edge currents and the ideal post-flip trajectory. The particle's sites specify its three channels. For the qutrit pair, the nondegenerate marginal spectrum selects the channels, and the single particle's coherence between sites $a$ and $b$ becomes the joint matrix element $\langle aa|\rho|bb\rangle$. For $a\ne b$ this term disappears on tracing out either qutrit. The two preparations therefore give identical statistics on either qutrit alone. Distinguishing the orthogonal pair by local measurements and classical communication~\cite{Walgate2000} uses correlations between the two outcomes. Any convex mixture of the pair has the same $(H,\rho_A,\rho_B)$, while its current varies linearly between the opposite values in Eq.~\eqref{eq:dark-cycle}. Testing this bipartite statement requires the marginal checks of Sec.~\ref{sec:chip}.

At Schmidt rank $r$ with nondegenerate occupied weights, fixed marginals allow $r-1$ relative phases~\cite{Modi2018}. Here the degenerate dark eigenspace supplies two such choices that are stationary under the same real $H$.

Can the two stationary states still carry opposite quantum undercurrents if enough white noise is added to make them separable? Mix each dark state with the same maximally mixed state, retaining a fraction $\eta$ of the original preparation.

\begin{equation}
\rho_\eta^\pm=(1-\eta)\mathbf 1_9/9+\eta|\Psi_\pm\rangle\langle\Psi_\pm|,
\qquad 0\le\eta\le1.
\label{eq:noisy-dark}
\end{equation}

Both mixtures are stationary under $H$ because the identity and each dark-state projector commute with it. For either sign, the reduced state on each side is

\begin{equation*}
\rho_{A,\eta}^{\pm}=\rho_{B,\eta}^{\pm}
=\frac{1-\eta}{3}\mathbf 1_3
+\frac{\eta}{28}\operatorname{diag}(13,10,5).
\end{equation*}

For every $\eta>0$, the three marginal weights remain distinct. The white-noise term contributes no current between the blocks, so each directed current in Eq.~\eqref{eq:dark-cycle} is multiplied by $\eta$ and equals $\pm3\eta\Delta/(7\sqrt{14})$. At $\eta=0$ the two preparations coincide, each marginal has a single block, and the undercurrent vanishes. The exact white-noise separability criterion~\cite{VidalTarrach1999} gives the threshold for this family (Appendix~\ref{app:noisy-dark}),

\begin{equation*}
\eta_{\mathrm{sep}}=\frac{1}{1+9\sqrt{130}/28}\simeq 0.214369.
\end{equation*}

Throughout $0<\eta\le\eta_{\mathrm{sep}}$, the two joint states are mixed and separable. They have identical mixed marginals on both sides, yet their quantum undercurrents circulate in opposite directions. In the common paired basis, the sign of the current from $b$ to $a$ is set by the imaginary part of $\langle bb|\rho_\eta^\pm|aa\rangle$ weighted by the real coupling $h_{ab}$.

\subsection{Correlation, imaginarity and edge currents}\label{sec:correlation-edges}
\phantomsection\label{par:correlations}

What does a quantum undercurrent reveal about correlations if even a separable state can carry one? Consider the current from block $\beta$ to block $\alpha$ of subsystem $A$. By Eq.~\eqref{eq:J}, this current vanishes if the joint state has no coherence between the two blocks, $\Pi_\beta\rho\Pi_\alpha=0$. A nonzero current therefore requires coherence between distinct eigenspaces of $\rho_A$, so $[\rho,\rho_A\otimes\mathbf 1_B]\ne0$~\cite{RodriguezRosario2011}. Every state with zero discord for measurements on $A$~\cite{OllivierZurek2002} commutes with $\rho_A\otimes\mathbf 1_B$~\cite{Modi2012}. A nonzero block current therefore certifies that the discord optimized over measurements on $A$ is positive, even for the separable pair in Eq.~\eqref{eq:noisy-dark} (Appendix~\ref{app:correlations}).

To quantify the correlations associated with this coherence, consider measuring which block $A$ occupies and discarding the outcome. The resulting state $\mathcal D_A(\rho)=\sum_\alpha\Pi_\alpha\rho\Pi_\alpha$ retains the coherence within each block and removes the coherence between blocks. The marginal $\rho_A$ is already block diagonal, so dephasing leaves it unchanged. Averaging over the outcomes of this local measurement on $A$ also leaves $\rho_B$ unchanged. It follows from $I(A{:}B)_\rho=S(\rho_A)+S(\rho_B)-S(\rho)$ that the increase in joint entropy equals the loss of mutual information. In nats, this loss is

\begin{equation}
\begin{aligned}
C_{\mathrm{spec}}(\rho)
&=S(\mathcal D_A\rho)-S(\rho)\\
&=I(A{:}B)_\rho-I(A{:}B)_{\mathcal D_A\rho}.
\end{aligned}
\label{eq:cspec}
\end{equation}

The magnitude of a single block current and the coupling between its endpoints give a lower bound on this loss. Let $g_{\alpha\beta}=\|\Pi_\alpha H_{AB}\Pi_\beta\|_\infty$, where the operator norm $\|X\|_\infty$ is the largest singular value of $X$. Thus $g_{\alpha\beta}$ is the largest magnitude of an interaction matrix element between normalized joint states in blocks $\beta$ and $\alpha$. An uncoupled pair carries zero current. For any finite-dimensional bipartite state and any pair with $g_{\alpha\beta}>0$,

\begin{equation}
I(A{:}B)_\rho\ge C_{\mathrm{spec}}(\rho)
\ge\frac{|J_{\alpha\leftarrow\beta}|^2}{2g_{\alpha\beta}^2}.
\label{eq:correlation-bound}
\end{equation}

The same lower bound applies to the total mutual information before dephasing. When $\rho_A$ is nondegenerate, the loss $C_{\mathrm{spec}}$ equals the diagonal discord on $A$~\cite{Liu2019}. In the two-qutrit example, taking $H_{AB}=H$ in Eq.~\eqref{eq:dark-H} gives $g_{12}=|h_{12}|=\Delta/7$. The two states in Eq.~\eqref{eq:noisy-dark} then give the same lower bound, $9\eta^2/28$ nats for $\eta>0$, while the sign of $J_{1\leftarrow2}$ distinguishes their opposite undercurrents. If several currents are known, the largest of their individual lower bounds applies. Replacing $g_{\alpha\beta}$ by $\|H_{AB}\|_\infty$ gives a bound using the overall interaction strength. Appendix~\ref{app:correlations} derives Eq.~\eqref{eq:correlation-bound} from relative entropy and Pinsker's inequality~\cite{Hiai1981}.

What more can the current tell us if the joint state is pure? For $\rho=|\Psi\rangle\langle\Psi|$, the linear entropy $1-\Tr\rho_A^2$ measures entanglement across $A$ and $B$. The component $|\psi_\alpha\rangle=\Pi_\alpha|\Psi\rangle$ has squared norm $q_\alpha$, the probability of the entire block. Cauchy--Schwarz gives $|J_{\alpha\leftarrow\beta}|\le 2\|H_{AB}\|_\infty\sqrt{q_\alpha q_\beta}$. We square this inequality and sum over each pair once. Using $\sum_\alpha q_\alpha=1$ and $\sum_\alpha q_\alpha^2\ge\Tr\rho_A^2$, we obtain for $\|H_{AB}\|_\infty>0$

\begin{equation}
1-\Tr\rho_A^2
\ge
\frac{\sum_{\alpha<\beta}J_{\alpha\leftarrow\beta}^{\,2}}
     {2\|H_{AB}\|_\infty^2}.
\label{eq:purity}
\end{equation}

This bound also holds for degenerate marginal weights. A single nonzero block current gives a positive lower bound on the entanglement of a pure state. Writing the right-hand side of Eq.~\eqref{eq:purity} as $L_J$, the entanglement entropy obeys $S(\rho_A)\ge-\ln(1-L_J)$ (Appendix~\ref{app:purebound}). Both Eqs.~\eqref{eq:correlation-bound} and~\eqref{eq:purity} hold for any separation of $H$ into local terms and an interaction. Local terms contribute zero to the current, so a decomposition with a smaller coupling norm gives a stronger bound for the same observed current.

The separable pair in Eq.~\eqref{eq:noisy-dark} shows that fixing the Hamiltonian and both marginals can leave the direction of a quantum undercurrent undetermined. If we also fix the imaginarity of the joint state, can we tell whether any probability flows between two specified blocks at all?

To connect imaginarity to the current, consider how the current transforms under conjugation. Let $\Theta=\Theta_A\otimes\Theta_B$ be a product antiunitary that preserves $H$, and suppose $\Theta_A$ preserves $\rho_A$. The transformed state $\rho'=\Theta\rho\Theta^{-1}$ then has the same blocks on $A$, and Eq.~\eqref{eq:J} gives opposite currents for $\rho$ and $\rho'$ between each pair of these blocks. Only the $A$ marginal fixes these projectors, so $\rho_B$ may change under the transformation. If $\rho'=\rho$, each current must vanish. More generally, the trace distance between the two joint states,

\begin{equation*}
I_\Theta(\rho)=\tfrac12\|\rho-\Theta\rho\Theta^{-1}\|_1,
\end{equation*}

quantifies the asymmetry under $\Theta$. Here $\|X\|_1=\Tr\sqrt{X^\dagger X}$ is the trace norm, the sum of the singular values of $X$. For complex conjugation $\mathscr K$ in a fixed product basis, $I_{\mathscr K}(\rho)=\tfrac12\|\rho-\rho^*\|_1$ is the trace-norm measure of imaginarity in that basis~\cite{WuPRA2021,HickeyGour2018}.

\phantomsection\label{par:asymmetry-bound}For each pair of blocks, Appendix~\ref{app:matched-states} relates this asymmetry to the current through the coupling strength $g_{\alpha\beta}$ introduced with Eq.~\eqref{eq:correlation-bound},

\begin{equation*}
|J_{\alpha\leftarrow\beta}|\le g_{\alpha\beta}\,I_\Theta(\rho).
\end{equation*}

A measured nonzero current and an upper bound on the coupling thus give a lower bound on the asymmetry. Conversely, a specified nonzero imaginarity gives an upper limit on the current magnitude when $H$ and $\rho_A$ are real in the chosen bases. Within that limit, the current can vanish or flow in either direction.

Table~\ref{tab:matched-states} realizes all three possibilities for the current from block 2 to block 1 of $A$. We construct three separable stationary states of the Hamiltonian in Eq.~\eqref{eq:dark-H} from the common diagonal state
\[
\rho_0=\frac{0.94}{9}\mathbf1_9+0.04|13\rangle\langle13|+0.02|21\rangle\langle21|.
\]
The extra populations on the zero-energy states $|13\rangle$ and $|21\rangle$ give the three levels of $A$ distinct probabilities, so each level spans a complete block.

For each row, we increase the statistical weight of one zero-energy state by $0.02$ and decrease that of its complex conjugate by the same amount. In table order, the states that gain weight are $(|12\rangle+i|23\rangle)/\sqrt{2}$, $|\Psi_+\rangle$, and $|\Psi_-\rangle$, with the last two defined in Eq.~\eqref{eq:dark-states}.

The two states in each pair are orthogonal and have equal weights $0.94/9$ in $\rho_0$, so all three preparations have the same spectrum. Each redistribution adds an imaginary coherence of the same strength and leaves both marginals unchanged. Dephasing between the blocks of $A$ restores $\rho_0$ in every case. The three states therefore have the same imaginarity, mutual information, and dephasing entropy gain $C_{\mathrm{spec}}$ (Appendix~\ref{app:matched-states}).

Which of these coherences contributes to the current from block 2 to block 1? Across these blocks, $H$ couples only $|11\rangle$ to $|22\rangle$. The coupling is real, $h_{12}=\langle11|H|22\rangle=\Delta/7$, so Eq.~\eqref{eq:J} reduces to

\begin{equation*}
J_{1\leftarrow2}=\frac{2\Delta}{7}\Img\langle22|\rho|11\rangle .
\end{equation*}

In the first preparation, the imaginary coherence connects $|12\rangle$ to $|23\rangle$. These states belong to blocks 1 and 2 of $A$, respectively, but their Hamiltonian matrix element vanishes. The coupled pair $|11\rangle,|22\rangle$ has zero coherence in this preparation, giving $J_{1\leftarrow2}=0$. The other two preparations have conjugate coherences in the paired dark subspace. Their values of $\langle22|\rho|11\rangle$ have opposite imaginary parts, giving currents of equal magnitude in opposite directions.

\begin{table}[t]
\caption{Current from block 2 to block 1 at fixed Hamiltonian and marginals. All three states have $I_{\mathscr K}=0.0400$ in the same product basis, $C_{\mathrm{spec}}=0.003854$ nats, and $I(A{:}B)=0.008214$ nats. For these states $C_{\mathrm{spec}}$ equals the one-sided entropic discord optimized over all measurements on $A$ (SM Sec.~\ref{SM-sec:table-i-discord}). In the paired dark subspace, the $+$ and $-$ labels indicate the sign of $\Img\langle22|\rho|11\rangle$. The last column gives the initial rate of change of the level-2 probability on $A$ after a phase flip of level 1, in units of $\Delta/\hbar$. Appendix~\ref{app:matched-states} gives the state construction and verifies separability and the common values.\label{tab:matched-states}}
\begin{ruledtabular}
\begin{tabular}{@{}p{0.40\columnwidth}rp{0.27\columnwidth}@{}}
Imaginary coherence & $J_{1\leftarrow2}/\Delta$ & Initial slope\newline of level-2\newline probability \\
\hline
$\lvert12\rangle$ with $\lvert23\rangle$ & $0$ & $0$ \\
Paired dark subspace, $+$ & $+0.004582$ & $+0.009163$ \\
Paired dark subspace, $-$ & $-0.004582$ & $-0.009163$ \\
\end{tabular}
\end{ruledtabular}
\end{table}

After the same flip of level 1 on $A$, the level-2 probability has zero initial slope in the first preparation, rises in the second, and falls in the third. Section~\ref{sec:kick} derives the relation between this local response and the signed pre-pulse current for any two complete marginal blocks.

\section{Reading the signed current by a local phase flip}\label{sec:kick}
\subsection{Local probability response}

The phase flip in Table~\ref{tab:matched-states} preserves both marginals of each preparation at the instant of the pulse. How can measuring the probability of a single block after the pulse reveal both the direction and the magnitude of a pre-pulse quantum undercurrent? The blocks can be identified from the preparation or by independent tomography of $\rho_A$.

\begin{proposition}[Local phase-reversal readout]\label{prop:kick}
Let $\rho$ be a finite-dimensional bipartite state with $[H,\rho]=0$, and let $P_\alpha$ project onto a complete eigenspace of $\rho_A$. Apply $U_\alpha=\mathbf 1_A-2P_\alpha$ to $A$. This pulse multiplies every vector in block $\alpha$ by $-1$ and every vector in its orthogonal complement by $+1$. The joint coherences connecting $\alpha$ to the other blocks therefore change sign.

Let the joint system evolve again under the same $H$. Write $q_\beta^{(\alpha)}(\tau)$ for the probability of finding $A$ in block $\beta$ a time $\tau$ after flipping block $\alpha$. At every delay, the detector measures the same pre-pulse spectral projector $P_\beta$, represented on the joint space by $\Pi_\beta=P_\beta\otimes\mathbf 1_B$. In units with $\hbar=1$,

\begin{equation}
\begin{aligned}
\rho_\alpha(\tau)
&=e^{-iH\tau}(U_\alpha\otimes\mathbf 1_B)\rho
  (U_\alpha^\dagger\otimes\mathbf 1_B)e^{iH\tau},\\
q_\beta^{(\alpha)}(\tau)
&=\Tr[\rho_\alpha(\tau)\Pi_\beta].
\end{aligned}
\label{eq:kick-state}
\end{equation}

At $\tau=0$, the marginal on $A$ retains its pre-pulse value because $P_\alpha$ commutes with $\rho_A$. The marginal on $B$ retains its value because the partial trace over $A$ is invariant under a unitary on $A$. With $J_{\alpha\leftarrow\beta}$ evaluated in the pre-pulse state $\rho$, the initial slopes are

\begin{equation}
\left.\frac{d q_\beta^{(\alpha)}}{d\tau}\right|_{0^+}
=2J_{\alpha\leftarrow\beta}\quad(\beta\ne\alpha),
\qquad
\dot q_\alpha^{(\alpha)}(0^+)=0.
\label{eq:kick}
\end{equation}
\end{proposition}

To see the factor of two in Eq.~\eqref{eq:kick}, follow block 2 in Fig.~\ref{fig:dark-readout}(a). Before the pulse, block 2 receives probability from block 3 at the same rate that it sends probability to block 1. Flipping the phase of block 1 reverses the flow from 2 to 1. The flow from 3 to 2 keeps its direction, so both currents now enter block 2.

The same reasoning applies to any monitored block $\beta\ne\alpha$. Write $J=J_{\alpha\leftarrow\beta}$ for the signed pre-pulse current from $\beta$ to $\alpha$. Before the pulse, block $\alpha$ contributed $-J$ to the inflow into $\beta$. By stationary balance [Eq.~\eqref{eq:continuity}], the remaining blocks together contributed $+J$. At the pulse, the first contribution reverses to $+J$ and the others still sum to $+J$, giving a net inflow of $2J$. At the flipped block $\alpha$, all currents reverse together, so their sum is still zero (Appendix~\ref{app:kick-phase}).

An initial rise in the probability of the monitored block $\beta$ therefore reveals that probability flowed from $\beta$ to the flipped block $\alpha$ before the pulse. Restoring $\hbar$, the measured initial slope gives $J_{\alpha\leftarrow\beta}=(\hbar/2)\dot q_\beta^{(\alpha)}(0^+)$. The readout requires only local probability measurements and elapsed time once the blocks are identified and evolution under the original $H$ resumes.

\phantomsection\label{par:partition-readout}For a stationary input, Eq.~\eqref{eq:kick} holds for the current of any fixed orthogonal partition of $A$. The flip preserves $\rho_B$, and it preserves $\rho_A$ exactly when $[P_\alpha,\rho_A]=0$. A subspace of a degenerate eigenspace also satisfies this condition, but its choice requires information beyond $\rho_A$. Projectors commuting with $\rho_A$ eliminate the local Hamiltonian terms. The full eigenspaces give the finest partition fixed by $\rho_A$ alone, and a nonzero current between them certifies discord on $A$ (Proposition~\ref{app:prop:nonlazy}).

\begin{figure*}[t]
\centering
\includegraphics[width=\textwidth]{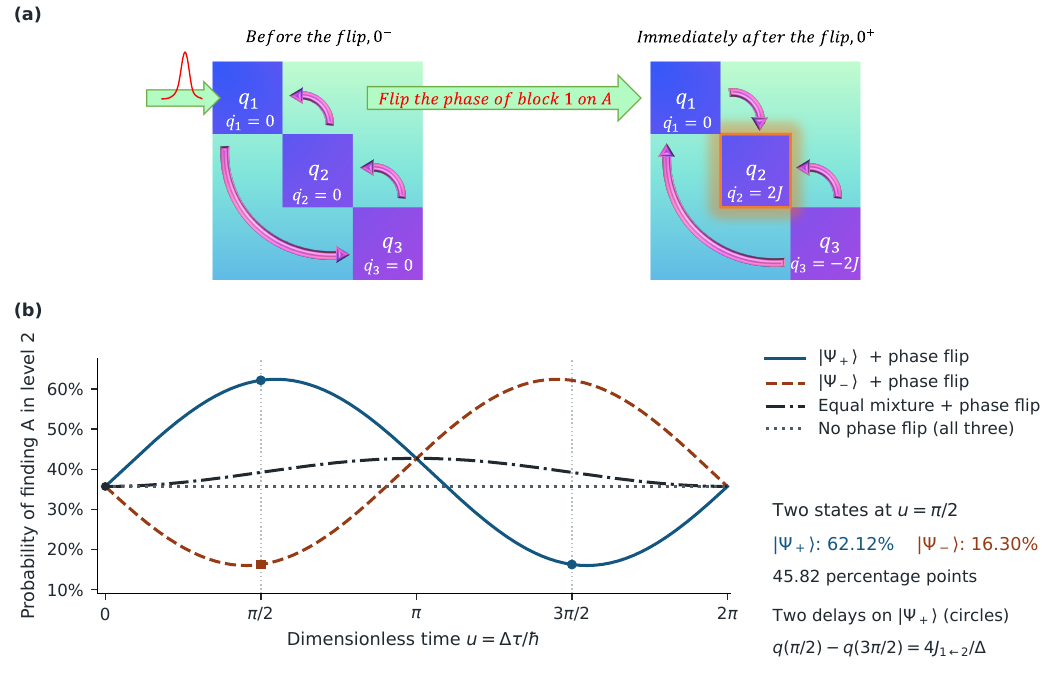}
\caption{Local phase-flip readout of a quantum undercurrent. (a) Arrows show the direction of probability flow in a three-block cycle. Each has magnitude $J=J_{1\leftarrow2}(0^-)>0$ in units with $\hbar=1$. Flipping the phase of block 1 on $A$ preserves all three block probabilities at the instant of the pulse. Immediately afterward, two currents enter the monitored block 2 (orange outline) and two leave block 3. The initial slopes of blocks 1, 2, and 3 are $0$, $+2J$, and $-2J$, respectively. (b) Probability of finding $A$ in level 2 as the pair evolves under the original $H$. The two pure dark states $|\Psi_\pm\rangle$ and their equal mixture all start at $5/14$. With respect to $u=\Delta\tau/\hbar$, the initial slope after the flip is $2J_{1\leftarrow2}/\Delta$ for each preparation. At $u=\pi/2$, the probabilities for $|\Psi_+\rangle$ and $|\Psi_-\rangle$ are $62.12\%$ and $16.30\%$, respectively. Circles on the $|\Psi_+\rangle$ curve mark one quarter and three quarters of a period. For either pure state, the earlier probability minus the later one gives $4J_{1\leftarrow2}/\Delta$. The equal mixture follows the mean of the two pure-state curves and has zero initial slope. Without the flip, all three probabilities remain constant.}
\label{fig:dark-readout}
\end{figure*}

Table~\ref{tab:matched-states} compares currents at equal discord in three separable states. To see how the sign appears at finite delays, Fig.~\ref{fig:dark-readout}(b) uses the two pure dark states $|\Psi_\pm\rangle$ of Eq.~\eqref{eq:dark-states} and their equal mixture. Flipping level 1 gives each pure state a component along the bright state $|V\rangle$ of Eq.~\eqref{eq:dark-H}. This component has energy $\Delta$ and acquires a phase $e^{-iu}$ relative to the zero-energy dark component over a delay $\tau$, where $u=\Delta\tau/\hbar$. Projecting onto level 2 of $A$ (Appendix~\ref{app:dark-readout}) gives

\begin{equation}
q_{2,\pm}^{(1)}(u)
=\frac{5}{14}+\frac{12}{343}(1-\cos u)
\ \pm\frac{6}{7\sqrt{14}}\sin u .
\label{eq:dark-readout}
\end{equation}

At a quarter period ($u=\pi/2$), the probabilities are $0.62121$ for $|\Psi_+\rangle$ and $0.16305$ for $|\Psi_-\rangle$. Comparing the two preparations at this one delay gives a contrast of 45.82 percentage points. To read the current of \emph{one preparation}, measure it at two delays, as illustrated by the two circles on the $|\Psi_+\rangle$ curve. At $u=\pi/2$ and $3\pi/2$, the cosine vanishes and the sine takes opposite signs. Subtraction therefore isolates twice the signed sine coefficient. That coefficient is the initial slope with respect to $u$, equal to $2J_{1\leftarrow2}/\Delta$ by Eq.~\eqref{eq:kick}. Writing $q$ for the curve of the chosen pure state gives

\begin{equation*}
\frac{J_{1\leftarrow2}}{\Delta}
=\frac{q(\pi/2)-q(3\pi/2)}{4}.
\end{equation*}

The two marked points give a positive difference for $|\Psi_+\rangle$, revealing pre-pulse flow from level 2 to level 1. The same two delays give the opposite sign for $|\Psi_-\rangle$.

\phantomsection\label{sec:kick-calibration}
Our simulation of the two-transmon circuit in Sec.~\ref{sec:chip} includes relaxation, dephasing, leakage, and readout errors (SM Sec.~\ref{SM-sec:chip-design}). At $u=\pi/2$, the predicted probability that the detector reports logical level 2 of $A$ is 0.480 for $|\Psi_+\rangle$ and 0.228 for $|\Psi_-\rangle$. Suppose an independent calibration bounds the differential detection and drift bias by 0.02. With 512 independent trials per pure preparation, the lower confidence bound on this single-delay contrast is then positive in at least 95\% of repetitions under the nominal model.

To test the sign of the pre-flip current, we hold the preparation fixed and compare two delays using fresh copies. For the short-time slope test ($u=0,0.15$), the modeled bias in the probability difference exceeds our sufficient bound even with unlimited trials. At nominal decoherence, the test at $u=\pi/2$ and $3\pi/2$ recovers the ideal current sign for each of the two specified programs, provided the independent calibration requirements in SM Table~\ref{SM-tab:trial-costs} are met.

For the ideal dynamics in Fig.~\ref{fig:dark-readout}(b), the Hamiltonian, pulse, and measured projector are real in the common product basis. Complex conjugation exchanges the two preparations and reverses the part of the response that is odd in time, giving $q_{2,-}^{(1)}(u)=q_{2,+}^{(1)}(-u)$~\cite{Wu2021,WuPRA2021}. In the equal mixture the sine terms cancel. Its initial slope and pre-pulse current both vanish, although its probability subsequently changes through the $1-\cos u$ term. This mixture is invariant under conjugation. The zero-current state in Table~\ref{tab:matched-states} retains imaginary coherence between two product states that $H$ leaves uncoupled.

\phantomsection\label{par:kick-entropy}For the two pure states in Fig.~\ref{fig:dark-readout}(b), joint evolution after the flip initially lowers the entanglement entropy of $|\Psi_+\rangle$ and raises that of $|\Psi_-\rangle$. Since $p_2=2p_3$ and the probabilities of levels 2 and 3 have equal and opposite initial slopes, the initial entropy slope is $-\ln 2$ times the level-2 probability slope.

More generally, if the stationary state has a full-rank marginal $\rho_A$, Eq.~\eqref{eq:kick} gives the initial marginal entropy rate after flipping block $\alpha$ as
\begin{equation*}
\begin{aligned}
\left.\frac{dS_A}{d\tau}\right|_{0^+}
 &=-\sum_\beta \dot q_\beta^{(\alpha)}(0^+)\ln p_\beta\\
 &=-\frac{2}{\hbar}\sum_{\beta\ne\alpha}
       J_{\alpha\leftarrow\beta}(0^-)\ln\frac{p_\beta}{p_\alpha}.
\end{aligned}
\end{equation*}
A post-flip transfer of probability from a block with a larger marginal eigenvalue to one with a smaller eigenvalue contributes positively to this rate (Appendix~\ref{app:kick-rates}).

The two finite delays in Fig.~\ref{fig:dark-readout}(b) suffice because Eq.~\eqref{eq:dark-readout} contains a single known frequency. For a general stationary input we estimate the initial slope in Eq.~\eqref{eq:kick} at short delays. Apply the same phase flip to block $\alpha$ in two independently prepared ensembles. Measure the original block $\beta\ne\alpha$ immediately after the pulse in one ensemble and after a short evolution time $\tau$ under $H$ in the other. At each delay $s\in\{0,\tau\}$, let $N_s$ be the total number of trials and $n_s$ the number in which the detector reports that $A$ is in block $\beta$. Under ideal detection, the observed fraction $\widehat q_\beta^{(\alpha)}(s)=n_s/N_s$ estimates the probability of finding $A$ in that block.

We approximate the initial slope in Eq.~\eqref{eq:kick} by the change in block probability over the short interval $\tau$, divided by $\tau$. Substituting the observed fractions gives the current estimate

\begin{equation}
\widehat J_{\alpha\leftarrow\beta}
=\frac{\hbar}{2\tau}
\left[\widehat q_\beta^{(\alpha)}(\tau)-\widehat q_\beta^{(\alpha)}(0)\right].
\label{eq:kick-readout}
\end{equation}

A shorter delay reduces the bias from curvature but amplifies counting fluctuations at fixed trial number. Independent calibration bounds systematic offsets, as detailed in Sec.~\ref{SM-sec:kick} of the Supplemental Material (SM)~\cite{SM}. Selecting a block may require collective control within $A$. Flipping a different block in a fresh ensemble gives access to the currents incident on it.

\leavevmode\phantomsection\label{par:kick-cluster}If the monitored marginal eigenvalue is degenerate, the detector counts every outcome in the original eigenspace selected by $P_\beta$ at both delays. If the eigenvalue splits after the pulse, the initial slope of this total probability is the sum of the emerging branches' slopes. These slopes are the eigenvalues of $P_\beta\dot\rho_A(0^+)P_\beta$ restricted to that eigenspace. A rising branch and a falling branch can thus give zero total slope (Appendix~\ref{app:kick-degenerate} and SM Sec.~\ref{SM-par:gibbs-slopes}).

\phantomsection\label{par:dephasing-comparison}Gessner and Breuer compared local trajectories before and after dephasing in a marginal eigenbasis~\cite{Gessner2011,Gessner2013} (see also the trapped-ion experiment~\cite{Gessner2014}, the review of local detection~\cite{Gessner2017}, and a single-observable protocol~\cite{AbuNada2026}). Within a degenerate eigenspace, dephasing in a chosen rank-one basis can disturb even a zero-discord state. Dephasing across all complete blocks removes every interblock coherence. Binary dephasing between $\alpha$ and its complement, with both outcomes retained, gives an equal mixture of the original and flipped states~\cite{Johansen2007}. For a stationary input, this halves the flip-induced probability change at every delay. Under the same $H$, the probability of the original block $\beta\ne\alpha$ has initial slope $0$ after full block dephasing, $J/\hbar$ after binary dephasing, and $2J/\hbar$ after the flip, with $J=J_{\alpha\leftarrow\beta}(0^-)$ (Appendix~\ref{app:kick-comparison}).

The block flip is a locally noneffective unitary~\cite{Gharibian2009} because it commutes with $\rho_A$. Flipping level 1 changes the two conjugate states in Fig.~\ref{fig:1} by the same Hilbert--Schmidt distance. Under the original $H$, the level-2 probability initially rises for one state and falls for the other [Fig.~\ref{fig:dark-readout}(b)]. As in quench measurements of real-space currents~\cite{Killi2012,KilliTrotzky2012}, evolving the unflipped state under the pulse-conjugated Hamiltonian gives the same probabilities because the monitored projector commutes with the pulse.

\subsection{Two-qutrit test and direct current measurement}\label{sec:chip}

When the device supplies the original $H$, only $A$ needs to be pulsed and measured after preparation. On independently prepared, unflipped qutrit pairs, we can also read the same current directly from a joint coherence. We compare these two readouts in a two-transmon circuit model that compiles the joint evolution.

For the two pure states in Fig.~\ref{fig:dark-readout}(b), the initial slope gives $J_{1\leftarrow2}/\Delta=+0.11454$ for $|\Psi_+\rangle$ and $-0.11454$ for $|\Psi_-\rangle$. The equal mixture gives zero.

On unflipped pairs, the real coupling $h_{12}=\Delta v_1v_2=\Delta/7$ connects $|11\rangle$ and $|22\rangle$ across the selected levels. The current is $2h_{12}\Img\langle22|\rho|11\rangle$. Writing $C=|11\rangle\langle22|$, the corresponding observable is $O_{12}=h_{12}(C-C^\dagger)/i$.

The same coherence can be read in two ways. The inverse controlled-addition gate $S^\dagger$ maps the two coupled amplitudes to the same hardware level $0_{\mathrm{hw}}$ on $B$, so their relative phase can be read on $A$. Two local settings on the unflipped pairs can also access this coherence. With $E=|1\rangle\langle2|$ on the logical levels, set $X=E+E^\dagger$ and $Y=i(E-E^\dagger)$. For any logical input, Appendix~\ref{app:dark-readout} gives the two equivalent readouts

\begin{equation}
\begin{aligned}
\frac{J_{1\leftarrow2}}{\Delta v_1v_2}
&=-\big\langle Y_A\otimes (|0\rangle\langle0|)_{\mathrm{hw},B}
  \big\rangle_{S^\dagger\rho S}\\
&=-\tfrac12\big\langle X\otimes Y+Y\otimes X\big\rangle_\rho .
\end{aligned}
\label{eq:direct-dark}
\end{equation}

The first line uses one joint measurement setting after decoding. The second uses the two local settings $X\otimes Y$ and $Y\otimes X$ on separate ensembles. SM Sec.~\ref{SM-sec:chip-design} gives the hardware encoding, outcome scores, and detector calibration for each method.

In the transmon circuit model~\cite{Goss2022}, including preparation, the phase-flip protocol uses seven entangling gates and the decoded measurement uses two. Each local setting uses only the preparation entangler. Comparing the results as stationary block currents requires independent checks that the state is stationary under the implemented evolution and that the addressed levels are complete eigenspaces of its marginal. Interleaving the conjugate inputs with their equal mixture provides a zero-current control, and unflipped copies track drift (SM Sec.~\ref{SM-sec:chip-design}).

In the dark pair, each addressed level is a complete marginal eigenspace, so the direct measurement and the local slope refer to the same pair of spectral blocks. On the ring considered next, several momenta can belong to one such block.

\section{Symmetry and spectral resolution on a two-species ring}\label{sec:model}

Suppose we measure a current between two momentum channels of a stationary state. When does it give the quantum undercurrent between two complete eigenspaces of the marginal state $\rho_A$? For a pure state of fixed total momentum, the momentum probabilities on $A$ identify the eigenspaces. The direction of flow between channels also depends on the interaction and on the coherence between the two momentum pairs.

\subsection{Hamiltonian and current channels}

Consider two distinguishable particles, $A$ and $B$, each on its own $N$-site ring. Each particle can hop between neighboring sites. When $A$ occupies site $a$ and $B$ occupies site $b$, their interaction energy is $V(a,b)$. For $N=3$, one qutrit can represent each ring, with one level for each site. Label the sites modulo $N$. Let $c^\dagger_{X,a}$ create a particle of species $X$ at site $a$, and let $n_{X,a}=c^\dagger_{X,a}c_{X,a}$ denote the site occupation. The Hamiltonian is

\begin{equation}
\begin{aligned}
H={}&\sum_{X,a}\Big[
-t_{X,a}e^{i\theta_{X,a}}c^\dagger_{X,a+1}c_{X,a}
+\mathrm{h.c.}+\epsilon_{X,a}n_{X,a}\Big]\\
&+\sum_{a,b}V(a,b)\,n_{A,a}n_{B,b}.
\end{aligned}
\label{eq:H}
\end{equation}

Here $t_{X,a}$ is the signed hopping amplitude, $\theta_{X,a}$ is the Peierls phase on the forward bond, and $\epsilon_{X,a}$ is the site energy. The bond phases around ring $X$ sum to the dimensionless flux $\phi_X$. We use the uniform gauge $\theta_{X,a}=\phi_X/N$. The particle current around that ring is $j_X=\langle I_X\rangle$, where $I_X=-\partial H/\partial\phi_X$ and positive current runs from $a$ to $a+1$.

To identify the momentum channels, take uniform hoppings $t_X$ and site energies $\epsilon_X$ on each ring. Let $r=(b-a)\bmod N$ be the displacement of $B$ from $A$, and suppose the interaction depends only on this displacement, $V(a,b)=V(r)$. Moving both particles forward by one site preserves $r$, so $V(a+1,b+1)=V(a,b)$. With the single-particle terms also uniform, the full Hamiltonian commutes with the simultaneous translation $T_A\otimes T_B$, where $T_X|a\rangle_X=|a+1\rangle_X$.

On either ring, a momentum state $|k\rangle=N^{-1/2}\sum_a e^{ika}|a\rangle$ acquires the phase $e^{-ik}$ under a one-site translation. The allowed momenta are $k_m=2\pi m/N$, with $m=0,\ldots,N-1$. Translating both particles multiplies a momentum pair by $e^{-ik_A}e^{-ik_B}=e^{-iK}$, so the conserved total momentum is $K=k_A+k_B$ modulo $2\pi$. At fixed $K$, choosing momentum $k$ on $A$ fixes its partner on $B$ to be $K-k$. Each such pair is one momentum channel. Writing $c_k$ for its amplitude, a pure state in this sector has the form

\begin{equation}
|\Psi_K\rangle=\sum_k c_k\,|k\rangle_A|K-k\rangle_B.
\label{eq:pair}
\end{equation}

Different momenta on $A$ have orthogonal partners on $B$, so tracing out $B$ gives

\[
\rho_A=\operatorname{Tr}_B|\Psi_K\rangle\langle\Psi_K|
=\sum_k |c_k|^2\,|k\rangle\langle k|.
\]

The probability $p_k=|c_k|^2$ of finding $A$ at momentum $k$ is therefore an eigenvalue of $\rho_A$. If this value occurs only once, $|k\rangle$ spans a complete spectral block. If exactly two momenta have the same probability $p$, they span one block of total probability $2p$. Selecting either momentum alone then selects only part of that block.

What carries probability from one channel to another? The uniform single-particle hopping is diagonal in momentum. The interaction can transfer $\delta k=k'-k$ to $A$ and $-\delta k$ to $B$, taking the pair $(k,K-k)$ to $(k',K-k')$ at the same total momentum. The amplitude for this transfer is the Fourier component of the interaction over relative displacements, $\widetilde V(\delta k)=N^{-1}\sum_r V(r)e^{i\delta k r}$. In the paired basis of Eq.~\eqref{eq:pair}, the Hamiltonian thus has matrix elements

\begin{equation}
(H_K)_{k'k}
=\big[\varepsilon_A(k)+\varepsilon_B(K-k)\big]\delta_{kk'}
+\widetilde V(k'-k).
\label{eq:HK}
\end{equation}

The diagonal energy contains the two single-particle energies, $\varepsilon_X(k)=-2t_X\cos(k-\phi_X/N)+\epsilon_X$, and the mean interaction $\widetilde V(0)$. We take the site energies $\epsilon_X=0$ in the examples below. For $k'\ne k$, the off-diagonal coupling $\widetilde V(k'-k)$ combines with the coherence $c_k c_{k'}^*$ to determine the channel current $J^{(T)}_{k'\leftarrow k}$. If $\operatorname{Im}[c_{k'}^*\widetilde V(k'-k)c_k]$ is positive, probability flows from $k$ to $k'$. A negative value reverses the direction, and zero gives no current between the two channels.

In a stationary state of the form~\eqref{eq:pair}, this channel current gives the quantum undercurrent directly when each of the two momenta spans a complete spectral block. Suppose instead that two momenta share a block and a third momentum spans another. How do the two channel currents across this boundary combine to give the quantum undercurrent between the blocks?

\phantomsection\label{par:translation-current}
\begin{figure*}[t]
\makeatletter
\begingroup
\ifdefined\Gread@transgrouptrue
  \let\Gread@transgrouptrue\Gread@transgroupfalse
\fi
\includegraphics[width=\textwidth]{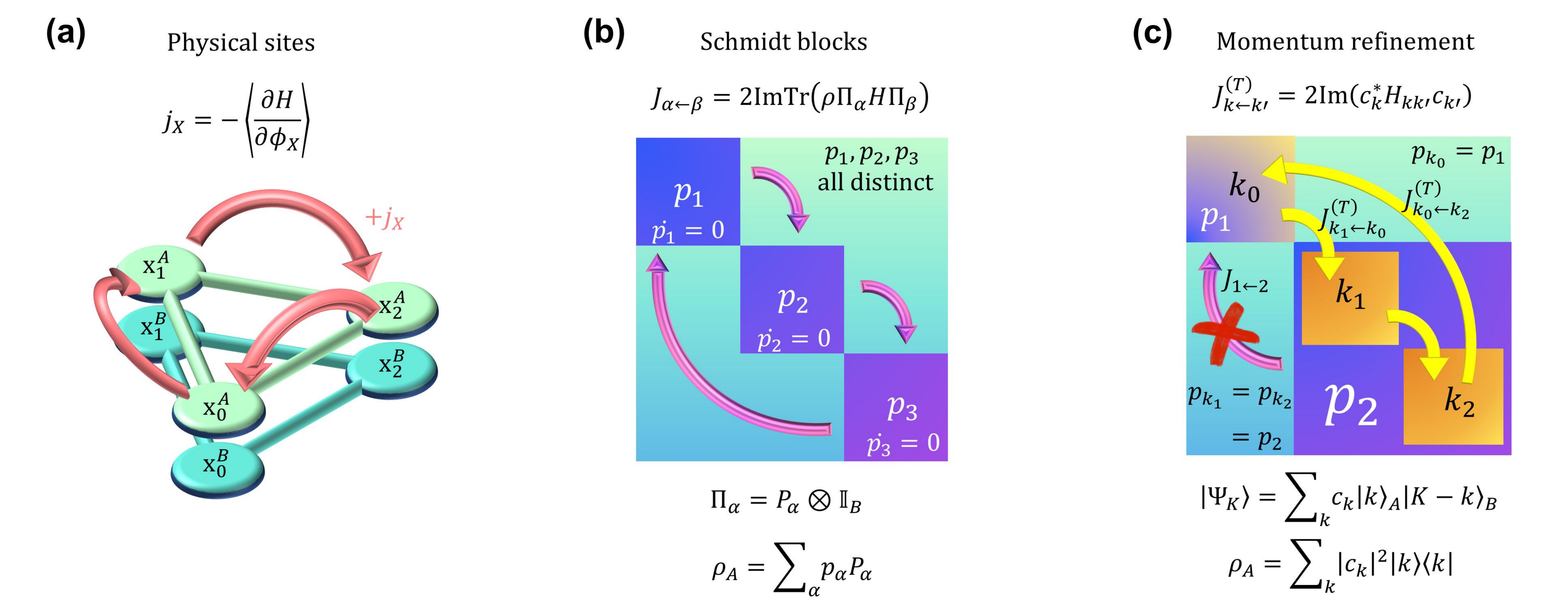}
\endgroup
\makeatother
\caption{Particle transport, spectral-block currents and momentum-channel currents. (a) On the two three-site rings, $V(a,b)$ couples site $a$ on $A$ to site $b$ on $B$. The pink arrows on ring $A$ mark the positive direction of particle current, $0\to1\to2\to0$. In the uniform gauge, the total dimensionless flux $\phi_X$ through ring $X$ adds a phase $\phi_X/3$ to each forward hop. (b) Three distinct positive marginal weights allow circulation among three complete blocks. Each block has zero net inflow. Here $\Pi_\alpha=P_\alpha\otimes\mathbf1_B$. (c) For a stationary pure state with one particle per species and fixed total momentum $K$ on a translation-invariant ring, the yellow arrows connect pairs $|k\rangle_A|K-k\rangle_B$, with $k_m=2\pi m/3$ for $m=0,1,2$. The matrix element $H_{kk'}$ is $(H_K)_{kk'}$ in Eq.~\eqref{eq:HK}. The equal weights $p_{k_1}=p_{k_2}=p_2$ place $k_1$ and $k_2$ in the same block. The red cross marks the vanishing stationary current between the two blocks. The yellow arrows trace $k_0\to k_1\to k_2\to k_0$, for which $J_\circ^{(T)}=J^{(T)}_{k_0\leftarrow k_1}<0$. Arrow sizes are schematic.}
\label{fig:currents_overview}
\end{figure*}

In Fig.~\ref{fig:currents_overview}(c), momentum $k_0$ forms block 1. The other two momenta, $k_1$ and $k_2$, each have probability $p_2$ and together form block 2, of total probability $2p_2$. The two yellow arrows at $k_0$ show probability entering from $k_2$ and leaving for $k_1$. The third arrow, from $k_1$ to $k_2$, lies within block 2. Here the subscripts on $k_m$ label momenta, while blocks 1 and 2 are labeled by marginal weight. Taking flow into block 1 as positive gives

\[
\begin{aligned}
J_{1\leftarrow2}
&=J^{(T)}_{k_0\leftarrow k_1}+J^{(T)}_{k_0\leftarrow k_2}\\
&=J^{(T)}_{k_0\leftarrow k_2}-J^{(T)}_{k_1\leftarrow k_0}=0 .
\end{aligned}
\]

The equal weights of $k_1$ and $k_2$ fix the block boundary. Stationarity at $k_0$ makes the two crossing currents equal and opposite, so the block current vanishes even when each channel current is finite. We call this cancellation \emph{spectral masking}. With three distinct weights, each momentum spans a complete block and a nonzero momentum circulation is a quantum undercurrent [Fig.~\ref{fig:currents_overview}(b)].

For the pure state in Eq.~\eqref{eq:pair}, the current from channel $k'$ to channel $k$ is $J^{(T)}_{k\leftarrow k'}=2\operatorname{Im}[c_k^*(H_K)_{kk'}c_{k'}]$. Let $G_\alpha$ contain all momenta with marginal weight $p_\alpha$. The projector onto the complete block is $P_\alpha=\sum_{k\in G_\alpha}Q_k$, where $Q_k=|k\rangle\langle k|$ on $A$. Expanding the two block projectors in Eq.~\eqref{eq:J} gives the signed sum of all currents from block $\beta$ to block $\alpha$,

\[
J_{\alpha\leftarrow\beta}
=\sum_{k\in G_\alpha}\sum_{k'\in G_\beta}J^{(T)}_{k\leftarrow k'} .
\]

An experiment can select the same two Fourier modes of $A$ for every preparation, including a mixed state $\rho$. The mode counts estimate $p_k=\operatorname{Tr}(\rho_A Q_k)$. To determine the current one also needs the joint coherence connecting the selected modes and the coupling that acts on it. Write $\hat Q_k=Q_k\otimes\mathbf1_B$ for selecting mode $k$ on $A$ with $B$ unrestricted, and let $H_{\rm cal}$ be the Hamiltonian used to calibrate the coupling. For these fixed Fourier modes of $A$, the calibrated readout for the pair $k'\to k$ is

\begin{equation}
2\operatorname{Im}\operatorname{Tr}
\big(\rho\,\hat Q_k H_{\rm cal}\hat Q_{k'}\big).
\label{eq:Fourier-current}
\end{equation}

When the ring and the state are invariant under simultaneous translation and $H_{\rm cal}=H$, Eq.~\eqref{eq:Fourier-current} gives the momentum-channel current $J^{(T)}_{k\leftarrow k'}$. More generally, if $[\rho_A,T_A]=0$, the Fourier modes diagonalize $\rho_A$ because their translation eigenvalues $e^{-ik}$ are distinct. The mode probabilities $p_k$ are then the eigenvalues of $\rho_A$, and all modes with the same $p_k$ span a complete marginal block. With $H_{\rm cal}=H$, summing Eq.~\eqref{eq:Fourier-current} over mode pairs from block $\beta$ to block $\alpha$ gives $J_{\alpha\leftarrow\beta}$. A single mode pair suffices when each mode spans a complete block. For a stationary preparation, $[H,\rho]=0$, a nonzero current between these blocks is a quantum undercurrent. If a disordered ring is measured using the calibration of the clean ring, Eq.~\eqref{eq:Fourier-current} gives the fixed-mode readout for that chosen Hamiltonian (SM Sec.~\ref{SM-sec:Jerrors}).

Even with $H_{\rm cal}=H$, a nonzero momentum-channel current can occur in a state with only classical correlations. Set both hopping amplitudes to zero on the translation-invariant triangle. Each particle stays at its site, so $j_A=j_B=0$. The Gibbs state is diagonal in the site-product basis. For any site $a$ of $A$, summing over the three sites $b$ of $B$ samples the same three relative displacements $r=b-a\bmod 3$ and hence the same three Boltzmann weights. Thus $\rho_A=\mathbf1_A/3$, and all momenta belong to a single block. When the three interaction energies $V_r=V(r)$ are distinct, the interaction and the Gibbs state both have off-diagonal elements in the joint momentum basis. Their contribution to Eq.~\eqref{eq:Fourier-current} gives a nonzero momentum-channel current $J^{(T)}_{k\leftarrow k'}$ at every finite positive temperature (Appendix~\ref{app:snapshot}). It flows between modes within that one block.

Table~\ref{tab:dictionary} summarizes the particle and probability currents on the two rings.

\begin{table*}[t]
\caption{Particle and probability currents on the two-species ring [Eqs.~\eqref{eq:J}, \eqref{eq:H}, and~\eqref{eq:Fourier-current}].}
\label{tab:dictionary}
\centering
\begin{ruledtabular}
\begin{tabular}{@{}p{0.17\textwidth}p{0.27\textwidth}p{0.49\textwidth}@{}}
Observable & Reference & Physical meaning \\
\hline
$j_X$, $j_{\rm avg}$ & Sites and flux on ring $X$ & Particle transport around each ring and its species average, $j_{\rm avg}=(j_A+j_B)/2$. \\
$J_{\alpha\leftarrow\beta}$ & Complete eigenspaces of $\rho_A$, labeled by marginal weight & Net probability current from block $\beta$ to block $\alpha$. \\
$J^{(T)}_{k\leftarrow k'}$ & Momentum channels identified by translation symmetry & Probability current from $k'$ to $k$, including flow within a single block. \\
Fixed-mode readout [Eq.~\eqref{eq:Fourier-current}] & Fixed Fourier projectors and $H_{\rm cal}$ & Current for the selected mode pair. With the actual $H$, sums over modes spanning complete blocks give $J_{\alpha\leftarrow\beta}$. \\
\end{tabular}
\end{ruledtabular}
\end{table*}

Changing only the interaction on the triangle can turn on a quantum undercurrent with little change in particle transport or entanglement (Table~\ref{tab:interaction_controls}). We quantify entanglement by the negativity $\Neg=(\|\rho^{T_B}\|_1-1)/2$, where $T_B$ denotes partial transpose on $B$ and $\|\cdot\|_1$ is the trace norm. We place one particle on each three-site ring and set all site energies and added fluxes to zero. Both rings have the same hopping magnitude $t>0$. Shifting the hopping phase by $\pi$ on each bond of ring $B$ gives the two species a relative phase of $\pi$ around the triangle. We encode these fixed shifts in the signed amplitudes $t_A=t$ and $t_B=-t$. For each interaction, we diagonalize the average particle-current operator $(I_A+I_B)/2$ within the ground-state doublet and select the state with positive eigenvalue. A flux bias can split the doublet (SM Sec.~\ref{SM-par:branch-selection}). Returning to zero added flux while preserving translation symmetry conserves $K$. Staying on the selected branch also requires suppressing excitations within that sector. SM Table~\ref{SM-tab:ring-examples} lists the preparations and parameters of the ring examples.

\begin{table*}[t]
\caption{Particle transport, entanglement, and quantum undercurrents for four interactions on the triangle. All rows use $t_A=-t_B=t$, zero site energies, and zero added flux. Within each ground doublet we diagonalize $(I_A+I_B)/2$ and select the state with positive eigenvalue $j_{\rm avg}$. The energies $V_0,V_1,V_2$ correspond to $B$ at the same site label as $A$, one site ahead, and one site behind, respectively. The last two columns give the negativity $\mathcal N$ and the largest absolute current between complete marginal blocks (SM Sec.~\ref{SM-sec:additionalchecks} and Table~\ref{SM-tab:fig1}).}
\label{tab:interaction_controls}
\centering
\begin{ruledtabular}
\begin{tabular}{lcrrr}
Interaction & $(V_0,V_1,V_2)/t$ & $j_{\rm avg}/t$ & $\mathcal N$ & $\max_{\alpha\ne\beta}\lvert J_{\alpha\leftarrow\beta}\rvert/t$ \\
\hline
No interaction & $(0,0,0)$ & 0.2887 & 0 & 0 \\
On-site attraction & $(-8,0,0)$ & 0.1319 & 0.8774 & 0 \\
Attraction at offsets 0 and 1 & $(-8,-8,0)$ & 0.2236 & 0.5874 & 0 \\
Mirror-asymmetric interaction & $(-8,0.5,-0.5)$ & 0.1322 & 0.8768 & 0.1547 \\
\end{tabular}
\end{ruledtabular}
\end{table*}

Without an interaction, a plane-wave product state carries particle current. The on-site and mirror-asymmetric interactions give nearly identical values of $j_{\rm avg}$ and $\mathcal N$ on the selected branches, yet the largest absolute block current rises from zero to $0.1547t$. In both states, $\rho_A$ has three distinct eigenvalues, so each momentum already forms a complete block (SM Table~\ref{SM-tab:fig1}). What forces every block current to vanish in the selected state with on-site attraction?

\subsection{Antiunitary selection rule}\label{sec:obstruction}

In Sec.~\ref{sec:internal}, a product antiunitary that preserved $H$ and both marginals reversed the current between the same two blocks. When the marginals change, we can still compare currents by matching blocks with the same marginal eigenvalue.

\begin{theorem}\label{thm:1}
Let $\rho$ be any state of a finite-dimensional bipartite system. Let $\Theta=\Theta_A\otimes\Theta_B$ be a product antiunitary satisfying $\Theta H\Theta^{-1}=H$, and write $\rho'=\Theta\rho\Theta^{-1}$. Label the complete blocks of $\rho_A$ and $\rho'_A$ by their marginal eigenvalues. For each pair of labels,
\[
J_{\alpha\leftarrow\beta}[\rho';H]
=-J_{\alpha\leftarrow\beta}[\rho;H].
\]
If $\Theta$ also preserves the joint state, every block current vanishes.
\end{theorem}

Taking the partial trace over $B$ gives $\rho'_A=\Theta_A\rho_A\Theta_A^{-1}$. Thus $\Theta_A$ maps the entire eigenspace with weight $p_\alpha$ onto the eigenspace of $\rho'_A$ with the same weight. For the corresponding projectors, $\Theta$ takes the trace $\operatorname{Tr}(\rho\Pi_\alpha H\Pi_\beta)$ in Eq.~\eqref{eq:J} to its complex conjugate, reversing its imaginary part (see Appendix~\ref{app:covariance} for both trace identities). If $\rho'=\rho$, each current equals its own negative (Appendix~\ref{app:proof:obstruction}). For a $\Theta$-symmetric $H$, both a nondegenerate energy eigenstate and a Gibbs state have invariant density operators.

On the rings, the relevant operation combines complex conjugation $\mathscr K$ in the site occupation basis with a reflection $\mathcal R_c$ that sends site $a$ to $c-a$ modulo $N$. Reflection reverses the direction of each bond, and conjugation reverses its hopping phase. In a gauge with uniform bond phases, their combination preserves the hopping at the same flux whenever reflected bonds have equal hopping amplitudes. If the site energies also respect the reflections on their respective rings, $\Theta=(\mathcal R_{c_A}\mathscr K)_A\otimes(\mathcal R_{c_B}\mathscr K)_B$ preserves $H$ whenever the interaction satisfies
\begin{equation}
V(a,b)=V(c_A-a,c_B-b).
\label{eq:mirror}
\end{equation}
This criterion applies at arbitrary flux and particle number for bosons or fermions, including on rings without translation symmetry (Appendix~\ref{app:sec:rings}).

For the interactions in Table~\ref{tab:interaction_controls}, the two reflections send the displacement $r=b-a$ to $\delta-r$ modulo three, where $\delta=c_B-c_A$. The on-site attraction admits coincident centers ($\delta=0$). Reflection fixes $r=0$ and exchanges the two displacements with zero interaction. The attraction at offsets 0 and 1 admits an offset mirror ($c_A=0$, $c_B=1$) that exchanges 0 and 1, both with energy $-8t$, and fixes 2. In the last row all three energies differ, so every reflection exchanges two unequal energies.

For the on-site and offset-mirror interactions in Table~\ref{tab:interaction_controls}, mirror conjugation preserves $H$ at every flux. In the uniform gauge it is flux independent, so it preserves the particle-current operator $I_X=-\partial H/\partial\phi_X$ and permits a nonzero particle current. Within either ground doublet, the positive eigenvalue of the projected average particle current selects a unique state up to phase. Mirror conjugation thus preserves its density operator. Theorem~\ref{thm:1} forces every block current in that state to vanish even though its particle current and negativity are both nonzero.

\leavevmode\phantomsection\label{par:contact-superpositions}Other states in the same on-site ground doublet can carry a quantum undercurrent. Among 543 superpositions sampled, the largest block-current magnitude was $0.0244t$, attained with unequal weights on the two branches (SM Sec.~\ref{SM-sec:crosshistory}). Across twelve model classes, every state invariant under one of the tested product antiunitaries had $\max_{\alpha\ne\beta}|J_{\alpha\leftarrow\beta}|<2\times10^{-11}t$ (SM Table~\ref{SM-tab:scan}). When can we reverse this inference on the triangle and deduce a reflection center from the vanishing of all block currents in a single energy eigenstate?

\subsection{Mirror breaking and spectral masking on the triangle}\label{sec:converse}

On a translation-invariant triangle with one particle per species, a single energy eigenstate can reveal whether the interaction has a reflection center. Suppose the three energies in a sector of fixed total momentum $K$ are distinct. If the probability current between its momentum channels vanishes in one eigenstate, the interaction has a reflection center. If that state's three momentum probabilities are also distinct, each momentum on $A$ spans a complete marginal block. The absence of a quantum undercurrent then implies the same symmetry.

To see how the interaction enters the current, follow the three momentum channels around one circuit. At fixed $K$, channel $m$ denotes the pair $\lvert k_m\rangle_A\lvert K-k_m\rangle_B$ of Eq.~\eqref{eq:pair}~\cite{GoldsteinSela2018}, with $k_m=2\pi m/3$ for $m=0,1,2$. Each step along $0\to1\to2\to0$ transfers $+2\pi/3$ to $A$ modulo $2\pi$. By Eq.~\eqref{eq:HK}, all three steps therefore have the same coupling $v=\widetilde V(2\pi/3)$, and their product is $v^3$. We report $J_\circ^{(T)}$ along $1\to0\to2\to1$, for which the coupling product is $(v^3)^*$. Each channel occurs once as a bra and once as a ket in either product, so its arbitrary basis phase cancels. For $v\ne0$, the phase $\Phi=\arg(v^3)$ is thus fixed by the interaction. The applied flux through each ring enters the diagonal kinetic energies in Eq.~\eqref{eq:HK}.

For the three real interaction energies $V_r=V(r)$, the Fourier component is $v=(V_0+e^{2\pi i/3}V_1+e^{-2\pi i/3}V_2)/3$. Taking the imaginary part of its cube gives

\begin{equation}
\operatorname{Im}(v^3)
=\frac{\sqrt{3}}{18}(V_0-V_1)(V_0-V_2)(V_1-V_2).
\label{eq:triangle-polynomial}
\end{equation}

In a Gibbs state at any finite $T>0$, the ordering of three distinct $V_r$ fixes a common direction of momentum circulation across all $K$ sectors, even when their populations differ. As we show below, each sector's contribution to $J_\circ^{(T)}$ is $-\operatorname{Im}(v^3)$ times a strictly positive thermal factor [Eq.~\eqref{eq:thermal-exact}].

The zeros of $\operatorname{Im}(v^3)$ have a geometric interpretation (Fig.~\ref{fig:bilayer-mirror}). Each reflection $r\mapsto\delta-r$ modulo three exchanges two relative displacements and fixes the third.

\begin{figure}[t]
\centering
\includegraphics[width=\columnwidth]{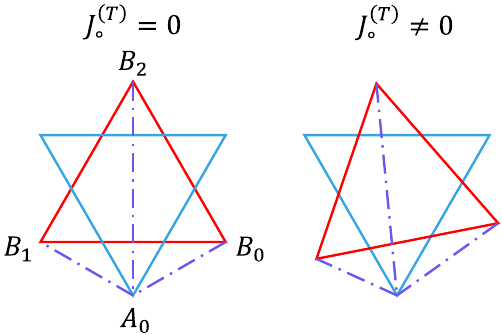}
\caption{Top views of two coaxial triangular layers with one particle per layer. A simultaneous one-site translation of both particles leaves the Hamiltonian unchanged. Dash-dotted lines show the projected links from $A_0$ to the three sites in layer $B$. On the left, reflection across the line through $A_0$ and $B_2$ exchanges $B_0$ and $B_1$. On the right, all three interlayer separations are distinct. For a strictly monotonic radial interaction, the Gibbs-state momentum circulation $J_\circ^{(T)}$ at any finite positive temperature vanishes on the left and is nonzero on the right. The nonzero circulation on the right is a quantum undercurrent precisely when the three momentum probabilities of $A$ are distinct.}
\label{fig:bilayer-mirror}
\end{figure}

In the left panel, the reflection with $\delta=1$ exchanges the equal-length links $A_0B_0$ and $A_0B_1$. A radial interaction therefore gives $V_0=V_1$, as in the third row of Table~\ref{tab:interaction_controls}. In the right panel, all three separations differ, so a strictly monotonic radial interaction gives three distinct energies. Since a reflection can exchange any chosen pair, Eq.~\eqref{eq:triangle-polynomial} vanishes exactly when $V$ has a reflection center. This includes $v=0$, for which $V_0=V_1=V_2$ and no loop phase is defined.

\begin{theorem}\label{thm:2}
Consider a translation-invariant $N$-site ring with one particle per species and a real interaction $V(r)$ that depends on their relative displacement.

(i) For a closed path $C$ of nonzero momentum couplings, let $\Phi(C)=\arg\prod_{(k\to k')\in C}(H_K)_{k'k}$. If $V(r)=V(\delta-r)$ for some $\delta$ modulo $N$, every such loop has phase $0$ or $\pi$, and every energy eigenstate that is nondegenerate within its $K$ sector has vanishing momentum and complete-block currents. Conversely, if $\widetilde V(2\pi m/N)\ne0$ for every $m=1,\ldots,N-1$ and every such loop has phase $0$ or $\pi$, then $V$ has a reflection center.

(ii) For $N=3$, suppose the three energies in a given $K$ sector are distinct. If the momentum circulation $J^{(T)}$ vanishes in one eigenstate of that sector, $V$ has a reflection center.

(iii) Under the conditions on the sector in (ii), suppose the three Schmidt weights of the selected eigenstate are distinct. If all its complete-block currents vanish, $V$ has a reflection center.
\end{theorem}

For (i), suppose $V(r)=V(\delta-r)$. Mirror conjugation then commutes with $H$. Reflection and complex conjugation each reverse momentum, so their combination preserves every channel $(k,K-k)$. Within each $K$ sector, mirror conjugation therefore preserves the density operator of any nondegenerate energy eigenstate. Each channel current equals its own negative, so the channel currents and their sums between complete blocks vanish. We can choose the channel phases so that mirror conjugation acts as complex conjugation. This makes all couplings real without changing any loop product.

For the converse, suppose every pair of distinct momenta is coupled and every loop product is real. A direct transfer and a two-step transfer with the same endpoints form a triangle when one path is reversed. The phase of the direct transfer must therefore equal the sum of the two step phases modulo $\pi$. Iterating this relation in steps of $2\pi/N$ gives a Fourier phase linear in the momentum transfer modulo $\pi$. Fourier inversion gives $V(r)=V(\delta-r)$ for some $\delta$ (Appendix~\ref{app:proof:converse}).

\phantomsection\label{par:resolved-continuity}
For the single-state inference in (ii), consider eigenstate $n$ of the triangle in sector $K$. Its three momentum probabilities are stationary, so at each channel the incoming and outgoing currents balance (Appendix~\ref{app:resolved-continuity}). Taking $1\to0$ as positive, the three edges have the same signed current around the circuit,

\[
J_\circ^{(T,n)}
=J_{0\leftarrow1}^{(T,n)}
=J_{1\leftarrow2}^{(T,n)}
=J_{2\leftarrow0}^{(T,n)}.
\]

To find this common value, write $h=H_K$ in the three-channel basis and denote its three energies by $E_{K1},E_{K2},E_{K3}$. The projector onto eigenstate $n$ is

\[
P_n^E=\prod_{m\ne n}
\frac{h-E_{Km}\mathbf 1}{E_{Kn}-E_{Km}}.
\]

The product runs over the other two levels. It acts as the identity on eigenstate $n$ and annihilates each of the other eigenstates. The $1\to0$ current is $2\operatorname{Im}[h_{01}(P_n^E)_{10}]$. The identity term in the projector has no off-diagonal matrix elements. The term linear in $h$ contributes a real multiple of $h_{10}$ to $(P_n^E)_{10}$. Its contribution to the current vanishes because $h_{01}h_{10}=|h_{01}|^2$.

In $h_{01}(h^2)_{10}$, intermediate channels 0 and 1 give $|h_{01}|^2$ times the real diagonal elements $h_{00}$ and $h_{11}$, respectively. Only the path through channel 2 can contribute an imaginary part. Its product is $h_{01}h_{12}h_{20}=(v^3)^*$ because the current orientation runs opposite to the circuit used to define $v^3$. Hence

\begin{equation}
J_\circ^{(T,n)}
=-\frac{2\operatorname{Im}(v^3)}
{\prod_{m\ne n}(E_{Kn}-E_{Km})}.
\label{eq:exact-triangle}
\end{equation}

By part (i), $V$ has a reflection center if it couples every pair of distinct momenta and all loop products are real. On the triangle, the product $v^3$ alone fixes the numerator in Eq.~\eqref{eq:exact-triangle} for all three eigenstates. If the three energies in the chosen $K$ sector are distinct, zero momentum circulation in any one eigenstate therefore implies $\operatorname{Im}(v^3)=0$, the mirror condition in Eq.~\eqref{eq:triangle-polynomial}.

If that eigenstate also has three distinct Schmidt weights $p_k=|c_k|^2$, each momentum mode of $A$ spans a complete block. The block and momentum currents then coincide edge by edge, so (iii) follows from (ii). A confidence interval containing zero bounds the current magnitude but leaves exact reflection symmetry unresolved.

The denominator in Eq.~\eqref{eq:exact-triangle} is negative only for the middle level. When the numerator is nonzero, the middle level thus carries a current opposite to those of the two outer levels. The Gibbs momentum circulation has the sign of the outer-level currents at every finite $T>0$ because the Boltzmann factor is strictly convex [Eq.~\eqref{eq:thermal-exact}]. Appendix~\ref{app:energy-moments} derives Eq.~\eqref{eq:exact-triangle} from energy moments. Appendix~\ref{app:dual-response} relates the current to the energy derivative with respect to $\Phi$ at fixed diagonal energies and $|v|$.

To see why (iii) needs distinct Schmidt weights, consider the triangle with $t_A=t_B=t$, a uniform bond phase of $0.3$ radians for both species, and $(V_0,V_1,V_2)=(0.2,1.7,-0.8)t$. It has loop phase $\Phi=-1.226$ and no reflection center. Its three $K=0$ energies are distinct, and all three eigenstates carry finite momentum circulation (SM Sec.~\ref{SM-case:fixedsector}). Each has $p_{k_1}=p_{k_2}$ and hence zero complete-block current [Fig.~\ref{fig:currents_overview}(c)].

\textit{Linear response to mirror breaking.} Figure~\ref{fig:2}(a) follows the ground-state branch with positive average particle current $j_{\rm avg}$ from Table~\ref{tab:interaction_controls}, with $t_A=t$, $t_B=-t$, and zero added flux. Using the same displacement labels, we keep the on-site attraction $V_0=-8t$ and set $V_1=+\lambda$ and $V_2=-\lambda$. Since $r=(b-a)\bmod 3$, $r=1$ means that $B$ is one site ahead of $A$, and $r=2\equiv-1\pmod 3$ means that $B$ is one site behind. Thus $V(+1)=V_1$ and $V(-1)=V_2$. The reflection $r\mapsto-r$ exchanges these two positions. At $\lambda=0$ they have equal interaction energies, and the quantum undercurrent vanishes. Reversing $\lambda$ interchanges their energies. How rapidly does the undercurrent grow as we move away from the mirror-symmetric point along this branch?

The current from momentum channel $k'$ to $k$ is $J^{(T)}_{k\leftarrow k'}=2\operatorname{Im}[c_k^*(H_K)_{kk'}c_{k'}]$. Changing $\lambda$ changes both the coupling $(H_K)_{kk'}$ and the coherence $c_k^*c_{k'}$ of the eigenstate. For an allowed momentum transfer $q=k-k'=2\pi m/3$, the Fourier factor at $r=2$ is $e^{2iq}=e^{-iq}$. The change in the coupling in Eq.~\eqref{eq:HK} is therefore $(V_1e^{iq}+V_2e^{-iq})/3=\lambda(e^{iq}-e^{-iq})/3$. Thus $H_K=H_K^{(0)}+i\lambda A$, with $A_{kk'}=2\sin(k-k')/3$ real and antisymmetric. The unperturbed matrix $H_K^{(0)}$ is real.

To find the change in the eigenstate, let $\lvert n\rangle$ and $E_n$ be the eigenstates and energies of $H_K^{(0)}$ in the same $K$ sector. Its ground state ($n=0$) is nondegenerate within that sector, so we may choose its channel amplitudes $\mathbf c^{(0)}$ real. First-order perturbation theory weights the admixture of each excited state by its inverse energy gap. With
\[
G_0=\sum_{n>0}\frac{\lvert n\rangle\langle n\rvert}{E_n-E_0},
\qquad
\mathbf x=G_0A\mathbf c^{(0)},
\]
the perturbed amplitudes are $\mathbf c=\mathbf c^{(0)}-i\lambda\mathbf x+O(\lambda^2)$, with $\mathbf x$ real. Substituting the coupling and amplitudes into the current gives
\begin{equation}
\begin{aligned}
J^{(T)}_{k\leftarrow k'}
=2\lambda\Big[&
c^{(0)}_k A_{kk'}c^{(0)}_{k'}\\
&+H^{(0)}_{kk'}
\big(x_kc^{(0)}_{k'}-c^{(0)}_kx_{k'}\big)\Big]
+O(\lambda^2).
\end{aligned}
\label{eq:linresp}
\end{equation}
The first term is the response of the coupling at fixed state. The second is the response of the joint coherence at fixed coupling (Appendix~\ref{app:sec:vodd}). The imaginary correction to $\mathbf c^{(0)}$ changes that coherence at first order, while the momentum probabilities satisfy $|c_k(\lambda)|^2=|c_k^{(0)}|^2+O(\lambda^2)$. The particle-current operator is diagonal in momentum, and for this pure state the momentum probabilities are its Schmidt weights. Thus both $j_{\rm avg}$ and the negativity have zero slope at $\lambda=0$, even though the undercurrent grows linearly.

Equation~\eqref{eq:linresp} gives the same slope $\partial_\lambda J^{(T)}_{0\leftarrow1}=-0.3100$ at $\lambda=0$ in both chiral ground sectors. The two terms contribute in different proportions. Keeping only the coupling term gives relative slope errors of $9.0\%$ at $K=+2\pi/3$ and $46.5\%$ at $K=-2\pi/3$ (SM Sec.~\ref{SM-par:slope-errors}).

Figure~\ref{fig:2}(a) shows the block current on the positive-$j_{\rm avg}$ branch. The three marginal weights remain distinct throughout the scan, and we label the blocks in order of decreasing weight. Near $\lambda=0$, $k_0$ and $k_1$ carry the largest and second-largest weights, respectively, so $J_{1\leftarrow2}=J^{(T)}_{0\leftarrow1}$. Changing $\lambda$ to $-\lambda$ replaces $H_K$ by its complex conjugate in this basis and reverses the current. At $\lambda=0.5t$, the linear estimate is $-0.1550t$ and the exact value is $-0.1547t$, whose magnitude appears in Table~\ref{tab:interaction_controls}.

\leavevmode\phantomsection\label{par:size-scan}A separate two-particle size scan uses $t_A=t_B=t$, fluxes $(0,\pi)$, and a different interaction profile held fixed as $N$ varies. On the positive-$j_{\rm avg}$ branch, the largest absolute block current decreases from $0.156t$ at $N=3$ to $0.034t$ at $N=8$ (SM Sec.~\ref{SM-par:finite-size}).

\phantomsection\label{par:resolution}
\textit{Spectral masking.} Figure~\ref{fig:2}(b) compares two preparations at the same energy of a single Hamiltonian. Here both species have the same hopping $t_A=t_B=t$, the added flux is zero, and $\mathbf V=(-8,0.5,-0.5)t$ has no reflection center. The left-hand spectrum is that of the sector ground state $\boldsymbol{\phi}_1$ at $K_1=2\pi/3$. Why do its two largest weights coincide? Combine reflection and site-basis conjugation on both rings, $\Theta_0=(\mathcal R_0\mathscr K)_A\otimes(\mathcal R_0\mathscr K)_B$, with the species swap $S$. Reflection sends $r=b-a$ to $-r$, and the swap sends it back to $r$. With identical hoppings and fluxes on the two rings, $S\Theta_0$ therefore preserves the Hamiltonian even for this asymmetric interaction.

Within a sector of total momentum $K$, $S\Theta_0$ maps $c_k$ to $c_{K-k}^*$. As shown in Proposition~\ref{app:prop:swap}, a sector-nondegenerate eigenstate is invariant up to phase, so $p_k=p_{K-k}$. Because $S\Theta_0$ exchanges the species, it is not a product antiunitary of the form in Theorem~\ref{thm:1}. At $K_1=2\pi/3$, $k_0$ and $k_1$ share a block. Although the momentum circulation has magnitude $0.1808t$, the currents into and out of $k_2$ cancel, just as they do at $k_0$ in Fig.~\ref{fig:currents_overview}(c). The current between the two blocks therefore vanishes (Proposition~\ref{app:prop:degobs}).

The eigenstate $\boldsymbol{\phi}_2$ at $K_2=4\pi/3$ has the same energy $E\simeq-8.218t$ as $\boldsymbol{\phi}_1$. Any superposition of the two is stationary because both components acquire the same time-dependent phase. We fix the overall phase of each eigenvector by requiring its amplitude at the site pair $a=b=0$ to be real and positive (Appendix~\ref{app:sec:anchoredcross}). The right side of Fig.~\ref{fig:2}(b) shows the Schmidt spectrum of the coherent superposition
\[
\frac12\boldsymbol{\phi}_1+
\frac{\sqrt3}{2}e^{0.4i}\boldsymbol{\phi}_2 .
\]

The superposition has no definite $K$, so the fixed-sector pairing of momentum weights no longer applies. For example, the components $\lvert k_1\rangle_A\lvert k_0\rangle_B$ in $\boldsymbol{\phi}_1$ and $\lvert k_2\rangle_A\lvert k_0\rangle_B$ in $\boldsymbol{\phi}_2$ share the same momentum on $B$. Coherence between them can therefore survive the trace over $B$ as an off-diagonal element of $\rho_A$ in the momentum basis. Diagonalizing $\rho_A$ gives three distinct Schmidt weights, approximately $(0.596,0.322,0.083)$. Evaluating the currents between these three eigenspaces gives $\max_{\alpha\ne\beta}|J_{\alpha\leftarrow\beta}|\simeq0.03586t$. Thus, at the same energy, $\boldsymbol{\phi}_1$ has zero block current while the superposition carries a quantum undercurrent.

\begin{figure*}[t]
\centering
\includegraphics[width=0.90\textwidth]{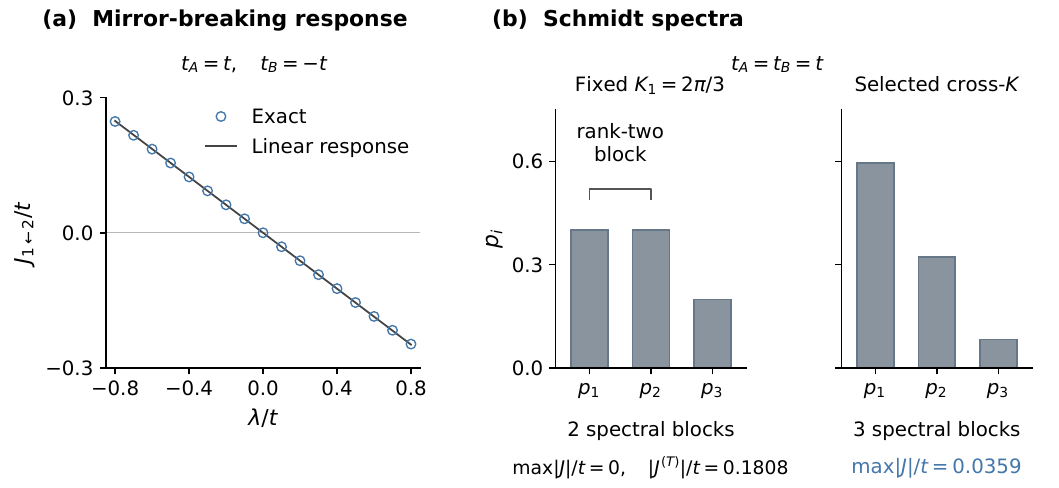}
\caption{Block-current reversal and spectral masking on the triangle. Both panels use one particle per species, uniform hoppings, zero site energies, and zero added flux ($\phi_A=\phi_B=0$).
(a) With $t_A=t$, the minus sign in $t_B=-t$ encodes a fixed $\pi$ shift in the hopping phase on each bond of ring $B$. This gives the two species a relative phase of $\pi$ around the triangle. For $\mathbf V=(-8t,\lambda,-\lambda)$, open circles show the exact block current $J_{1\leftarrow2}$ on the ground branch with $j_{\rm avg}>0$. Blocks 1 and 2 carry the largest and second-largest marginal weights. The line gives the linear response $J_{1\leftarrow2}/t\simeq-0.3100\,\lambda/t$ from Eq.~\eqref{eq:linresp}.
(b) The two stationary states have the same energy under a common Hamiltonian with $t_A=t_B=t$ and $\mathbf V=(-8,0.5,-0.5)t$. The bars show the eigenvalues of $\rho_A$ in descending order, counting multiplicities. For $\boldsymbol{\phi}_1$ at $K_1=2\pi/3$ (left), the two equal weights under the bracket sum to the probability of a single rank-two block. The two momentum currents across its boundary cancel, so $J=0$ even though $|J^{(T)}|/t=0.1808$. The state $\boldsymbol{\phi}_2$ at $K_2=4\pi/3$ is degenerate with $\boldsymbol{\phi}_1$. We take the amplitude at $a=b=0$ to be real and positive for both eigenvectors (Appendix~\ref{app:sec:anchoredcross}). The right-hand spectrum is that of the coherent superposition $\tfrac12\boldsymbol{\phi}_1+\tfrac{\sqrt3}{2}e^{0.4i}\boldsymbol{\phi}_2$. This superposition has three distinct marginal weights, one per complete block, and $\max|J|/t\simeq0.0359$.}
\label{fig:2}
\end{figure*}

\textit{Incoherent mixing of the chiral ground states.} Return to the mirror-asymmetric triangle of Fig.~\ref{fig:2}(a) and Table~\ref{tab:interaction_controls}, with $t_A=-t_B=t$, $(V_0,V_1,V_2)=(-8,0.5,-0.5)t$, and zero added flux. Let $\rho_+$ and $\rho_-$ denote its two chiral ground states. Both carry the same oriented momentum circulation $J^{(T)}_\circ=J^{(T)}_{0\leftarrow1}\simeq-0.1547t$. At fixed $H$ and fixed momentum projectors, Eq.~\eqref{eq:Fourier-current} is linear in the state. Hence $J^{(T)}_\circ$ has this same value throughout the stationary family $\rho(w)=w\rho_++(1-w)\rho_-$, $0\le w\le1$.

Both pure states have their largest marginal weight at $k_0$. The two states exchange the weights at $k_1$ and $k_2$, so $p_{k_1}(w)-p_{k_2}(w)=(2w-1)[p_{k_1}(1)-p_{k_2}(1)]$. For $w\ne1/2$ each mode spans one block. At $w=1/2$ these weights coincide. The two modes span one block, and the signed currents across its boundary cancel [Fig.~\ref{fig:currents_overview}(c)]. Thus
\[
\max_{\alpha\ne\beta}|J_{\alpha\leftarrow\beta}[\rho(w)]|
 =\begin{cases}
 |J^{(T)}_\circ|,& w\ne 1/2,\\
 0,& w=1/2 .
 \end{cases}
\]
The largest absolute current between complete blocks drops discontinuously to zero at equal mixing, even though the state varies continuously and the momentum circulation is constant. On both sides of $w=1/2$, $k_0$ carries the largest weight. The mode with the second-largest weight switches between $k_1$ and $k_2$. The corresponding currents into $k_0$, $J^{(T)}_{0\leftarrow1}$ and $J^{(T)}_{0\leftarrow2}$, are equal and opposite. Thus $J_{1\leftarrow2}$ changes sign while each momentum current retains its direction.

\textit{Circulation at thermal equilibrium.} At zero added flux the equal mixture is the $T\to0$ limit of the Gibbs state $\rho_\beta=e^{-\beta H}/Z$, with $\beta=1/T$, $k_{\rm B}=1$, and $Z=\operatorname{Tr}e^{-\beta H}$ summed over all three total-momentum sectors. Time reversal acts by complex conjugation in the site basis. It exchanges the two ground states and preserves both their equal mixture and the finite-temperature Gibbs state, forcing $j_{\rm avg}=0$. It also exchanges $k_1$ and $k_2$, giving equal marginal weights and hence zero complete-block current. For the oriented momentum circulation $J^{(T)}_\circ=J^{(T)}_{0\leftarrow1}$, time reversal changes the sign of the imaginary part in the current and reverses the momentum cycle through $k\mapsto-k$. The two sign changes leave the circulation invariant. Spatial reflection reverses the cycle once. On a mirror-symmetric ring, reflection combined with complex conjugation fixes each momentum and forces every Gibbs-state momentum current to vanish at any applied flux (Proposition~\ref{app:prop:mixed}).

On the asymmetric triangle at $T=0.5t$ and zero added flux, the Gibbs state carries $J^{(T)}_\circ=-0.1587t$ with zero complete-block current (SM Table~\ref{SM-tab:zero_current_mixtures}). Its momentum circulation exceeds $0.11t$ in magnitude at all 50 sampled temperatures over $0.02\le T/t\le3$ (SM Fig.~\ref{SM-fig:thermal-witness}). At $T=0.5t$, adding $\phi_B=10^{-6}$ splits the $k_1$ and $k_2$ probabilities by only $1.13\times10^{-8}$. The fixed momentum current varies smoothly and retains its quoted value. The exact spectrum now has three blocks with maximum current magnitude $0.1587t$. An experiment that resolves only the pair's gap to $k_0$ measures zero net current across that boundary at either flux (Appendix~\ref{app:mixed}). Certifying the individual edge requires resolving the much smaller gap within the pair.

How rapidly does the momentum circulation decay at high temperature? Consider a translation-invariant triangle with one particle per species and an interaction $V(b-a)$. In each sector $K$, write $h=H_K$ and expand $e^{-\beta h}$ in the current on the $1\to0$ edge. The identity has zero off-diagonal element. At first order, the path from 0 to 1 and back gives the real product $h_{01}h_{10}=|h_{01}|^2$. At second order, $h_{01}(h^2)_{10}$ includes a path through the third momentum. As in Eq.~\eqref{eq:exact-triangle}, its product is $h_{01}h_{12}h_{20}=(v^3)^*$, where $v=\widetilde V(2\pi/3)$ is the coupling along $0\to1\to2\to0$. The factor $1/2$ in the quadratic term cancels the factor 2 in the current. Each of the three sectors contributes the same imaginary part, and $Z=9$ at $\beta=0$. Thus
\begin{equation}
\begin{aligned}
J^{(T)}_\circ
&=-\frac{\beta^2}{3}\operatorname{Im}(v^3)+O(\beta^3)\\
&=-\frac{\beta^2}{3}|v|^3\sin\Phi+O(\beta^3),
\end{aligned}
\label{eq:highT}
\end{equation}
where $\Phi=\arg(v^3)$ for $v\ne0$. The coefficient of $1/T^2$ depends only on the interaction. For the triangle in Table~\ref{tab:interaction_controls} with three distinct $V_r$, it is $-2.045t^3$. The hopping dispersions and applied fluxes enter the diagonal energies and can affect the circulation at higher orders. Appendix~\ref{app:energy-moments} relates the loop product to the second energy moment of the current, and Appendix~\ref{app:thermal} derives the factor $1/3$ from the sum over sectors and the full partition function.

To see why the middle level in Eq.~\eqref{eq:exact-triangle} cannot reverse the high-temperature direction as the system cools, first take three distinct energies in each sector. The Gibbs average is
\[
J^{(T)}_\circ(\beta)
=\frac{1}{Z}\sum_{K,n}e^{-\beta E_{Kn}}J^{(T,n)}_\circ(K).
\]
In each sector, factoring $-2\operatorname{Im}(v^3)/Z$ out of the sum over levels leaves the second divided difference of the Boltzmann factor $f_\beta(E)=e^{-\beta E}$,
\[
f_\beta[E_{K1},E_{K2},E_{K3}]
=\sum_{n=1}^{3}
\frac{e^{-\beta E_{Kn}}}{\prod_{m\ne n}(E_{Kn}-E_{Km})}.
\]
The exact thermal circulation is therefore
\begin{equation}
J^{(T)}_\circ(\beta)
=-\frac{2\operatorname{Im}(v^3)}{Z}
\sum_K f_\beta[E_{K1},E_{K2},E_{K3}].
\label{eq:thermal-exact}
\end{equation}

For $\beta>0$, the divided difference equals $\tfrac12 f_\beta''(\xi)$ for some energy $\xi$ between the lowest and highest levels of the sector. Since $f_\beta''(\xi)=\beta^2e^{-\beta\xi}>0$, the factor multiplying the common numerator is positive in every sector, including at coincident energies by continuous extension (Appendix~\ref{app:thermal}). Equation~\eqref{eq:thermal-exact} therefore proves that at every finite $T>0$ the circulation in each sector has the sign of $-(V_0-V_1)(V_0-V_2)(V_1-V_2)$ [Eq.~\eqref{eq:triangle-polynomial}]. When the three interaction energies are distinct, exchanging any two reverses the circulation. If two coincide, the circulation vanishes. Varying only the interaction loop phase $\Phi$ at fixed $T$, diagonal energies, and $|v|$ gives the thermodynamic response $J^{(T)}_\circ=\partial F/\partial\Phi$, where $F=-T\ln Z$ (Appendix~\ref{app:dual-response}).

\phantomsection\label{par:separable-true}
\textit{Quantum undercurrents in separable Gibbs states.} For two qutrits, a joint purity $\operatorname{Tr}\rho^2\le1/8$ suffices to establish separability~\cite{GurvitsBarnum2002}. At zero added flux and $T=12.74t$, the asymmetric triangle satisfies this bound and carries a momentum circulation $J^{(T)}_\circ=-0.01205t$. Its equal weights at $k_1$ and $k_2$ still give $J=0$. With the same hoppings and interaction, take $(\phi_A,\phi_B)=(0.2,0)$ and $T=20t$. The joint purity is approximately $0.1166$, and the three marginal weights are now distinct, $(0.3671,0.3183,0.3147)$. Each mode spans a complete block, giving $J_\circ=J^{(T)}_\circ\simeq-0.005022t$ (Appendix~\ref{app:separable} and SM Sec.~\ref{SM-sec:correlation-moments}). Dephasing between these blocks removes $C_{\rm spec}=0.01918$ nats of mutual information. The single-edge lower bound from Eq.~\eqref{eq:correlation-bound} is $1.75\times10^{-6}$ nats, about four orders of magnitude below the full loss in this example. This separable state therefore carries a quantum undercurrent at thermal equilibrium.

\section{What a triangle snapshot measures}\label{sec:snapshot-readout}

Can joint position snapshots reveal the momentum circulation of both separable Gibbs states in Sec.~\ref{par:separable-true}? Consider any stationary, translation-invariant state on a uniform three-site ring with one particle per species. We take $k_1\to k_0\to k_2\to k_1$ as the positive direction around the three momentum modes of $A$ and use the actual ring Hamiltonian ($H_{\rm cal}=H$). The probability at each mode is constant. Its inflow therefore balances its outflow, and the three currents along this cycle have the same signed value $J^{(T)}_\circ$.

For each observed pair, a position image records site $a$ for $A$ and site $b$ for $B$. Their relative displacement $r=(b-a)\bmod 3$ tells us whether $B$ is at the same site label as $A$ ($r=0$), one site ahead ($r=1$), or one site behind ($r=2$).

Since the three oriented current operators have the same expectation value, we can use their average to measure the circulation. The uniform one-body terms are diagonal in momentum, so only the interaction $V(b-a)$ couples distinct modes. On each oriented edge, the momentum of $A$ changes by $-2\pi/3$ modulo $2\pi$. At this fixed momentum transfer, the Fourier phase factors for any two distinct sites of $A$ sum to zero over the three destination momenta. The interaction leaves the site of $B$ unchanged, so the average current operator is diagonal in the joint position basis. Its value on $|a,b\rangle$ is a weight $w_r$ that depends only on the displacement (Appendix~\ref{app:snapshot}). Writing $P_r=\sum_a\langle a,a+r|\rho|a,a+r\rangle$ for the probability of that displacement, we obtain
\begin{equation}
\begin{aligned}
J^{(T)}_\circ
&=\tfrac13\bigl(J^{(T)}_{0\leftarrow1}
               +J^{(T)}_{2\leftarrow0}
               +J^{(T)}_{1\leftarrow2}\bigr)\\
&=\sum_{r=0}^{2}w_rP_r,\\
(w_0,w_1,w_2)
&=\frac{\sqrt{3}}{9}\bigl(V_2-V_1,\,V_0-V_2,\,V_1-V_0\bigr).
\end{aligned}
\label{eq:snapshot}
\end{equation}

The calibrated interaction energies $V_0,V_1,V_2$ thus assign a signed weight to each displacement. If $n_r$ of $M$ independently sampled pairs have displacement $r$, the mean $\sum_r w_r n_r/M$ estimates $J^{(T)}_\circ$. All pairs are measured in the same position basis. For an arbitrary state on the same ring, the weighted sum $\sum_r w_rP_r$ still gives the oriented average of the three fixed-mode currents of Eq.~\eqref{eq:Fourier-current}. Site-resolved imaging has been demonstrated for individual spin species in a programmable fermion array by Yan \textit{et al.}~\cite{Yan2022} and in a bilayer quantum gas by Preiss \textit{et al.}~\cite{Preiss2015}. SM Sec.~\ref{SM-sec:snapshot} bounds the effects of finite counts, interaction calibration, and detection errors.

To determine whether the circulation in Eq.~\eqref{eq:snapshot} is a quantum undercurrent, we measure the momentum of $A$ on independent copies of the same state. Separate position and momentum measurements have resolved two-particle correlations in a fermionic double well~\cite{Bergschneider2019}. Translation symmetry of the prepared state makes $\rho_A$ diagonal in momentum. Counts give only its diagonal entries. Without verified symmetry, the identification requires an independent check of off-diagonal elements (SM Sec.~\ref{SM-sec:thermal-readout}). For a diagonal marginal, three distinct, resolved probabilities identify each mode as a complete block. The snapshot then gives the undercurrent on each oriented edge. Modes with equal probabilities share a block.

To see what the momentum measurement adds, consider a triangle with $(V_0,V_1,V_2)=(-8,-1,-0.5)t$, $t_A=t$, and $t_B=0.7t$. The ordering of these interaction energies gives positive Gibbs circulation by Eq.~\eqref{eq:thermal-exact}. At $T=t$ and $\phi_B=0$, changing only $\phi_A$ from zero to $1\,\mathrm{rad}$ leaves the weighted mean in Eq.~\eqref{eq:snapshot} nearly unchanged, with $J^{(T)}_\circ\simeq+0.080t$ at both fluxes (SM Table~\ref{SM-tab:ring-examples} and SM Sec.~\ref{SM-sec:thermal-readout}). At zero flux, time reversal gives $p_{k_1}=p_{k_2}$. Probability enters their common block from $k_0$ along one edge and leaves along the other, giving zero net current between the two blocks. At $1\,\mathrm{rad}$ the three probabilities differ. Once independent momentum measurements resolve them, the positive weighted mean identifies a quantum undercurrent from $k_1$ to $k_0$.

\leavevmode\phantomsection\label{par:gap-resolution}Close to zero flux, the smallest gap $\Delta p$ between momentum probabilities sets the required resolution. With ideal readout, $M$ independent momentum measurements give simultaneous confidence intervals whose half-width scales as $M^{-1/2}$. At fixed bounds on the probabilities of false distinction and missed detection, a sample size proportional to $1/(\Delta p)^2$ therefore suffices to resolve all three weights when $\Delta p>0$ [SM Eqs.~\eqref{SM-eq:gaptest} and~\eqref{SM-eq:gappower}]. If only the gap from the pair to the third mode is resolved, stationary balance still gives zero net current across that boundary [Eq.~\eqref{eq:continuity}]. The position data give $J^{(T)}_\circ$, but an unresolved splitting within the pair leaves open whether its modes belong to different blocks.

\leavevmode\phantomsection\label{par:zero-current-entanglement}A phase flip gives an independent test of the cancellation across a degenerate block. We return to the mirror-asymmetric interaction in Table~\ref{tab:interaction_controls} with $t_A=-t_B=t$ and zero added flux. At $T=0.5t$, the Gibbs state carries $J^{(T)}_\circ=-0.1587t$, and modes $k_1$ and $k_2$ share a block. After a phase flip on mode $k_0$ of $A$, the probabilities of $k_1$ and $k_2$ have equal and opposite initial slopes. The total probability of their block therefore has zero initial slope [Eq.~\eqref{eq:kick} and SM Sec.~\ref{SM-par:gibbs-slopes}].

Although the net current between the two blocks vanishes, this Gibbs state is entangled. Its negativity is $\Neg=0.2689$. On independent copies, local site-pair rotations followed by position imaging give a predicted lower bound of $0.2671$ on $\Neg$ (SM Sec.~\ref{SM-sec:witness}).

\leavevmode\phantomsection\label{par:single-edge-test}One can also check a single momentum-edge current directly. Local basis rotations have resolved currents on real-space bonds~\cite{Impertro2024} and on the four bonds of an isolated two-atom plaquette~\cite{Impertro2025}. For the triangle we propose mapping momenta to sites with a calibrated lattice Fourier transform~\cite{Roth2026}, then measuring the coherence on the chosen edge in each occupied sector (SM Sec.~\ref{SM-par:single-edge}).

For a cold-atom test of the position readout in Eq.~\eqref{eq:snapshot}, we turn from the Gibbs preparations to a selected chiral ground state of two triangular rings in the twisted geometry of Fig.~\ref{fig:bilayer-mirror}. Many copies of the same locally twisted triangle pair could be prepared in parallel, with tunneling in each layer patterned as in a trimerized kagome optical lattice~\cite{Barter2020}. If neighboring copies are effectively isolated, a single site- and layer-resolved image would yield one relative displacement from each copy retaining one atom in each layer.

Guardado-Sanchez \textit{et al.} measured the attraction between Rydberg-dressed atoms at two in-plane separations~\cite{Guardado2021}. Assuming the same radial interaction within and between layers, we extrapolate from these measurements to estimate the interaction energies $V_r$ at the three interlayer separations. At $t_A=-t_B=t$ and zero added flux, we select the member of the ground-state doublet with positive mean particle current $j_{\rm avg}$. Its three marginal weights are distinct, so the predicted momentum current $J^{(T)}_{0\leftarrow1}=-0.01745t$ is a quantum undercurrent from $k_0$ to $k_1$.

To estimate $J^{(T)}_\circ$, we seek a two-sided 95\% confidence interval with a half-width below half the predicted signal magnitude. With calibrated position weights and ideal detection, about $1.2\times10^4$ independent relative-displacement outcomes from accepted atom pairs suffice. If shared fluctuations correlate copies within an image, we would use independent images as the sampling units for a distribution-free bound. Momentum measurements and calibrations use separate trials (SM Sec.~\ref{SM-sec:thermal-readout}).

The test requires calibrating the three interaction energies and the opposite hopping signs. Pair loss reduces the sample size. If survival depends on position, snapshots estimate the mean weight $w_r$ among surviving pairs. Inferring the original circulation requires a bound on selection bias [SM Eq.~\eqref{SM-eq:snapshot-error}]. SM Sec.~\ref{SM-sec:thermal-readout} gives the lifetime estimate and its assumptions.

\section{Summary and outlook}\label{sec:discussion}

At fixed $H$, the three separable stationary states in Table~\ref{tab:matched-states} have identical marginals and equal discord on $A$, yet carry opposite currents or zero current on the same edge. In one state the imaginary coherence lies on a pair that $H$ leaves uncoupled. In the other two it has opposite signs on the coupled pair $|11\rangle,|22\rangle$. Flipping block 1 distinguishes the three cases through the initial slope of the block-2 probability. A nonzero slope certifies discord on $A$. The current magnitude and interaction strength give lower bounds on coherence across blocks and, for pure joint states, on entanglement entropy (Sec.~\ref{sec:correlation-edges}). The separable states carrying current in Table~\ref{tab:matched-states} and the entangled Gibbs state with zero block current in Sec.~\ref{par:zero-current-entanglement} show that entanglement is neither necessary nor sufficient for an undercurrent in a mixed stationary state.

On the triangle, the ordering of three distinct interaction energies fixes the Gibbs circulation direction in every total-momentum sector at finite $T>0$ [Eq.~\eqref{eq:thermal-exact}]. For the two Gibbs states compared in Sec.~\ref{sec:snapshot-readout} ($t_B=0.7t$, $T=t$), the weighted mean in Eq.~\eqref{eq:snapshot} gives nearly the same momentum circulation. Only one of these states carries a quantum undercurrent. At zero flux, time reversal places $k_1$ and $k_2$ in one block. Two momentum currents cross its boundary in opposite directions and cancel, as required by Theorem~\ref{thm:1}. At $\phi_A=1\,\mathrm{rad}$, each mode spans a complete block. Once independent momentum measurements resolve the three distinct marginal weights, the position readout identifies a quantum undercurrent from $k_1$ to $k_0$.

Even when $p_{k_1}\ne p_{k_2}$, combining $k_1$ and $k_2$ in the momentum readout leaves only two groups on the triangle. The two signed currents into $k_0$ cancel by stationarity, so this grouping would hide the undercurrent at $\phi_A=1\,\mathrm{rad}$. On larger rings, three or more resolved groups could support measurable circulation despite unresolved internal splittings.

Once the blocks are resolved, a phase flip tests the direction of flow on a chosen edge. For the Hamiltonian in Eq.~\eqref{eq:dark-H}, flipping level 1 makes the level-2 probability initially rise for $|\Psi_+\rangle$ and fall for $|\Psi_-\rangle$ [Fig.~\ref{fig:dark-readout}(b)].

To test whether this reversal persists with a partly characterized native two-qutrit interaction, verify that both preparations are stationary under the same $H$, have matching marginals, and have levels 1 and 2 as distinct complete blocks of $A$. Flip level 1 and monitor the pre-pulse level-2 projector at short delays under $H$. Multiplying each calibrated initial slope in physical time by $\hbar/2$ gives the pre-flip current from level 2 to level 1 [Eq.~\eqref{eq:kick}]. Initial slopes of opposite sign would reveal opposite directions of flow in two stationary states that neither marginal can distinguish.

\section*{Acknowledgments}

This work is supported by the Higher Education Sprout Project funded by the National Science and Technology Council, and the Ministry of Education in Taiwan. DWW is supported under the Grant NSTC 113--2112-M-007-036.

\section*{AI Use Disclosure}

We asked OpenAI ChatGPT (\mbox{GPT-6.2 Astra} and \mbox{GPT-6.3 Astra}) to edit the English, fill in intermediate steps and improve the rigor of mathematical derivations, check the logic of our arguments, and help write code. Both authors reviewed the text, checked the derivations, reasoning, and code, and revised the AI-assisted material. We made all final scientific judgments and each take full responsibility for the paper.

\section*{Data availability}

The \href{https://github.com/ToelUl/quantum-undercurrents/releases/tag/v0.29-r5}{numerical supplement (v0.29-r5)} on GitHub includes code, model inputs, simulated calibration counts, and reference results. It explains how to replay the archived results and regenerate the seed-0 samples. The Supplemental Material specifies the measurement settings and calibration assumptions.

\appendix
\addtocontents{toc}{\protect\ArxivTocRange{nav:appendices}{nav:app-end}}
\phantomsection\label{nav:appendices}
\addcontentsline{toc}{section}{\protect\numberline{}Appendices}
\addtocontents{toc}{\protect\ArxivTocDetails}
\ArxivAppendixLevels
\renewcommand{\theproposition}{\Alph{section}.\arabic{proposition}}
\section{Spectral-block currents and their basic properties}\label{app:sec:defs}
Section~\ref{sec:internal} uses the continuity law derived below. Appendix~\ref{app:sec:dark} constructs the fixed-marginal pair of Fig.~\ref{fig:1}, and Appendix~\ref{app:kick} derives its general phase-flip readout.

\subsection{Spectral projectors and continuity}\label{app:continuity}
The net current into a complete marginal eigenspace gives the rate of change of its probability, as stated in Eqs.~\eqref{eq:J} and \eqref{eq:continuity}. We use $\hbar=1$ except where physical time units are restored.

Throughout, $\mathcal H=\HA\otimes\HB$ is finite dimensional, $H$ is a Hermitian operator on $\mathcal H$, and $\rho$ is a density matrix (pure or mixed) with reduced state $\rho_A=\Tr_B\rho$. We write the spectral decomposition
\begin{equation}
\rho_A=\sum_{n} p_n P_n,\qquad p_1>p_2>\dots\ \text{(distinct eigenvalues)},
\label{app:eq:spec}
\end{equation}
where $P_n$ is the spectral projector of $\rho_A$ for eigenvalue $p_n$, and set $\Pi_n\equiv P_n\otimes\mathbf{1}_B$.

\begin{definition}[Spectral-block currents]\leavevmode\label{app:def:J}
For $\rho$, $H$ and the decomposition~\eqref{app:eq:spec}, the current from complete marginal block $m$ to block $n$ is
\begin{equation}
J_{n\leftarrow m}[\rho,H]\equiv 2\,\Img\Tr\!\left(\rho\,\Pi_n H\,\Pi_m\right).
\label{app:eq:Jdef}
\end{equation}
\end{definition}

Equation~\eqref{app:eq:Jdef} involves only spectral projectors, so it is basis independent and needs no phase convention. For a pure state with distinct positive Schmidt weights, every occupied block is one Schmidt channel. Writing $\ket\Psi=\sum_n s_n\ket{u_n}\ket{w_n}$ with $s_n>0$, we have $\Pi_n\ket\Psi=s_n\ket{u_nw_n}$, so that
\begin{equation}
\begin{aligned}
J_{n\leftarrow m}&=2\,\Img\!\left(s_nH_{nm}s_m\right),\\
H_{nm}&=\bra{u_nw_n}H\ket{u_mw_m}.
\end{aligned}
\label{app:eq:Jpure}
\end{equation}
This is the single-channel current in Eq.~\eqref{eq:channel}. Rephasing $\ket{u_n}\to e^{i\alpha_n}\ket{u_n}$ and $\ket{w_n}\to e^{i\beta_n}\ket{w_n}$ changes the coefficients to $c_n=s_ne^{-i(\alpha_n+\beta_n)}$ and leaves $2\Img(c_n^*H_{nm}c_m)$ unchanged.

\begin{proposition}[Continuity equation]\label{app:prop:cont}
Let $\rho(t)$ evolve under $H$. Fix a time $t$ and an eigenvalue $p_n$ of $\rho_A(t)$ with multiplicity $d_n$. Let $P_n(s)$ project onto the group of eigenspaces that evolves from this eigenspace. Its total probability is $q_n(s)=\Tr[\rho_A(s)P_n(s)]$. Then, at $s=t$,
\begin{equation}
\dot q_n=\sum_m J_{n\leftarrow m},\qquad J_{n\leftarrow m}=-J_{m\leftarrow n},\qquad J_{n\leftarrow n}=0 ,
\label{app:eq:cont}
\end{equation}
where the sum runs over all blocks, including the kernel block $P_0$ ($p_0=0$), whose currents vanish. If the multiplicity $d_n$ stays constant along the evolution, $\dot p_n=\dot q_n/d_n$; for a nondegenerate eigenvalue, $\dot p_n=\sum_mJ_{n\leftarrow m}$.
\end{proposition}
\begin{proof}
At $s=t$, $\dot q_n=\Tr(\dot\rho_AP_n)+\Tr(\rho_A\dot P_n)$. The second term vanishes: $P_n\dot P_nP_n=0$ and $(\mathbf{1}-P_n)\dot P_n(\mathbf{1}-P_n)=0$, while $\rho_A$ is block diagonal with respect to $P_n$. Hence $\dot q_n=-i\Tr([H,\rho]\Pi_n)$. Set $z=\Tr(\rho\Pi_nH)$. Cyclicity gives $\Tr(\Pi_n\rho H)=\Tr(\rho H\Pi_n)=z^*$, so $\dot q_n=-i(z-z^*)=2\Img z$. Inserting $\sum_m\Pi_m=\mathbf{1}$ to the right of $H$ yields Eq.~\eqref{app:eq:cont}. The kernel block contributes nothing: $\Tr(\rho\Pi_0)=0$ and $\rho\ge0$ imply $\rho\Pi_0=0$. Antisymmetry follows from $\Tr(\rho\Pi_mH\Pi_n)^*=\Tr(\Pi_nH\Pi_m\rho)=\Tr(\rho\Pi_nH\Pi_m)$.
\end{proof}

\subsection{Relation to established projector currents}
\label{app:projector-correspondence}
Equation~\eqref{eq:J} specializes the projector current introduced in Sec.~\ref{par:intro-projector} to the full eigenspaces of $\rho_A$. For a smooth orthogonal resolution $\{\Pi_\alpha(t)\}$, the moving-projector current can be written in density-operator notation as
\begin{equation}
\begin{aligned}
\mathcal J_{\alpha\leftarrow\beta}
={}&2\Img\Tr(\rho\Pi_\alpha H\Pi_\beta)\\
&+\Tr[\rho(\dot\Pi_\alpha\Pi_\beta
             -\dot\Pi_\beta\Pi_\alpha)].
\end{aligned}
\label{app:eq:moving-projector-current}
\end{equation}
For pure $\rho$, this is the moving-projector current of Bacciagaluppi and Dickson (published 1999, Eq.~(86) in their 1997 preprint)~\cite{BacciagaluppiDickson1997}. Their preprint Eq.~(71) gives the fixed-projector limit. The trace form follows by linearity. The mixed-state Hamiltonian term also appears in the numerator of the jump-rate formula in the 2004 preprint in Ref.~\cite{Durr2005}, Eq.~(94), before taking its positive part and dividing by the source probability.

On a smooth interval of fixed spectral ranks, set $\Pi_\alpha=P_\alpha\otimes\mathbf1_B$. For $\alpha\ne\beta$, differentiating $P_\alpha P_\beta=0$ gives $P_\beta\dot P_\alpha P_\beta=0$. Since $[\rho_A,P_\beta]=0$, cyclicity yields
\begin{equation}
\begin{aligned}
\Tr[\rho\dot\Pi_\alpha\Pi_\beta]
&=\Tr_A(\rho_A\dot P_\alpha P_\beta)\\
&=\Tr_A(\rho_A P_\beta\dot P_\alpha P_\beta)=0.
\end{aligned}
\label{app:eq:projector-motion-zero}
\end{equation}
The term with exchanged indices vanishes as well, so $\mathcal J_{\alpha\leftarrow\beta}=J_{\alpha\leftarrow\beta}$. For a crossing followed through an isolated spectral cluster of fixed total rank, the same argument applies to the cluster projector. Complete instantaneous eigenspaces at the crossing and finer analytically continued branches retain the distinct resolutions described in Sec.~\ref{sec:internal}. The readout in Sec.~\ref{sec:kick} measures the signed current of Eq.~\eqref{eq:J} at the chosen complete-eigenspace resolution.

\subsection{Interaction contribution and pure-state bound}\label{app:purebound}
For the currents in Eq.~\eqref{eq:J} and the continuity law in Eq.~\eqref{eq:continuity}, terms acting on only one subsystem contribute no current between distinct marginal blocks. We use this fact to derive the pure-state bound in Eq.~\eqref{eq:purity} using only the interaction Hamiltonian.

\begin{proposition}[Only the interaction contributes]\label{app:prop:local}
Write $H=H_A\otimes\mathbf{1}+\mathbf{1}\otimes H_B+H_{AB}$. For $n\neq m$, $J_{n\leftarrow m}[\rho,H]=J_{n\leftarrow m}[\rho,H_{AB}]$.
\end{proposition}
\begin{proof}
First, $\Tr(\rho\,\Pi_n(H_A\otimes\mathbf{1})\Pi_m)=\Tr(\rho_AP_nH_AP_m)=\Tr(P_m\rho_AP_nH_A)=p_n\Tr(P_mP_nH_A)=0$. Second, $\Tr(\rho\,\Pi_n(\mathbf{1}\otimes H_B)\Pi_m)=\Tr(\rho\,(P_nP_m\otimes H_B))=0$.
\end{proof}

\begin{proposition}[Schmidt currents certify entanglement of pure states]\label{app:prop:purity}
Let $\rho=\ket\Psi\bra\Psi$ be pure, with arbitrary Schmidt degeneracies, and write $H=H_A\otimes\mathbf{1}+\mathbf{1}\otimes H_B+H_{AB}$. For $q_n=\Tr(\rho_AP_n)$,
\begin{equation}
\sum_{n<m}J_{n\leftarrow m}^{\,2}\le2\|H_{AB}\|_\infty^2(1-\Tr\rho_A^2).
\label{app:eq:purity}
\end{equation}
For $\|H_{AB}\|_\infty>0$ this is the lower bound in main-text Eq.~\eqref{eq:purity}.
\end{proposition}
\begin{proof}
Set $|\psi_n\rangle=\Pi_n|\Psi\rangle$, so $\langle\psi_n|\psi_n\rangle=q_n=d_np_n$. Proposition~\ref{app:prop:local} and Cauchy--Schwarz imply $|J_{n\leftarrow m}|\le2\|H_{AB}\|_\infty\sqrt{q_nq_m}$. Hence $\sum_{n<m}J^2\le2\|H_{AB}\|_\infty^2(1-\sum_nq_n^2)$. Since $\sum_nq_n^2=\sum_nd_n^2p_n^2\ge\sum_nd_np_n^2=\Tr\rho_A^2$, the result follows. For rank-one blocks $q_n=p_n$, recovering the single-channel proof. The undivided inequality also covers $H_{AB}=0$.
For $L_J$ defined below Eq.~\eqref{eq:purity}, Jensen's inequality for $-\ln x$ and Eq.~\eqref{app:eq:purity} give $S(\rho_A)\ge-\ln\Tr\rho_A^2\ge-\ln(1-L_J)$.
\end{proof}

For mixed states the marginal linear entropy alone cannot certify entanglement between $A$ and $B$. Product states have $J=0$ because $P_m\rho_AP_n=0$ for $m\ne n$, but the separable mixtures in Table~\ref{tab:matched-states} can carry current.

\subsection{Stationary cycles and the three-channel construction}\label{app:cycles}
Stationarity permits circulation only when the block graph supports a cycle. This supplies the construction in Sec.~\ref{sec:internal} and Fig.~\ref{fig:1}.

\begin{remark}[Stationary circulation, cycle space and edge weights]\label{app:rem:hodge}
For a stationary state, Eq.~\eqref{app:eq:cont} gives $\sum_mJ_{n\leftarrow m}=0$ at each of the $r$ occupied blocks. The current is therefore divergence free, with inflow balancing outflow at every block. On the complete graph of these blocks, antisymmetry leaves one signed current per edge. Since the graph is connected, the $r$ balance equations impose $r-1$ independent constraints on the $r(r-1)/2$ edge currents. The space of circulations allowed by these constraints has dimension $(r-1)(r-2)/2$, the first Betti number of the graph. A nonzero stationary circulation therefore requires $r\ge 3$.

More generally, on a chosen weighted graph we write $J=J^{\nabla}+J^{\rm cyc}$. The first term $J^{\nabla}$ is the weighted gradient of a scalar function on the vertices. It has the same net inflow as $J$ at every block, so the remainder $J^{\rm cyc}$ is divergence free. SM Sec.~\ref{SM-sec:capacity} defines the graph, inner product and projection used for the norm comparisons. For full-rank $\rho_A$, Eq.~\eqref{app:eq:cont} and $S=-\sum_nq_n\ln p_n$ give the subsystem-entropy rate $\dot S=\sum_{n<m}J_{n\leftarrow m}\ln(p_m/p_n)$. The coefficient of $-\ln p_n$ in this sum is the net inflow into block $n$, so $J^{\rm cyc}$ contributes nothing to $\dot S$ for any choice of edge weights. For pure global states, $S$ is the entanglement entropy, and this rate reduces to the entangling-rate expression of Refs.~\cite{Dur2001,Bravyi2007}.
\end{remark}

\subsubsection{Stationary circulation as a zero mode}\label{app:zero-mode}
For a pure state with distinct positive Schmidt weights, Eq.~\eqref{eq:channel} expresses each probability slope as the sum of its incoming currents. Writing the probabilities as squared amplitudes gives a zero-mode condition when all these sums vanish.

\begin{proposition}[Amplitude balance]\label{app:prop:cyc}
Consider a differentiable pure-state trajectory generated by the physical Hamiltonian $H$, on an interval with constant Schmidt rank $r$ and distinct positive Schmidt weights. Write $\ket\Psi=\sum_{n=1}^r s_n\ket{u_nw_n}$ with $s_n=\sqrt{p_n}>0$, and define the instantaneous Schmidt-basis matrix and an auxiliary matrix by
\begin{equation}
\begin{aligned}
h^{\rm S}_{nm}&=\bra{u_nw_n}H\ket{u_mw_m},\\
h^{\rm S}&=R^{\rm S}+iA^{\rm S},\qquad H_{\rm cyc}=iA^{\rm S}.
\end{aligned}
\label{app:eq:cycdef}
\end{equation}
Here $R^{\rm S}$ and $A^{\rm S}$ are the entrywise real and imaginary parts of $h^{\rm S}$. Hermiticity gives $(R^{\rm S})^T=R^{\rm S}$ and $(A^{\rm S})^T=-A^{\rm S}$, so $H_{\rm cyc}$ is Hermitian. For the real amplitude vector $\mathbf{s}=(s_1,\ldots,s_r)^T$,
\begin{equation}
\begin{gathered}
i\dot{\mathbf{s}}=H_{\rm cyc}\mathbf{s},\\
\dot{\mathbf{s}}=0\ \Longleftrightarrow\ H_{\rm cyc}\mathbf{s}=0.
\end{gathered}
\label{app:eq:cyczero}
\end{equation}
\end{proposition}
\begin{proof}
Equation~\eqref{eq:channel} gives $J_{n\leftarrow m}=2s_ns_m A^{\rm S}_{nm}$. Hence $2s_n\dot s_n=2s_n\sum_m A^{\rm S}_{nm}s_m$. Dividing by $2s_n>0$ gives $\dot{\mathbf{s}}=A^{\rm S}\mathbf{s}$ and Eq.~\eqref{app:eq:cyczero}. The continuity derivation already accounts for the time-dependent Schmidt projectors; no fixed Schmidt basis is assumed.
\end{proof}

For three channels with $J_{1\leftarrow2}=J_{2\leftarrow3}=J_{3\leftarrow1}=J_\circ$, the same matrix is
\begin{equation}
H_{\rm cyc}=\frac{iJ_\circ}{2}
\begin{pmatrix}
0 & \frac{1}{s_1s_2} & -\frac{1}{s_1s_3}\\[3pt]
-\frac{1}{s_1s_2} & 0 & \frac{1}{s_2s_3}\\[3pt]
\frac{1}{s_1s_3} & -\frac{1}{s_2s_3} & 0
\end{pmatrix}.
\label{app:eq:cyctriangle}
\end{equation}
Multiplication by $\mathbf{s}$ cancels the two contributions in each row. Thus nonzero edge currents can coexist with $H_{\rm cyc}\mathbf{s}=0$: probability circulates without changing any Schmidt weight.

$H_{\rm cyc}$ depends on the instantaneous Schmidt representation of the state and on the physical $H$. It is an auxiliary matrix for amplitude balance, not an independent Hamiltonian that generates the global state or its moving Schmidt vectors. In particular, stationarity of the Schmidt probabilities does not imply stationarity of the full state. The identity is restricted to the positive, nondegenerate pure-state amplitudes above; it does not assign a single Schmidt amplitude vector to a general mixed state or choose channels inside a degenerate block. Its zero mode expresses probability balance.

\subsubsection{An exact three-channel stationary example}\label{app:sec:dark}
This example supplies the physical construction in main-text Sec.~\ref{sec:internal} and Fig.~\ref{fig:1}, and the counterexample to marginal reconstruction stated in Sec.~\ref{par:marginal-info}. On the paired span $\{|11\rangle,|22\rangle,|33\rangle\}$ choose
\begin{equation}
\begin{aligned}
\mathbf{v}&=\frac{(1,2,3)^T}{\sqrt{14}},&
\mathbf{x}&=\frac{(2,-1,0)^T}{\sqrt5},\\
\mathbf{y}&=\mathbf{v}\times \mathbf{x},&h&=\Delta \mathbf{v}\mathbf{v}^T.
\end{aligned}
\end{equation}
The full Hamiltonian is $H=\Delta|V\rangle\langle V|$, $|V\rangle=\sum_av_a|aa\rangle$, as in Eq.~\eqref{eq:dark-H}. It is zero on the six-dimensional complement of the paired span. Thus the paired restriction has a two-dimensional zero-energy subspace, while the full nine-dimensional Hamiltonian has an eight-dimensional kernel. Since $(\mathbf{x},\mathbf{y},\mathbf{v})$ is an oriented orthonormal frame, the coefficients $\mathbf{c}_\pm=(\mathbf{x}\pm i\mathbf{y})/\sqrt2$ obey $h\mathbf{c}_\pm=0$. Here $c_{\pm,a}=(\mathbf c_\pm)_a$ is the amplitude of $|aa\rangle$ in $|\Psi_\pm\rangle=\sum_ac_{\pm,a}|aa\rangle$. The orthonormality of $\mathbf x,\mathbf y$ gives $\mathbf c_\pm^\dagger\mathbf c_\pm=1$ and $\mathbf c_+^\dagger\mathbf c_-=0$. The diagonal entries of $\mathbf x\mathbf x^T+\mathbf y\mathbf y^T+\mathbf v\mathbf v^T=\mathbf1_3$ give Eq.~\eqref{eq:dark-weights}, and partial tracing gives
\begin{equation}
\rho_A^\pm=\rho_B^\pm=\operatorname{diag}(13,10,5)/28.
\end{equation}
With the Levi--Civita convention $\epsilon_{123}=+1$, for $\mathbf{c}_+$, $J_{a\leftarrow b}=\Delta v_av_b\sum_{\ell=1}^3\epsilon_{ab\ell}v_\ell$, so $J_{1\leftarrow2}=J_{2\leftarrow3}=J_{3\leftarrow1}=\Delta v_1v_2v_3$ and all currents reverse for $\mathbf{c}_-$. Their magnitude is $3\Delta/(7\sqrt{14})\simeq 0.1145\Delta$. Every vertex has zero divergence. The two states have identical reduced density matrices on both sides. Their opposite circulations become distinguishable when the coupling and physical operators are held fixed. They are locally unitarily related, so this observation is not a new local-unitary entanglement classification.

For these dark states, write $c_{\pm,a}=s_a e^{i\varphi_{\pm,a}}$. In the positive-coefficient Schmidt convention, the pair vectors are $e^{i\varphi_{\pm,a}}|aa\rangle$, so
\begin{equation}
h^{\rm S}_{ab}=e^{-i\varphi_{\pm,a}}h_{ab}e^{i\varphi_{\pm,b}}.
\label{app:eq:darkschmidt}
\end{equation}
The original paired-basis matrix $h=\Delta \mathbf{v}\mathbf{v}^T$ is real, but $h^{\rm S}$ generally has an imaginary part that carries the currents. Its $H_{\rm cyc}$ therefore gives the nonzero matrix in Eq.~\eqref{app:eq:cyctriangle}. The physical equation $h\mathbf{c}_\pm=0$ places the dark states in a zero-energy eigenspace; the auxiliary equation $H_{\rm cyc}\mathbf{s}=0$ states that each Schmidt probability is constant. An energy shift $H\mapsto H+E_0\mathbf1$ changes the former eigenvalue but leaves all currents and $H_{\rm cyc}$ unchanged.

\subsubsection{Level-2 detection probability after the phase reversal}\label{app:dark-readout}
For the pure dark states in Fig.~\ref{fig:dark-readout}, the phase flip and $H$ preserve the paired subspace. In this subspace, only $|22\rangle$ contributes when $A$ is in level 2. Summing over $B$ therefore gives the local level-2 probability as the squared modulus of the $|22\rangle$ amplitude. The phase-reversed state has bright amplitude $-2v_1c_{\pm,1}$. Set $u=\Delta\tau/\hbar$. Since $H/\Delta$ is a projector, the evolved amplitude of $|22\rangle$ is
\[
c_{\pm,2}-2v_2v_1c_{\pm,1}(e^{-iu}-1).
\]
Taking its modulus squared and using $\mathbf x\times\mathbf y=\mathbf v$ yields Eq.~\eqref{eq:dark-readout}. With respect to physical time $\tau$, the initial slope of the level-2 probability is $2J^\pm_{1\leftarrow2}/\hbar$. With respect to $u$, the slope is $2J^\pm_{1\leftarrow2}/\Delta$. For the noisy states in Eq.~\eqref{eq:noisy-dark}, the identity term contributes equally to the level-2 probability in both preparations, so the difference and all marginal gaps scale with $\eta$.

For the direct measurements of Eq.~\eqref{eq:direct-dark}, $E=|1\rangle\langle2|$ gives $\Pi_1H\Pi_2=\Delta v_1v_2 E\otimes E$. The fixed-edge observable on the full two-qutrit space is therefore
\[
 O_{12}=\frac{\Delta v_1v_2}{i}
 \big(E\otimes E-E^\dagger\otimes E^\dagger\big).
\]
With $X=E+E^\dagger$ and $Y=i(E-E^\dagger)$ as in Sec.~\ref{sec:chip}, the terms $E\otimes E^\dagger$ and $E^\dagger\otimes E$ cancel in $X\otimes Y+Y\otimes X$. The remaining terms give $O_{12}=-(\Delta v_1v_2/2)(X\otimes Y+Y\otimes X)$. In hardware levels the same dyad $|11\rangle\langle22|$ reads $(|00\rangle\langle11|)_{\mathrm{hw}}$. Decoding by $S^\dagger$ maps it to $(|00\rangle\langle10|)_{\mathrm{hw}}=E_A\otimes(|0\rangle\langle0|)_{\mathrm{hw},B}$. This gives the first line of Eq.~\eqref{eq:direct-dark}. Both measurements use the same fixed projectors.

\subsubsection{Separable stationary states with opposite currents}\label{app:noisy-dark}
We prove the separable extension in Eq.~\eqref{eq:noisy-dark}, strengthening the marginal-reconstruction obstruction of Sec.~\ref{par:marginal-info}. Keep the preceding two-qutrit Hamiltonian fixed, including its zero action outside the paired span. The identity and both dark-state projectors commute with $H$, so $\rho_\eta^\pm$ are stationary. Partial tracing gives
\begin{equation}
\rho_{A,\eta}^\pm=\rho_{B,\eta}^\pm
=\frac{1-\eta}{3}\mathbf1_3+\frac{\eta}{28}\operatorname{diag}(13,10,5).
\label{app:eq:noisy-marginals}
\end{equation}
For $\eta>0$, their adjacent eigenvalue gaps are $3\eta/28$ and $5\eta/28$, so the full spectral projectors are unchanged. The identity contributes no cross-block current since $\Tr(\Pi_aH\Pi_b)=0$ for $a\ne b$. Hence each current is $\eta$ times the pure-state current and the two signs reverse the entire cycle. The global eigenvalues are $(1+8\eta)/9$ once and $(1-\eta)/9$ eight times, giving
\begin{equation}
\Tr[(\rho_\eta^\pm)^2]=\frac{1+8\eta^2}{9}\le\frac18
\quad\text{for}\quad 0\le\eta\le\frac18.
\label{app:eq:noisy-purity}
\end{equation}
The purity bound~\cite{GurvitsBarnum2002} gives a sufficient condition for separability throughout $0\le\eta\le1/8$. The exact boundary for the family~\eqref{eq:noisy-dark} follows from its Schmidt amplitudes. If $s_1\ge s_2\ge s_3$ are the Schmidt amplitudes, the random robustness of the pure state with respect to $\mathbf1_9/9$ is $9s_1s_2$~\cite{VidalTarrach1999}. The noise-to-pure-state ratio in Eq.~\eqref{eq:noisy-dark} is $(1-\eta)/\eta$, so for $\eta>0$ separability holds exactly when this ratio is at least $9s_1s_2=9\sqrt{130}/28$. This gives $\eta_{\rm sep}=(1+9\sqrt{130}/28)^{-1}\simeq0.214369$. Throughout $0<\eta\le\eta_{\rm sep}$ the joint eigenvalues above and the marginal eigenvalues in Eq.~\eqref{app:eq:noisy-marginals} are all positive. Both joint states are mixed and separable, their marginals are mixed on both sides, and the currents circulate in opposite directions. Above $\eta_{\rm sep}$ a partial-transpose eigenvalue $(1-\eta)/9-\eta s_1s_2$ is negative. At $\eta=0$ the maximally mixed marginal has a single block and the current vanishes.

\subsubsection{Edge bound and three states with matched resources}\label{app:matched-states}
For the asymmetry bound in Sec.~\ref{par:asymmetry-bound}, take a product antiunitary $\Theta=\Theta_A\otimes\Theta_B$ that preserves $H$, with $\Theta_A$ preserving $\rho_A$. Set $\rho'=\Theta\rho\Theta^{-1}$ and $D=\rho-\rho'$. The two states have the same $A$ marginal, so their projectors agree and $\Tr_B D=0$. Their currents on each edge have opposite signs by conjugation of the trace. Writing $X=\Pi_\alpha H_{AB}\Pi_\beta$ for $\alpha\ne\beta$ gives
\[
 J_{\alpha\leftarrow\beta}=\Img\Tr(DX)
 =\Tr\!\left[D(X-X^\dagger)/(2i)\right].
\]
Here the local $B$ term vanishes between orthogonal $A$ blocks, and the local $A$ term drops out of the trace because $\Tr_B D=0$. Between the two orthogonal blocks, the Hermitian operator $(X-X^\dagger)/(2i)$ has nonzero eigenvalues $\pm s_j(X)/2$, with $s_j$ the nonzero singular values. Trace-norm duality gives $|J_{\alpha\leftarrow\beta}|\le\|D\|_1\|X\|_\infty/2$.

For Table~\ref{tab:matched-states}, write $|x\rangle=\sum_a x_a|aa\rangle$ and $|y\rangle=\sum_a y_a|aa\rangle$ for the real dark vectors of Eq.~\eqref{eq:dark-states}, oriented by $\mathbf x\times\mathbf y=\mathbf v$. Define $O(u,w)=i(|w\rangle\langle u|-|u\rangle\langle w|)$ and
\[
 \rho_0=\lambda\mathbf1_9+0.04|13\rangle\langle13|
             +0.02|21\rangle\langle21|,\qquad \lambda=0.94/9 .
\]
Add $0.02 O(|12\rangle,|23\rangle)$ to $\rho_0$ for the first state and $\pm0.02 O(x,y)$ for the other two. Each perturbation acts on two orthogonal dark vectors with the same unperturbed eigenvalue $\lambda$. It shifts these two eigenvalues by $\pm0.02$, preserving positivity and giving all three states the same joint spectrum. All three commute with $H$. Their common purity $0.113511\ldots<1/8$ certifies separability~\cite{GurvitsBarnum2002}.

Both partial traces of each perturbation vanish. The respective diagonal marginals are $(53,50,47)/150$ on $A$ and $(50,47,53)/150$ on $B$. Dephasing in the complete $A$ blocks returns $\rho_0$ in every case. The vectors $|13\rangle$ and $|21\rangle$ are orthogonal to $|V\rangle$, so $[\rho_0,H]=0$. The common dephased state and the identical joint spectra give the same entropy difference and mutual information in Table~\ref{tab:matched-states}. Conjugation reverses each perturbation, so $I_{\mathscr K}=2(0.02)$. Finally, $J_{1\leftarrow2}=2\Delta v_1v_2\Img\langle22|\rho|11\rangle$. The first perturbation has zero matrix element there. The other two give $J_{1\leftarrow2}/\Delta=\pm0.04v_1v_2v_3$ since $x_1y_2-x_2y_1=v_3$.

\subsection{Nonlaziness and a quantitative correlation bound}\label{app:correlations}
This subsection proves the arbitrary-state interpretation and Eqs.~\eqref{eq:cspec}--\eqref{eq:correlation-bound} in Sec.~\ref{par:correlations}. All spectral projectors are complete eigenspaces, including the kernel, and logarithms are natural. The relative entropy is $D(\rho\Vert\sigma)=\Tr[\rho(\ln\rho-\ln\sigma)]$ when $\operatorname{supp}\rho\subseteq\operatorname{supp}\sigma$.

\begin{proposition}[Current and nonlaziness]\label{app:prop:nonlazy}
For any finite-dimensional bipartite state, a nonzero complete-block current implies $[\rho,\rho_A\otimes\mathbf1_B]\ne0$ and nonzero discord for measurements on $A$.
\end{proposition}
\begin{proof}
If the commutator vanishes, spectral calculus gives $[\rho,\Pi_\alpha]=0$ for every $\alpha$. For $\alpha\ne\beta$, $\Pi_\beta\rho\Pi_\alpha=0$, so cyclicity of the trace makes Eq.~\eqref{eq:J} zero. A state with zero $A$-measured discord has the form $\sum_i r_i|i\rangle\langle i|\otimes\sigma_i$ and commutes with its marginal tensored with the identity. Contraposition gives both implications, including the discord criterion used in Sec.~\ref{par:partition-readout}.
\end{proof}
The commutation condition is the established lazy-state criterion~\cite{RodriguezRosario2011}. For full-rank $\rho_A$,
\begin{equation}
\dot S_A=i\Tr\!\left(H[\rho,\ln\rho_A\otimes\mathbf1_B]\right).
\label{app:eq:lazy-rate}
\end{equation}
It vanishes for every interaction exactly when the commutator is zero: if the Hermitian operator $i[\rho,\ln\rho_A\otimes\mathbf1_B]$ is nonzero, choosing $H$ proportional to it produces a nonzero trace. Local terms do not contribute. This universal statement does not require a nonzero rate under the particular $H$ used to define a stationary circulation. Proposition~\ref{app:prop:nonlazy} itself requires no full-rank assumption. The converse discord implication fails at degeneracy; a maximally entangled state commutes with its maximally mixed marginal.

\begin{proposition}[Correlation loss bounded by current]
Let\label{app:prop:correlations} $\sigma=\mathcal D_A\rho=\sum_\alpha\Pi_\alpha\rho\Pi_\alpha$. Then
\begin{equation}
\begin{aligned}
C_{\rm spec}&=D(\rho\Vert\sigma)\\
&=I(A{:}B)_\rho-I(A{:}B)_\sigma,\\
|J_{\alpha\leftarrow\beta}|^2&\le2\|\Pi_\alpha H_{AB}\Pi_\beta\|_\infty^2 C_{\rm spec}.
\end{aligned}
\label{app:eq:correlation-bound}
\end{equation}
Maximizing over edges with nonzero coupling gives the strongest of these individual lower bounds.
\end{proposition}
\begin{proof}
Pinching preserves both marginals. Moreover $\operatorname{supp}\rho\subseteq\operatorname{supp}\sigma$: if $\langle z|\sigma|z\rangle=0$, positivity makes every $\rho^{1/2}\Pi_\alpha|z\rangle$ vanish, and their sum is $\rho^{1/2}|z\rangle=0$. On this support $\ln\sigma$ is block diagonal, so $\Tr(\rho\ln\sigma)=\Tr(\sigma\ln\sigma)$. The relative-entropy identity and the mutual-information difference follow. Since $I(A{:}B)_\sigma\ge0$, $I(A{:}B)_\rho\ge C_{\rm spec}$.

For an edge $\alpha\ne\beta$, set $X=\Pi_\alpha H_{AB}\Pi_\beta$ and $O=(X-X^\dagger)/i$. Then $\Tr(\rho O)=J_{\alpha\leftarrow\beta}$ and $\Tr(\sigma O)=0$. On the two-block direct sum,
\begin{equation}
O=\begin{pmatrix}0&-iX\\iX^\dagger&0\end{pmatrix},
\qquad \|O\|_\infty=\|X\|_\infty\le\|H_{AB}\|_\infty,
\label{app:eq:edge-norm}
\end{equation}
where $X$ in the matrix denotes its map from the $\beta$ block to the $\alpha$ block. Trace duality and quantum Pinsker~\cite{Hiai1981} give
\begin{equation}
\begin{aligned}
|J_{\alpha\leftarrow\beta}|&\le\|X\|_\infty\|\rho-\sigma\|_1,\\
D(\rho\Vert\sigma)&\ge\tfrac12\|\rho-\sigma\|_1^2.
\end{aligned}
\end{equation}
Combining them proves the edge bound. Equation~\eqref{app:eq:edge-norm} gives the global-norm version. When $X=0$ its current vanishes and the undivided inequality applies.
\end{proof}

The zero set is $C_{\rm spec}=0\iff\rho=\mathcal D_A\rho\iff[\rho,\rho_A\otimes\mathbf1_B]=0$. For a pure state, the normalized nonzero vectors $\Pi_\alpha|\Psi\rangle/\sqrt{q_\alpha}$ are orthogonal, so the nonzero eigenvalues of $\mathcal D_A\rho$ are $q_\alpha=d_\alpha p_\alpha$. Therefore
\begin{equation}
C_{\rm spec}(|\Psi\rangle)=H_{\rm Sh}(\{q_\alpha\})
=S(\rho_A)-\sum_\alpha q_\alpha\ln d_\alpha.
\label{app:eq:pure-cspec}
\end{equation}
Terms with $q_\alpha=0$ contribute zero. Equality with entanglement entropy requires rank-one occupied blocks. For nondegenerate marginals this entropy loss is diagonal discord~\cite{Liu2019}; at degeneracy that rank-one measurement construction and the complete-block pinching here differ. A lower bound on $C_{\rm spec}$ is not a lower bound on optimized discord. As with $J$, changing spectral multiplicities can make $C_{\rm spec}$ discontinuous, so no continuity across block mergers is assumed.

\section{Product-antiunitary obstruction and mirror symmetries}\label{app:sec:theorem}
We establish the covariance identities, prove the obstruction, and specify its ring realization. The parent result is Theorem~\ref{thm:1} in Sec.~\ref{sec:obstruction}.

\subsection{Covariance identities}\label{app:covariance}
Both partial traces and full traces must be transformed with the same antiunitary. These are the two ingredients of Theorem~\ref{thm:1}.

Let $\Theta_A$ and $\Theta_B$ be antiunitary operators on $\HA$ and $\HB$. Their product $\Theta=\Theta_A\otimes\Theta_B$ is the antiunitary operator defined by $\Theta(|x\rangle\otimes|y\rangle)=(\Theta_A|x\rangle)\otimes(\Theta_B|y\rangle)$ and antilinear extension. We say $X$ is $\Theta$-invariant if $\Theta X\Theta^{-1}=X$.

\begin{lemma}[Partial trace covariance]\label{app:lem:ptrace}
For every operator $X$ on $\mathcal H$, $\Tr_B(\Theta X\Theta^{-1})=\Theta_A(\Tr_BX)\Theta_A^{-1}$.
\end{lemma}
\begin{proof}
Let $\{|f_j\rangle\}$ be an orthonormal basis of $\HB$. Then $\{\Theta_B|f_j\rangle\}$ is also orthonormal, and we evaluate the partial trace of $\Theta X\Theta^{-1}$ in this basis. For $|x\rangle=\Theta_A|x'\rangle$ and $|y\rangle=\Theta_A|y'\rangle$ in $\HA$,
\begin{align*}
&\bra x\Tr_B(\Theta X\Theta^{-1})\ket y\\
&\quad=\sum_j\braket{\Theta(x'\otimes f_j)}{\Theta X(y'\otimes f_j)}\\
&\quad=\sum_j\braket{x'\otimes f_j}{X(y'\otimes f_j)}^*\\
&\quad=\braket{x'}{(\Tr_BX)\,y'}^*\\
&\quad=\braket{\Theta_Ax'}{\Theta_A(\Tr_BX)y'}\\
&\quad=\bra x\Theta_A(\Tr_BX)\Theta_A^{-1}\ket y,
\end{align*}
where we used $\braket{\Theta u}{\Theta v}=\braket uv^*$ twice.
\end{proof}

\begin{lemma}[Trace under antiunitary conjugation]\label{app:lem:trace}
For an antiunitary $\Theta$ and every operator $X$, $\Tr(\Theta X\Theta^{-1})=(\Tr X)^*$. In particular, if $X$ is $\Theta$-invariant, then $\Tr X\in\mathbb R$.
\end{lemma}
\begin{proof}
For an orthonormal basis $\{|e_j\rangle\}$, $\Tr(\Theta X\Theta^{-1})=\sum_j\braket{\Theta e_j}{\Theta Xe_j}=\sum_j\braket{e_j}{Xe_j}^*=(\Tr X)^*$.
\end{proof}

\subsection{Proof and state-transformation consequences}\label{app:proof:obstruction}
Theorem~\ref{thm:1} contains a general state-transformation law and its invariant-state consequence, both valid for pure or mixed states with degenerate or nondegenerate marginal spectra. We first prove the invariant-state clause, then prove the general law in Proposition~\ref{app:prop:odd}.

\begin{proof}[Invariant-state clause of Theorem~\ref{thm:1}]
By Lemma~\ref{app:lem:ptrace}, $\Theta_A\rho_A\Theta_A^{-1}=\Tr_B(\Theta\rho\Theta^{-1})=\rho_A$. Antiunitary conjugation maps the spectral projector of $\rho_A$ for a real eigenvalue $p_n$ to the spectral projector of $\Theta_A\rho_A\Theta_A^{-1}=\rho_A$ for the same eigenvalue. Hence $\Theta_AP_n\Theta_A^{-1}=P_n$ and $\Theta\Pi_n\Theta^{-1}=\Pi_n$. The product $X=\rho\Pi_nH\Pi_m$ is therefore $\Theta$-invariant, and Lemma~\ref{app:lem:trace} shows that $\Tr X$ is real.
\end{proof}

The following proposition states and proves the general transformation clause of Theorem~\ref{thm:1}, without assuming $\Theta\rho\Theta^{-1}=\rho$.

\begin{proposition}[$\Theta$-oddness]\label{app:prop:odd}
Let $H$ be $\Theta$-invariant, let $\rho$ be arbitrary, and set $\rho'=\Theta\rho\Theta^{-1}$. Then $\rho'_A$ has the same spectrum as $\rho_A$. Labeling blocks by eigenvalue, $J_{n\leftarrow m}[\rho',H]=-J_{n\leftarrow m}[\rho,H]$.
\end{proposition}
\begin{proof}
Lemma~\ref{app:lem:ptrace} gives $\rho'_A=\Theta_A\rho_A\Theta_A^{-1}$, so the spectral projectors of $\rho'_A$ are $\Theta_AP_n\Theta_A^{-1}$, and the corresponding $\Pi'_n$ equal $\Theta\Pi_n\Theta^{-1}$. Hence $\rho'\Pi'_nH\Pi'_m=\Theta(\rho\Pi_nH\Pi_m)\Theta^{-1}$, and Lemma~\ref{app:lem:trace} turns the trace into its complex conjugate.
\end{proof}

Two consequences follow. First, consider a doublet with $|\Psi_-\rangle=\Theta|\Psi_+\rangle$. When blocks are matched by marginal eigenvalue, the currents on corresponding edges either both vanish or are equal in magnitude and opposite in direction. Second, if the initial state is $\Theta$-invariant, then $\rho(-t)=\Theta\rho(t)\Theta^{-1}$ and hence $J(-t)=-J(t)$. Block currents can therefore be nonzero during a quench from a symmetric state, but they vanish at $t=0$. The invariant-state consequence of Theorem~\ref{thm:1} is the special case $\rho'=\rho$.

\begin{corollary}[Pure states]\label{app:cor:pure}
If $\ket\Psi$ is a nondegenerate energy eigenstate of a $\Theta$-symmetric $H$, then $\Theta\ket\Psi=e^{i\alpha}\ket\Psi$. All its block currents vanish, as stated in Sec.~\ref{par:energy-degeneracy}.
\end{corollary}

\begin{corollary}[Gibbs states]
If $H$ is $\Theta$-symmetric, every Gibbs state $e^{-\beta H}/Z$ has vanishing block currents, and so does the equal-weight mixture over any energy eigenspace. A nonzero stationary block circulation therefore requires that no product antiunitary leave both $H$ and $\rho$ invariant. The statement concerns block currents. Symmetry-resolved currents of such states need not vanish (Prop.~\ref{app:prop:mixed}).
\end{corollary}

\subsection{Ring models, mirror centers, and gauge}\label{app:sec:rings}
The protecting operation may use different reflection centers for the two species. This supplies the general conditions behind Secs.~\ref{sec:model} and \ref{sec:obstruction}, including Eq.~\eqref{eq:mirror}.

\subsubsection{Models}
Two distinguishable species $A$ and $B$, with $n_A$ and $n_B$ particles (spinless fermions or hard-core bosons), live on $N$ sites $a\in\mathbb Z_N$:
\begin{equation}
\begin{aligned}
H={}&\sum_{X=A,B}\sum_a
\Big[-t_{X,a}e^{i\theta_{X,a}}c^\dagger_{X,a+1}c_{X,a}+{\rm h.c.}\Big]\\
&+\sum_{X=A,B}\sum_a\epsilon_{X,a}n_{X,a}\\
&+\sum_{a,b}V(a,b)\,n_{A,a}n_{B,b}.
\end{aligned}
\label{app:eq:model}
\end{equation}
The attractive contact trimer has $N=3$, $n_A=n_B=1$, $t_A=t$, $t_B=-t$, and $V(a,b)=-U\delta_{ab}$. The ordinary Hubbard triangle has $t_A=t_B=t$ and $V=+U\delta_{ab}$, with $A,B=\uparrow,\downarrow$.

Morales-Molina \textit{et al.} studied entanglement generation after an interaction quench on a two-species triangle~\cite{MoralesMolina2012}. In their strong-interaction solution with one particle of each species initially in a Bloch state, the contact interaction of magnitude $|U|$ governs the evolution. At time $\tau$ the site populations of $B$ are all $1/3$. Removing the initial Bloch phase from each nearest-neighbor coherence gives the same real amplitude $c(\tau)=[1+2\cos(U\tau/\hbar)]/9$. The purity is $1/3+6c(\tau)^2$, and the fixed Bloch and hopping phases make the particle current $j_B(\tau)$ proportional to $c(\tau)$. For $j_B(0)\ne0$ this gives
\[
\operatorname{Tr}\rho_B(\tau)^2
=\frac13+\frac23\left[\frac{j_B(\tau)}{j_B(0)}\right]^2 .
\]
For this pure joint state the inverse purity gives the effective Schmidt number used to quantify entanglement. In the stationary ring, $j_B$ depends only on $\rho_B$. The block current in Eq.~\eqref{eq:J} depends on joint coherence across blocks of $\rho_A$. Table~\ref{tab:matched-states} exhibits three distinct signed-current values at the same two marginals. The transformation law for block currents in Proposition~\ref{app:prop:odd} also applies to time-dependent states.

\subsubsection{Reflection symmetry}
For each species, let $\mathcal R_c$ denote the site reflection $a\mapsto c-a\pmod N$. For fermions, it includes the sign from reordering the creation operators. Let $\mathscr K$ be complex conjugation in the occupation basis. Consider the forward hopping term $e^{i\theta}c^\dagger_{a+1}c_a$. Under $\mathcal R_c\mathscr K$, the phase factor becomes $e^{-i\theta}$ and the hop runs from $c-a$ to $c-a-1$. The Hermitian conjugate of the transformed term thus gives the forward hop $c-a-1\to c-a$ with the original phase $e^{i\theta}$.

\begin{corollary}[Rings with mirror-symmetric couplings]\label{app:cor:ring}
Suppose that for some centers $c_A,c_B$
\begin{equation}
\begin{aligned}
t_{X,a}&=t_{X,c_X-a-1},\\
\theta_{X,a}&=\theta_{X,c_X-a-1},\\
\epsilon_{X,a}&=\epsilon_{X,c_X-a}\qquad (X=A,B),\\
V(a,b)&=V(c_A-a,c_B-b).
\end{aligned}
\label{app:eq:mirror}
\end{equation}
Then $\Theta=(\mathcal R_{c_A}\mathscr K)_A\otimes(\mathcal R_{c_B}\mathscr K)_B$ commutes with $H$. Consequently every energy-nondegenerate eigenstate, and every Gibbs state, has vanishing block currents. This holds for any flux, any $n_A,n_B$, either statistics, and with or without translation invariance.
\end{corollary}

The phase condition in Eq.~\eqref{app:eq:mirror} is a choice of gauge, not a restriction on the flux. On a ring one can choose a diagonal unitary $G_X$ so that $G_X^\dagger H_X G_X$ has uniform bond phases and the same flux $\sum_a\theta_{X,a}$. The uniform pattern satisfies $\theta_{X,a}=\theta_{X,c_X-a-1}$. In the original gauge the protecting symmetry is then $\Theta=(G_A\mathcal R_{c_A}\mathscr KG_A^\dagger)\otimes(G_B\mathcal R_{c_B}\mathscr KG_B^\dagger)$. It is still a product antiunitary with $\Theta_X^2=+1$, so Theorem~\ref{thm:1} applies unchanged. The amplitude and site-energy conditions are gauge invariant and remain. In a degenerate eigenspace, the corollary covers only the $\Theta$-invariant members; see the paragraph after Prop.~\ref{app:prop:degobs}.

For translation-invariant rings with uniformly distributed phases and $V(a,b)=V(b-a)$, condition~\eqref{app:eq:mirror} reduces to
\begin{equation}
V(r)=V(\delta-r)\quad\text{for some }\delta=c_B-c_A\in\mathbb Z_N .
\label{app:eq:Vmirror}
\end{equation}
The flux is unconstrained: for the mirror-symmetric couplings and protected states specified in Corollary~\ref{app:cor:ring}, flux alone does not remove the obstruction to complete-block circulation. Equation~\eqref{app:eq:Vmirror} with $\delta\neq0$ allows a nonzero odd part about the origin, $\Vodd(r)\equiv[V(r)-V(-r)]/2\neq0$. Such interactions are still protected. The relevant breaking condition is therefore that $V$ is not mirror symmetric about \emph{any} center.

\section{Sector converse, spectral degeneracy, and resolved circulation}\label{app:sec:converse}
We distinguish the symmetry of the Hamiltonian, currents between momentum channels, and currents between complete spectral blocks. This supports Theorem~\ref{thm:2}, Sec.~\ref{sec:converse}, and Fig.~\ref{fig:2}(b).

Theorem~\ref{thm:1} gives a sufficient condition for all complete-block currents to vanish. The converse fails even for a pure stationary state on a triangle (Appendix~\ref{app:proof:converse}). We consider the family $n_A=n_B=1$ on a translation-invariant ring, with arbitrary hopping amplitudes, uniform fluxes $\phi_A,\phi_B$, and $V(a,b)=V(b-a)$. With the current resolution specified, this family admits converse statements at the level of whole momentum sectors. Write $\tilde V_s\equiv\tilde V(2\pi s/N)$ for the Fourier coefficient with integer index $s$.

\subsection{Momentum-pair representation and forced degeneracies}\label{app:momentum}
This establishes the sector representation used in Eq.~\eqref{eq:HK}. For $n_A=n_B=1$ on a translation-invariant ring, let $|k\rangle_A$ be the single-particle momentum states. Every state supported in a single total-momentum sector $K$ has $[\rho_A,T_A]=0$. The single-particle translation $T_A$ has nondegenerate eigenvalues, so $\rho_A$ is diagonal in momentum. For a pure state, the coefficients of the paired basis $\{|k\rangle_A|K-k\rangle_B\}$ give its Schmidt amplitudes up to phases~\cite{GoldsteinSela2018}. In the following sector operator, $|k\rangle$ abbreviates the paired ket $|k\rangle_A|K-k\rangle_B$:
\begin{equation}
\begin{aligned}
H_K={}&\sum_k\big[\varepsilon_A(k)+\varepsilon_B(K-k)\big]|k\rangle\langle k|\\
&+\sum_{k,k'}\tilde V(k'-k)\,|k'\rangle\langle k|,\\
\tilde V(\Delta)={}&\frac1N\sum_rV(r)e^{i\Delta r}.
\end{aligned}
\label{app:eq:HK}
\end{equation}
Here $\Rel\tilde V$ comes from the even part of $V$ and $\Img\tilde V(\Delta)=N^{-1}\sum_rV(r)\sin(\Delta r)$ from the odd part $\Vodd(r)=[V(r)-V(-r)]/2$. For each species, $\mathcal R_0\mathscr K$ fixes every single-particle momentum ket. Thus $(\mathcal R_0\mathscr K)_A\otimes(\mathcal R_0\mathscr K)_B$ acts by complex conjugation on the coefficients of a state in the pair basis of Eq.~\eqref{app:eq:HK}. In this phase convention, $H_K$ is real if and only if $\Vodd=0$.

More generally, $(\mathcal R_\delta\mathscr K)_B$ maps $|k\rangle_B\mapsto e^{-ik\delta}|k\rangle_B$. If Eq.~\eqref{app:eq:Vmirror} holds, changing variables from $r$ to $\delta-r$ in Eq.~\eqref{app:eq:HK} gives $\tilde V(\Delta)=e^{i\Delta\delta}\tilde V(\Delta)^*$. This relation makes $e^{-i\Delta\delta/2}\tilde V(\Delta)$ real. Rephasing the pair basis by $D={\rm diag}(e^{ik\delta/2})$ gives precisely this expression for each off-diagonal entry $(D^\dagger H_KD)_{k'k}$ with $\Delta=k'-k$. The diagonal entries remain real.

\begin{proposition}[Degeneracy from conjugation and translation]\label{app:prop:Kdeg}
Assume $n_A=n_B=1$ and a translation-invariant ring with a real translation operator. If $\rho$ is invariant under both $T$ and $\mathscr K$, then $p_k=p_{-k}$.
\end{proposition}
This is the conjugation-induced equality used in the spectral-resolution discussion in Sec.~\ref{par:resolution}.
\begin{proof}
$\rho_A$ is real and commutes with the real operator $T_A$. Hence $\rho_A$ is diagonal in $\{|k\rangle\}$, and $\mathscr K$ maps $|k\rangle$ to $|-k\rangle$ while preserving $\rho_A$.
\end{proof}

\begin{proposition}[Degeneracy from species exchange]\label{app:prop:swap}
Assume $n_A=n_B=1$ on a translation-invariant ring, with identical hopping amplitudes and fluxes for $A$ and $B$ and an arbitrary $V(r)$. Let $S$ be the species swap and $\Theta_0=(\mathcal R_0\mathscr K)_A\otimes(\mathcal R_0\mathscr K)_B$. Then the antiunitary $S\Theta_0$ commutes with $H$. For a momentum-$K$ eigenstate that is nondegenerate in its sector, $p_k=p_{K-k}$.
\end{proposition}
This supplies the species-exchange equality used in the fixed-momentum argument in Sec.~\ref{par:resolution}.
\begin{proof}
$\Theta_0$ preserves each species' flux and maps $V(r)\mapsto V(-r)$; $S$ exchanges the two (identical) hopping terms and maps $V(r)\mapsto V(-r)$ again. Hence $S\Theta_0$ is a symmetry. In the pair basis, $S\Theta_0$ acts as $c_k\mapsto c_{K-k}^*$ and preserves the sector. A sector-nondegenerate eigenstate is invariant up to a phase, so $|c_k|=|c_{K-k}|$.
\end{proof}

$S\Theta_0$ is antiunitary but not of product form, so Theorem~\ref{thm:1} does not apply to it. For $N=3$ the equality $p_k=p_{K-k}$ forces a degenerate marginal spectrum and hence zero stationary block current (Prop.~\ref{app:prop:degobs} below). When $V(r)=V(-r)$, $S$ alone is already a symmetry and gives $c_k=\pm c_{K-k}$.

Propositions~\ref{app:prop:Kdeg} and~\ref{app:prop:swap} identify degeneracies where the marginal does not select a unique basis within a block. Currents assigned to individual vectors depend on this choice; currents between whole eigenspaces remain well defined. This ambiguity differs from a well-defined current that vanishes. Proposition~\ref{app:prop:Kdeg} applies directly to real, translation-invariant states in the chosen site basis. At zero added flux the Gibbs state in the uniform real-hopping gauge has both symmetries. At a time-reversal-invariant $\pi$ flux, any gauge transformation entering time reversal must also be applied when identifying its paired momenta. Proposition~\ref{app:prop:swap} applies to arbitrary $V(r)$, including the on-site interaction of the spin-symmetric Hubbard triangle. For the chiral doublon at zero added flux and $U=8t$, the Schmidt weights in descending order are $\mathbf{p}=(0.522,0.239,0.239)$.

\phantomsection\label{app:resolved-continuity}
\textit{Translation-symmetry-resolved channel currents.} This construction establishes the current refinement introduced in Sec.~\ref{par:translation-current} and the continuity and aggregation used in Sec.~\ref{par:resolved-continuity}. For a translation-invariant state, $[\rho_A,T_A]=0$, because the partial trace is covariant under product unitaries just as in Lemma~\ref{app:lem:ptrace}. The spectral blocks $P_n$ of $\rho_A$ can therefore be refined by the eigenprojectors $Q_k$ of $T_A$, giving $R_{n,k}=P_nQ_k$. For one particle per species, $R_{n,k}$ is either $0$ or $|k\rangle\langle k|$. We define the translation-symmetry-resolved channel currents
\begin{equation}
J^{(T)}_{\kappa\leftarrow\kappa'}=2\,\Img\Tr\!\big(\rho\,(R_\kappa\otimes\mathbf{1})H(R_{\kappa'}\otimes\mathbf{1})\big),\qquad \kappa=(n,k).
\label{app:eq:Jsym}
\end{equation}
Under a translation-invariant evolution, the proof of Prop.~\ref{app:prop:cont} with $R_\kappa$ in place of $P_n$ gives $\tfrac{d}{dt}\Tr(\rho_AR_\kappa)=\sum_{\kappa'}J^{(T)}_{\kappa\leftarrow\kappa'}$. Since $P_n=\sum_k R_{n,k}$, summing over the channels in each block gives $J_{n\leftarrow m}=\sum_{k,k'}J^{(T)}_{(n,k)\leftarrow(m,k')}$.

For one particle per species, each momentum belongs to exactly one block, so $k$ alone labels the channel. For a pure state in a single total-momentum sector $K$, the momentum-pair basis gives $J^{(T)}_{k\leftarrow k'}=2\Img(c_k^*H_{kk'}c_{k'})$. When the Schmidt weights $|c_k|^2$ are pairwise distinct, each momentum state spans a complete block and the two currents coincide edge by edge. Momenta with equal weights belong to the same block. Currents within a block do not contribute to interblock flow, and channel currents between the same two blocks can cancel in the sum. For translation-invariant mixed states, Prop.~\ref{app:prop:mixed} in Appendix~\ref{app:mixed} gives the corresponding statements.

For comparison, the contributions of excitation channels to the quantum metric along a fixed parameter direction are nonnegative and cannot cancel. Grouping these channels can increase the concentration of the normalized weights, measured by the sum of their squares~\cite{LeeWangCC2026}.

\textit{Sector coupling loop flux.} For a closed path $C=(k^{(1)}\to\dots\to k^{(L)}\to k^{(1)})$ along nonzero off-diagonal couplings, we define
\begin{equation}
\Phi(C)=\arg\prod_{i=1}^{L}(H_K)_{k^{(i+1)}k^{(i)}}\qquad(k^{(L+1)}\equiv k^{(1)}).
\label{app:eq:loopflux}
\end{equation}
$\Phi(C)$ is invariant under rephasing of the pair basis and does not depend on the state. For a directed edge $k'\to k$, Eq.~\eqref{app:eq:HK} gives $H_{kk'}=(H_K)_{kk'}=\tilde V(k-k')$. Thus $\Phi(C)$ is independent of $K$, the hopping amplitudes, and the applied fluxes.

Suppose all couplings on $C$ and all eigenvector components at its vertices are nonzero. The phase entering $J^{(T)}_{k\leftarrow k'}$ is $\theta_{kk'}=\arg(c_k^*H_{kk'}c_{k'})$. At each vertex the eigenvector component appears conjugated on the incoming edge and unconjugated on the outgoing edge. Its phase therefore cancels, so the edge phases sum to $\Phi(C)$ modulo $2\pi$. When Schmidt weights are degenerate, $\Phi(C)$ is not invariant under arbitrary unitary rotations inside a Schmidt eigenspace. It is therefore a property of the symmetry-resolved channels, not an intrinsic Schmidt-block quantity.

\subsection{Proof of the three-level converse}\label{app:proof:converse}
For the converse in (i), all nonzero Fourier modes are assumed present. Parts (ii) and (iii) concern $N=3$ and a nondegenerate sector spectrum; the case $\tilde V_1=0$ is treated separately below. Part (iii) also requires three distinct weights in the eigenstate used for the inference.

\begin{proof}[Theorem~\ref{thm:2}]
(i) If $V(r)=V(\delta-r)$, Appendix~\ref{app:momentum} gives $H_K=DRD^\dagger$ with $D={\rm diag}(e^{ik\delta/2})$ and $R$ real symmetric. For an energy that is nondegenerate within the sector, the corresponding eigenvector of $R$ can be chosen real. The momentum-channel currents therefore vanish in this basis and remain zero under rephasing. The current between any two complete blocks also vanishes because it is a sum of these channel currents. Rephasing also leaves loop products unchanged, so every loop product of $H_K$ is real.

For the converse, assume $\tilde V_s\ne0$ for $s=1,\ldots,N-1$. By hypothesis each loop product is real, so its phase is zero modulo $\pi$ whether the product is positive or negative. Let $\varphi_s\in\mathbb R/\pi\mathbb Z$ denote the phase of $\tilde V_s$ modulo $\pi$. Since $V$ is real, $\tilde V_{-s}=\tilde V_s^*$ and $\varphi_{-s}=-\varphi_s$. For $s_1$, $s_2$ and $s_1+s_2$ all nonzero mod $N$, the triangle $k\to k+2\pi s_1/N\to k+2\pi(s_1+s_2)/N\to k$ has phase $\varphi_{s_1}+\varphi_{s_2}-\varphi_{s_1+s_2}$ modulo $\pi$. Hence $\varphi_{s_1+s_2}=\varphi_{s_1}+\varphi_{s_2}$.

Taking $s_1=s-1$ and $s_2=1$ for $2\le s\le N-1$ gives $\varphi_s=s\varphi_1$ by induction. Since $\varphi_{N-1}=-\varphi_1$, we have $N\varphi_1\equiv0$ modulo $\pi$, so $\varphi_1=\pi m/N$ for an integer $m$. Then $\tilde V(\Delta)e^{-i\Delta m/2}\in\mathbb R$, i.e.\ $\tilde V(\Delta)=e^{i\Delta m}\tilde V(\Delta)^*$ for all $\Delta=2\pi s/N$. By Fourier inversion, this is $V(r)=V(m-r)$.

(ii) For $h=H_K$ and distinct energies, the eigenstate projector is
\begin{equation}
P_n^{E}=\frac{(h-E_m\mathbf1)(h-E_\ell\mathbf1)}{(E_n-E_m)(E_n-E_\ell)},\quad \{n,m,\ell\}=\{1,2,3\}.
\label{app:eq:energy-projector}
\end{equation}
For distinct vertices $a,b,c$, the terms proportional to $\mathbf1$ and $h$ contribute no imaginary part to $h_{ab}(P_n^E)_{ba}$. The remaining term gives
\begin{equation}
2\Img[h_{ab}(P_n^E)_{ba}]
=\frac{2\Img(h_{ab}h_{bc}h_{ca})}{(E_n-E_m)(E_n-E_\ell)}.
\label{app:eq:exact-edge}
\end{equation}
In the main-text orientation the numerator is $-2\Img(v^3)$, proving Eq.~\eqref{eq:exact-triangle}. A zero current therefore forces $\Img(v^3)=0$. Equation~\eqref{eq:triangle-polynomial} then implies that two of $V_0,V_1,V_2$ coincide, the three-site reflection condition. This includes $v=0$, where $V$ is constant and no loop phase needs to be assigned.

(iii) With three distinct Schmidt weights, each block is a single momentum channel, so $J=J^{(T)}$ for that eigenstate. Part (ii) applies.
\end{proof}

Within this family, part (i) tests coupling phases, part (ii) tests one eigenstate in an energy-nondegenerate triangle sector, and part (iii) permits the latter test with complete-block currents when that state's Schmidt weights are distinct.

For $N=3$, a stationary state with only two marginal blocks has zero block current automatically, because a two-vertex graph supports no divergence-free flow [dimension $(r-1)(r-2)/2=0$ in Remark~\ref{app:rem:hodge}]. Three distinct weights are thus necessary for any nonzero stationary block circulation. The two-block case is illustrated by the mechanism in Appendix~\ref{app:fixedsector} and the fixed-sector counterexample in SM Sec.~\ref{SM-case:fixedsector}.

The same example, introduced in Sec.~\ref{sec:converse}, shows why the converse of Theorem~\ref{thm:1} fails. At a bond phase of $0.3$ radians, each single-particle Hamiltonian has three distinct eigenvalues. Tracing $H$ over either species gives three times the other species' single-particle Hamiltonian plus a scalar multiple of the identity. By Lemma~\ref{app:lem:ptrace}, any product antiunitary preserving $H$ would therefore fix every single-particle momentum projector. It would follow that the loop product $v^3$ is real, since the phases of the paired momentum states cancel around the loop. Yet the three distinct interaction energies give $\Img(v^3)\ne0$ by Eq.~\eqref{eq:triangle-polynomial}. Thus no product antiunitary preserves $H$, although all complete-block currents vanish in each of the three $K=0$ eigenstates.

\subsubsection{Energy moments and the thermal coefficient}\label{app:energy-moments}
The spectral resolution underlying Eq.~\eqref{app:eq:energy-projector} also connects the exact current in Eq.~\eqref{eq:exact-triangle} to the high-temperature response in Eq.~\eqref{eq:highT}. Let $h$ be a finite Hermitian channel matrix, $\mathbf{c}^{(n)}$ a complete orthonormal eigenbasis satisfying $h\mathbf c^{(n)}=E_n\mathbf c^{(n)}$, and $J_{a\leftarrow b}^{(n)}=2\Img[c_a^{(n)*}h_{ab}c_b^{(n)}]$ the current between these fixed channels. Spectral resolution gives, for nonnegative integer $m$,
\begin{equation}
\sum_nE_n^m J_{a\leftarrow b}^{(n)}=2\Img[h_{ab}(h^m)_{ba}].
\label{app:eq:energy-moments}
\end{equation}
The $m=0,1$ moments vanish. With three channels, only the third vertex $c$ contributes to the imaginary part at $m=2$, giving $2\Img(h_{ab}h_{bc}h_{ca})$. For three distinct energies, the three moment equations form an invertible Vandermonde system. The numerator of Eq.~\eqref{app:eq:energy-projector} gives a direct way to isolate the current in eigenstate $n$. Let $E_j$ and $E_\ell$ be the other two energies. Weight each current by $(E-E_j)(E-E_\ell)$ at its own energy $E$ and sum over the three states. Only the term at $E_n$ survives. Since the constant and linear terms contribute zero, this sum equals the second moment. Dividing by $(E_n-E_j)(E_n-E_\ell)$ gives Eq.~\eqref{app:eq:exact-edge}. Thus a vanishing current in one eigenstate forces the triangle product to be real and the currents in all three eigenstates to vanish.

Equation~\eqref{app:eq:energy-moments} still holds at degenerate energies. All eigenstates at a given energy enter each moment with the same weight, so the moments determine only the sum of their currents. For example, the two dark states in Eq.~\eqref{eq:dark-states} have the same energy and carry opposite currents on each edge [Eq.~\eqref{eq:dark-cycle}].

For a thermal mixture using these same fixed channel projectors in dimension $d$, the vanishing zeroth and first moments leave
\begin{equation}
J_{a\leftarrow b}(\beta)=\frac{\beta^2}{d}\Img[h_{ab}(h^2)_{ba}]+O(\beta^3).
\label{app:eq:moment-thermal}
\end{equation}
For $h=H_K$, these are momentum-channel currents. Appendix~\ref{app:thermal} sums all sectors with the full partition function. Identification with complete-block current $J$ requires the relevant reduced-state spectral blocks to be rank one; Eq.~\eqref{app:eq:energy-moments} does not justify refining a degenerate block.

\subsection{Fixed-sector obstruction and its exception}\label{app:fixedsector}
A fixed-sector result does not apply to every vector in a degenerate energy eigenspace. This explains the contrast in Fig.~\ref{fig:2}(b) and Sec.~\ref{sec:converse}.

\begin{proposition}[Degeneracy obstruction]\label{app:prop:degobs}
Let $N=3$, with identical hopping amplitudes and fluxes for the two species and arbitrary $V$. Then every sector-nondegenerate eigenstate has at most two Schmidt blocks, and all its block currents vanish.
\end{proposition}
\begin{proof}
By Prop.~\ref{app:prop:swap}, $p_k=p_{K-k}$. For $N=3$, the map $k\mapsto K-k$ has exactly one fixed point ($2k\equiv K$ has a unique solution because 2 is invertible mod 3) and one 2-cycle. Hence at most two Schmidt weights are distinct. A stationary current on two blocks is divergence free and antisymmetric, hence zero. For $\boldsymbol{\phi}_1$ in Sec.~\ref{par:resolution}, this fixed point is $k_2$.
\end{proof}

\textit{Superpositions across sectors.} Proposition~\ref{app:prop:degobs} assumes definite total momentum and nondegeneracy within that sector. If distinct sectors share an energy, their eigenvectors can form stationary superpositions. In a cross term between sectors $K_1$ and $K_2$, tracing out $B$ pairs amplitudes with the same $B$ momentum, $K_1-k=K_2-k'\pmod{2\pi}$. Since $K_1\ne K_2$, the corresponding $A$ momenta are distinct. Such terms can therefore produce off-diagonal elements of $\rho_A$ in the momentum basis. The marginal need not commute with $T_A$, and there is no single $K$ to enforce $p_k=p_{K-k}$.

\subsection{Explicit phase convention for the independent example}\label{app:sec:anchoredcross}
Build $H$ independently in the site-product basis, project onto $K=2\pi/3$ and $4\pi/3$, and select the eigenvector at $E=-8.2177901095t$ in each sector. For each embedded vector, find the largest component modulus. In site-product order, choose the first component whose modulus is within a relative $10^{-12}$ of that maximum. For both eigenvectors, this rule selects the site pair $a=b=0$. Fix the overall phase so that this component is real and positive. Denote these phase-fixed vectors by $\bm{\phi}_1$ and $\bm{\phi}_2$; the fixed-$K$ bars in Fig.~\ref{fig:2}(b) use $\bm{\phi}_1$. The normalized state $\frac12\bm{\phi}_1+\frac{\sqrt3}{2}e^{0.4i}\bm{\phi}_2$ then has decreasing Schmidt weights $(0.59566,0.32159,0.082748)$ and $\max|J|=0.035862t$. This convention fixes the meaning of the relative phase in Sec.~\ref{par:resolution}.

\subsection{Mixed states and symmetry-resolved currents}\label{app:mixed}
For translation-invariant states, the momentum projectors remain fixed as the state changes, so $J^{(T)}$ is linear in $\rho$. This remains true when equal momentum probabilities place several momentum channels in one eigenspace. We use this fact to analyze the mixtures in Sec.~\ref{sec:converse}, SM Table~\ref{SM-tab:zero_current_mixtures}, and SM Fig.~\ref{SM-fig:thermal-witness}.

For a translation-invariant state, let $Q_k$ project onto species-$A$ momentum $k$ and $\hat Q_k=Q_k\otimes\mathbf1_B$. Then $J^{(T)}_{k\leftarrow k'}=2\Img\Tr(\rho\hat Q_kH\hat Q_{k'})$. The calibrated sector estimator is given separately in SM Eq.~\eqref{SM-eq:Jest}.

\begin{proposition}[Symmetry-resolved currents of mixed states]\label{app:prop:mixed}
In the family of Sec.~\ref{app:sec:converse}, let $\rho$ commute with translations.
\begin{enumerate}
\item[(a)] If $H$ commutes with $\Theta_c=(\mathcal R_{c_A}\mathscr K)\otimes(\mathcal R_{c_B}\mathscr K)$, then $J^{(T)}_{k\leftarrow k'}[\Theta_c\rho\Theta_c^{-1}]=-J^{(T)}_{k\leftarrow k'}[\rho]$. Every $\Theta_c$-invariant $\rho$ then has $J^{(T)}=0$. In particular, Gibbs preparations of this mirror-symmetric ring obey the rule at every flux.
\item[(b)] If $H$ commutes with $\Theta_{\mathscr K}=\mathscr K\otimes\mathscr K$, then $J^{(T)}_{k\leftarrow k'}[\Theta_{\mathscr K}\rho\Theta_{\mathscr K}^{-1}]=-J^{(T)}_{-k\leftarrow-k'}[\rho]$. A $\Theta_{\mathscr K}$-invariant $\rho$ has $p_k=p_{-k}$, but $J^{(T)}$ need not vanish.
\item[(c)] For $N=3$, a stationary $\Theta_{\mathscr K}$-invariant $\rho$ has zero block currents, and it can carry a uniform circulation $J^{(T)}_{0\leftarrow1}=J^{(T)}_{1\leftarrow2}=J^{(T)}_{2\leftarrow0}$. If $H$ also has the symmetry in (b) and $\Psi_-=\Theta_{\mathscr K}\Psi_+$ is a stationary chiral doublet, both members have the same $J^{(T)}$, and so does every mixture of them.
\end{enumerate}
\end{proposition}
\begin{proof}
With $\ket k=N^{-1/2}\sum_xe^{ikx}\ket x$, $\mathscr K\ket k=\ket{-k}$ and $\mathcal R_c\ket{-k}=e^{-ikc}\ket k$. Hence $\Theta_c\hat Q_k\Theta_c^{-1}=\hat Q_k$ and $\Theta_{\mathscr K}\hat Q_k\Theta_{\mathscr K}^{-1}=\hat Q_{-k}$. Then $\Theta(\rho\hat Q_kH\hat Q_{k'})\Theta^{-1}$ equals $\Theta\rho\Theta^{-1}\hat Q_kH\hat Q_{k'}$ for $\Theta_c$ and $\Theta\rho\Theta^{-1}\hat Q_{-k}H\hat Q_{-k'}$ for $\Theta_{\mathscr K}$, and Lemma~\ref{app:lem:trace} conjugates the trace. This gives (a) and the transformation law in (b); $p_k=p_{-k}$ is Prop.~\ref{app:prop:Kdeg}.

For (c), stationarity at $k_0$ and antisymmetry give $J^{(T)}_{0\leftarrow1}=-J^{(T)}_{0\leftarrow2}=J^{(T)}_{2\leftarrow0}$. The same balance at $k_1$ gives $J^{(T)}_{1\leftarrow2}=J^{(T)}_{0\leftarrow1}$, so the circulation is uniform. For a $\Theta_{\mathscr K}$-invariant state, $p_{k_1}=p_{k_2}$ by Prop.~\ref{app:prop:Kdeg}. If $p_{k_0}$ differs from this common value, let $\alpha$ label the singleton block and $\beta$ the merged block. Their current is $J_{\alpha\leftarrow\beta}=J^{(T)}_{0\leftarrow1}+J^{(T)}_{0\leftarrow2}$, which vanishes by the balance at $k_0$. If all weights are equal, there is just one block.

Suppose now that $H$ also has the symmetry in (b). For a $\Theta_{\mathscr K}$-invariant state, (b) gives the same relation between the two currents at $k_0$ and thus allows a nonzero circulation. For the stationary chiral doublet, apply (b) to $\Psi_+$ and use the balance at $k_0$ in that state. This gives $J^{(T)}_{0\leftarrow1}[\Psi_-]=-J^{(T)}_{0\leftarrow2}[\Psi_+]=J^{(T)}_{0\leftarrow1}[\Psi_+]$. Uniformity gives equality on all three edges. Linearity extends this to mixtures.
\end{proof}

Mirror conjugation $\Theta_c$ fixes each momentum projector. If both $H$ and $\rho$ are invariant under $\Theta_c$, every momentum-resolved current vanishes [Proposition~\ref{app:prop:mixed}(a)]. If $H$ is invariant under site-basis complex conjugation, conjugating the state changes the sign of the current and reverses both momentum labels [Proposition~\ref{app:prop:mixed}(b)]. A conjugation-invariant state can therefore have equal weights at opposite momenta and still carry a momentum current. On a stationary triangle with this invariance, the currents cancel between complete blocks. The two members of a conjugate chiral doublet and every mixture of them have the same momentum-resolved circulation.

We return to the triangle of Table~\ref{tab:interaction_controls}, with $t_A=-t_B=t$ and zero added flux unless otherwise specified. For the mirror-asymmetric interaction $(V_0,V_1,V_2)=(-8,0.5,-0.5)t$, both chiral ground states have their largest marginal weight at $k_0$, while $k_1$ and $k_2$ exchange rank. Proposition~\ref{app:prop:odd} labels blocks by marginal eigenvalue. With the blocks ordered by decreasing weight, $J_{1\leftarrow2}$ equals $J^{(T)}_{0\leftarrow1}$ in one state and $J^{(T)}_{0\leftarrow2}$ in the other. These currents have opposite signs because the same circulation enters $k_0$ along one edge and leaves along the other. With $1\to0$ taken as positive, both states and their equal mixture have $J^{(T)}\simeq -0.1547t$.

For the same mirror-asymmetric interaction, the Gibbs state has $J^{(T)}\simeq -0.1587t$ at $T=0.5t$ and $|J^{(T)}|>0.11t$ on the 50-point grid $0.02\le T/t\le3$, while $J=0$ [SM Table~\ref{SM-tab:fig1} and SM Fig.~\ref{SM-fig:thermal-witness}]. For the contact interaction, $|J^{(T)}|<2\times10^{-16}t$ over the sampled temperatures, consistent with the exact zero in Prop.~\ref{app:prop:mixed}(a).

At $T=0.5t$, the extra flux $\phi_B=10^{-6}$ breaks $\Theta_{\mathscr K}$ and splits the equal probabilities at $k_1$ and $k_2$ in the mirror-asymmetric example. The three distinct eigenvalues of $\rho_A$ now identify each mode as a complete block. The maximum block-current magnitude $\max_{\alpha,\beta}|J_{\alpha\leftarrow\beta}|$ jumps from $0$ at $\phi_B=0$ to $0.1587t$ at $\phi_B=10^{-6}$. Before the splitting, the two currents across the boundary of the merged block cancel. After the splitting, they connect different pairs of complete blocks. The Gibbs current $J^{(T)}$ varies continuously at fixed momentum resolution. For the contact interaction, the maximum block-current magnitude stays below $10^{-15}t$.

\textit{Symmetry character of $J^{(T)}$.} Write $J^{(T)}_\circ$ for the uniform circulation on the triangle. By Prop.~\ref{app:prop:mixed}(b), complex conjugation maps $k\mapsto-k$, which also reverses the orientation of the triangle; the two sign changes cancel, so $J^{(T)}_\circ$ is even under time reversal. A mirror reverses the orientation once and $J^{(T)}_\circ$ is odd under it. The physical current, a flux derivative of $H$, is odd under time reversal. Numerically, the two chiral states have the same $J^{(T)}_\circ\simeq -0.1547t$ but species-averaged physical currents $j_{\rm avg}\simeq\pm0.1322t$, and $\lambda\to-\lambda$ changes the Gibbs value at $T=0.5t$ from $-0.1587t$ to $+0.1587t$. For the Gibbs state of this mirror-asymmetric triangle at zero added flux, time reversal forces $j_{\rm avg}=0$ and $p_{k_1}=p_{k_2}$. The equal weights leave at most two complete blocks, so stationarity gives $J=0$. Time reversal leaves the oriented momentum circulation unchanged and thus allows $J^{(T)}_\circ\neq0$, as in this example. $J^{(T)}_\circ$ is a mirror-asymmetric circulation on the momentum coupling graph. For a variation of the loop phase at fixed diagonal energies and coupling magnitude, it is the equilibrium response $\partial F/\partial\Phi$ derived in Appendix~\ref{app:dual-response}.

\section{Linear response and thermal circulation}\label{app:response}
We calculate how circulation changes under a weak mirror-breaking perturbation and, separately, at high temperature. These derivations give the response formulas in Sec.~\ref{sec:converse} and the comparison in Fig.~\ref{fig:2}(a).

\subsection{Two-term linear response}\label{app:sec:vodd}
We retain both the direct coupling change and the first-order change of the eigenstate. The parent formula is Eq.~\eqref{eq:linresp}.

When $V$ is not mirror symmetric about any center, no $\Theta=(\mathcal R_{c_A}\mathscr K)\otimes(\mathcal R_{c_B}\mathscr K)$ is a symmetry. In the $n_A=n_B=1$ family with all $\tilde V_s\neq0$ for $s=1,\ldots,N-1$, Theorem~\ref{thm:2}(i) then implies a nontrivial loop flux. For general ring sizes and arbitrary states, this coupling condition alone does not fix the current. For a three-site energy-nondegenerate sector, Eq.~\eqref{eq:exact-triangle} determines every eigenstate current. The response below concerns the momentum-resolved current $J^{(T)}$; identifying it with complete-block current additionally requires distinct Schmidt weights.

For the response calculation, we start at $\lambda=0$ with an interaction symmetric under $r\mapsto-r$. We hold the even part fixed and vary the strength $\lambda$ of $\Vodd$, the component odd under this reflection. In the pair basis of Eq.~\eqref{app:eq:HK}, the sector Hamiltonian is then $H_K=H_K^{(0)}+i\lambda A$, where $H_K^{(0)}$ is real and $A$ is real and antisymmetric. Let $\mathbf{c}^{(0)}$ be the real, sector-nondegenerate ground-state vector of $H_K^{(0)}$ and $G_0=\sum_{n\neq0}|n\rangle\langle n|/(E_n-E_0)$ the reduced resolvent in the sector. First-order perturbation theory gives $\mathbf{c}=\mathbf{c}^{(0)}-i\lambda\,\mathbf{x}+O(\lambda^2)$ with $\mathbf{x}=G_0A\mathbf{c}^{(0)}$ real. Hence
\begin{equation}
\begin{split}
J^{(T)}_{k\leftarrow k'}=2\lambda\Big[&c^{(0)}_kA_{kk'}c^{(0)}_{k'}\\
&+H^{(0)}_{kk'}\big(x_kc^{(0)}_{k'}-c^{(0)}_kx_{k'}\big)\Big]
+O(\lambda^2).
\end{split}
\label{app:eq:linresp}
\end{equation}
Here $J^{(T)}$ is the translation-symmetry-resolved channel current; it equals the block current when the Schmidt weights are distinct, as on the selected positive-$j_{\rm avg}$ ground-state branch throughout the response scan in Fig.~\ref{fig:2}(a).

\subsection{High-temperature loop expansion}\label{app:thermal}
The quadratic term of the density matrix combines with one more Hamiltonian element in the current. This derives Eq.~\eqref{eq:highT}.

Before expanding in $\beta$, consider the exact circulation in Eq.~\eqref{eq:thermal-exact}. For three distinct energies $x,y,z$ in one sector, summing Eq.~\eqref{eq:exact-triangle} with unnormalized Gibbs weights $f_\beta(E)=e^{-\beta E}$ gives $-2\Img(v^3)f_\beta[x,y,z]$. The second divided difference has the integral representation
\begin{equation}
\begin{split}
f_\beta[x,y,z]=\beta^2\int_0^1ds\int_0^{1-s}dt\,
e^{-\beta[sx+ty+(1-s-t)z]}.
\end{split}
\label{app:eq:positive-divdiff}
\end{equation}
To verify Eq.~\eqref{app:eq:positive-divdiff} for distinct energies, note that the integrand, including the factor $\beta^2$, is $f_\beta''(sx+ty+(1-s-t)z)$. Write $f_\beta[x,y]=(f_\beta(x)-f_\beta(y))/(x-y)$. Integrating first over $t$ and then over $s$ gives $(f_\beta[x,y]-f_\beta[x,z])/(y-z)=f_\beta[x,y,z]$.

The integral is continuous in all three energies and strictly positive for $\beta>0$, even when energies coincide. Thus each sector contributes to Eq.~\eqref{eq:thermal-exact} with the sign of $-\Img(v^3)$, as stated in Sec.~\ref{sec:converse}. At $\beta=0$ the current vanishes. When $v=0$ or the loop product is real, the current vanishes at every temperature. The thermal expression remains regular at energy degeneracies, whereas individual eigenvectors within a degenerate energy eigenspace need not have uniquely assigned currents.

\textit{High-temperature expansion.} For the full Gibbs state, set $\beta=1/T$ and $Z=\Tr e^{-\beta H}$. Expanding $e^{-\beta H}/Z$ in $\beta$, the first-order term contributes $\Img(H_{kk'}H_{k'k})=0$. The first possible contribution comes from a three-step loop of the coupling graph, $J^{(T)}_{k\leftarrow k'}=(\beta^2/d)\Img\sum_{K,\ell}(H_K)_{kk'}(H_K)_{k'\ell}(H_K)_{\ell k}+O(\beta^3)$ with $d=9$, the dimension of the full two-qutrit Hilbert space. Terms with repeated vertices are real and do not contribute to the imaginary part. For the distinct-vertex triangle loop in the orientation $0\leftarrow1$, $1\leftarrow2$, $2\leftarrow0$, the product is $(\tilde V_1^*)^3$ in each of the three sectors. Their sum gives the factor $3/d=1/3$, and
\begin{equation}
\begin{aligned}
J^{(T)}_\circ
&=-\frac{\beta^2}{3}\,\Img\tilde V_1^{\,3}+O(\beta^3)\\
&=-\frac{\beta^2}{3}\,|\tilde V_1|^3\sin\Phi+O(\beta^3),
\end{aligned}
\label{app:eq:highT}
\end{equation}
with $\tilde V_1=\tilde V(2\pi/3)$. For $\tilde V_1\ne0$, the second line uses $\Phi=\arg(\tilde V_1^3)$, the loop flux of Eq.~\eqref{app:eq:loopflux} for the opposite cycle $0\to1\to2\to0$ (momenta in units of $2\pi/3$). At a mirror-symmetric point [Theorem~\ref{thm:2}(i)], either $\tilde V_1=0$, in which case only the first line applies, or $\sin\Phi=0$. In both cases the leading high-temperature coefficient vanishes. Exact vanishing at all temperatures follows separately from the protecting symmetry. For $\mathbf{V}=(-8,0.5,-0.5)t$ the coefficient is $-2.04478\,t^3$.

To obtain Eq.~\eqref{eq:triangle-polynomial}, write
\begin{equation}
\tilde V_1=\frac{2V_0-V_1-V_2}{6}
+i\frac{\sqrt3(V_1-V_2)}{6}.
\end{equation}
For $\tilde V_1=a+ib$, $\Img\tilde V_1^3=b(3a^2-b^2)$ factors into the three differences in Eq.~\eqref{eq:triangle-polynomial}. Hence
\begin{equation}
J^{(T)}_\circ=-\frac{\sqrt3}{54T^2}
(V_0-V_1)(V_0-V_2)(V_1-V_2)+O(T^{-3}).
\label{app:eq:thermal-polynomial}
\end{equation}
This is the second-moment invariant of Eq.~\eqref{app:eq:energy-moments}, with three sectors and full dimension nine. A common offset $V_r\mapsto V_r+c$ adds a scalar energy in this fixed-particle-number space; it is not a spatial translation of $V(r)$.

\subsection{Response to the channel-loop phase}\label{app:dual-response}
To obtain the thermal current in Eq.~\eqref{eq:thermal-exact} from the free energy, hold the diagonal energies and $R=|v|>0$ fixed. Choose a local branch of $\Phi$ such that $v=R e^{i\Phi/3}$. In a given sector, write $h=H_K$ and let $\rho$ be a state in that sector. For the edge $1\to0$, $h_{01}=v^*$, so $\partial_\Phi h_{01}=-ih_{01}/3$. This derivative and its complex conjugate together contribute $2\Img(h_{01}\rho_{10})/3=J^{(T)}_{0\leftarrow1}/3$ to $\Tr(\rho\,\partial_\Phi h)$. The same calculation for $2\to1$ and $0\to2$ identifies $\partial_\Phi h$ as the mean of the three oriented current operators. In a stationary state the three currents are equal, so their mean is the circulation.

For a differentiable energy branch, the Hellmann--Feynman identity equates the energy slope to the expectation of $\partial_\Phi h$ in the corresponding eigenstate. At an energy degeneracy, the branch slopes are the eigenvalues of the phase derivative of the Hamiltonian projected onto the degenerate eigenspace. For the full Gibbs state at fixed temperature, cyclicity of the trace gives $\partial_\Phi F=\Tr(\rho_\beta\,\partial_\Phi H)$ even at degeneracy. Thus
\begin{equation}
\frac{\partial E_n}{\partial\Phi}=J^{(T,n)}_\circ,
\qquad \frac{\partial F}{\partial\Phi}=J^{(T)}_\circ,
\quad F=-\beta^{-1}\ln Z.
\label{app:eq:phase-response}
\end{equation}
These derivatives use the current direction in Eq.~\eqref{eq:exact-triangle}. For a physical twist $\alpha$ that changes the mean interaction $\tilde V_0$, $R$, the loop phase and hopping parameters $t_i$, the response instead follows the chain rule,
\begin{equation}
\begin{split}
\frac{dF}{d\alpha}={}&\frac{d\tilde V_0}{d\alpha}
+\frac{\partial F}{\partial R}\frac{dR}{d\alpha}
+J^{(T)}_\circ\frac{d\Phi}{d\alpha}\\
&+\sum_i\frac{\partial F}{\partial t_i}\frac{dt_i}{d\alpha}.
\end{split}
\label{app:eq:twist-chain}
\end{equation}
The mechanical torque is $-dF/d\alpha$. Thus a calibrated pure-phase path isolates the channel circulation, while the geometric twist in the SM requires its accompanying coupling changes.

\subsection{Certified separable Gibbs examples}\label{app:separable}
The purity bound below certifies both Gibbs states in Sec.~\ref{par:separable-true} as separable.

\textit{A separable state with $J^{(T)}\neq0$.} Zero negativity does not imply separability for two qutrits. In total dimension $d$, the Gurvits--Barnum purity criterion guarantees separability if $\Tr\rho^2\le1/(d-1)$~\cite{GurvitsBarnum2002}. Their Corollary 3 uses the optimized scaling of Corollary 2.

For the mirror-asymmetric triangle, take $t_A=-t_B=t$, $(V_0,V_1,V_2)=(-8,0.5,-0.5)t$, zero site energies, and zero added flux. At $T=12.74t$ the Gibbs state satisfies the purity bound, with $\Tr\rho^2\simeq 0.124988<1/8$. This separable state carries a momentum circulation $J^{(T)}_\circ\simeq -0.01205t$. Time reversal gives $p_{k_1}=p_{k_2}$, leaving at most two complete blocks, so stationarity gives $J=0$. Here $J^{(T)}$ records the mirror asymmetry of the couplings. It is neither an entanglement witness nor a topological quantity.

\textit{A separable state with complete-block current $J\ne0$.} The finite-flux example in Sec.~\ref{par:separable-true} uses the same signed hoppings and interaction, zero site energies, $T=20t$, and total fluxes $(\phi_A,\phi_B)=(0.2,0)$. The forward bond phases are $(0.2/3,0)$ in the uniform gauge. Independently constructing the site Hamiltonian and the three momentum sectors gives
\begin{equation}
\begin{aligned}
\operatorname{spec}\rho_A&\simeq (0.36705,\,0.31828,\\
&\hspace{3.3em}0.31467),\\
J_\circ/t&\simeq -0.00502183,\\
\Tr\rho^2&\simeq 0.1166244<1/8.
\end{aligned}
\label{app:eq:separable-true}
\end{equation}
The descending spectral labels match momenta $0,1,2$, in units of $2\pi/3$. The smallest gap is $0.00361623$, so the displayed circulation is a complete-block current in the orientation $0\leftarrow1$, $1\leftarrow2$, $2\leftarrow0$. The purity certificate proves separability; the independently nonnegative partial transpose is only a consistency check. Unlike the zero-flux example, $j_A\simeq -0.00016294t$ is nonzero. SM Sec.~\ref{SM-sec:correlation-moments} records the independent methods, complete-block controls and bounded numerical precision. The analytic noisy family in Appendix~\ref{app:noisy-dark} additionally establishes opposite directions at identical complete marginals and fixed $H$.

\subsection{Position-snapshot identity}\label{app:snapshot}
We derive the joint-position readout of Eq.~\eqref{eq:snapshot}. Use $\hat Q_k=|k\rangle\langle k|\otimes\mathbf1_B$ with $\langle a|k\rangle=3^{-1/2}e^{ika}$ and $k_m=2\pi m/3$. The oriented edges are $\mathcal E=\{(k_0,k_1),(k_1,k_2),(k_2,k_0)\}$, written as (destination, source). Uniform one-body terms commute with these projectors and give no off-diagonal contribution.

All three edges have $k-k'\equiv-2\pi/3$ modulo $2\pi$. The interaction leaves the site $b$ of $B$ unchanged. At fixed $b$, its matrix element from $k'$ to $k$ is $\tfrac13\sum_c V(b-c)e^{ik_1c}=e^{ik_1b}v^*$, where $c$ runs over the sites of $A$ and $v=\widetilde V(k_1)$. For the matrix element between $|a,b\rangle$ and $|a',b\rangle$, the projectors contribute $\langle a|k\rangle\langle k'|a'\rangle=\tfrac13 e^{ik(a-a')}e^{-ik_1a'}$. Summing over the destination momenta gives $\sum_k e^{ik(a-a')}=3\delta_{aa'}$. Thus $\sum_{(k,k')\in\mathcal E}\hat Q_kH\hat Q_{k'}$ is diagonal in the joint position basis, with entry $v^*e^{ik_1r}$ on $|a,b\rangle$, where $r=(b-a)\bmod3$. Subtracting the adjoint of this sum and dividing by $3i$ gives the weight $w_r=\tfrac23\Img(v^*e^{ik_1r})$ in Eq.~\eqref{eq:snapshot}. Hence
\begin{equation}
\frac{1}{3i}\sum_{(k,k')\in\mathcal E}
(\hat Q_kH\hat Q_{k'}-\hat Q_{k'}H\hat Q_k)
=\sum_{a,b}w_{b-a}|a,b\rangle\langle a,b|.
\label{app:eq:snapshot-operator}
\end{equation}
For any joint density matrix, the expectation of Eq.~\eqref{app:eq:snapshot-operator} is the oriented mean of the three fixed-mode readings of Eq.~\eqref{eq:Fourier-current}, using $H_{\rm cal}=H$. Let $P_r$ be the probability of displacement $r$. Grouping the position pairs by $r$ and expanding $v$ in terms of $V_0,V_1,V_2$, we obtain
\begin{equation}
\begin{aligned}
\sum_{r=0}^{2}w_rP_r&=\frac23\Img\left[v^*\sum_rP_re^{2\pi ir/3}\right]\\
&=\frac{\sqrt3}{9}\det\begin{pmatrix}1&1&1\\V_0&V_1&V_2\\P_0&P_1&P_2\end{pmatrix}.
\end{aligned}
\label{app:eq:snapshot-area}
\end{equation}
In a stationary, translation-invariant preparation the same three readings are the momentum currents $J^{(T)}$ and stationarity makes their oriented values equal. Their mean is therefore the stationary circulation $J^{(T)}_\circ$ in Eq.~\eqref{eq:snapshot}. To infer a complete-block current, group the momenta by their marginal weights and sum the signed currents between the two specified groups. A single mode edge gives that current directly when both endpoints are singleton blocks.

The determinant in Eq.~\eqref{app:eq:snapshot-area} is proportional to the oriented area spanned by the centered interaction and probability vectors. Equivalently, it is twice the signed area of the triangle with vertices $(V_0,P_0)$, $(V_1,P_1)$, and $(V_2,P_2)$ in that order. If the interaction and the Gibbs state share a mirror symmetry, the two displacements exchanged by the reflection have the same energy and probability. Their vertices coincide, so the area vanishes.

An arbitrary state need not share the mirror symmetry of the interaction. For example, $\mathbf V=(1,2,2)$ and $\mathbf P=(0,1,0)$ give a determinant of $-1$, so the oriented mean in Eq.~\eqref{app:eq:snapshot-area} is $-\sqrt3/9$.

For the zero-hopping Gibbs example in Sec.~\ref{sec:model}, $P_r\propto e^{-\beta V_r}$. For finite $\beta>0$, the three points $(V_r,P_r)$ lie on a strictly convex curve. If the three $V_r$ are distinct, the point at the intermediate energy lies strictly below the chord joining the other two. The determinant in Eq.~\eqref{app:eq:snapshot-area} is therefore nonzero. Since $\rho_A=\mathbf1_A/3$, this nonzero momentum circulation lies entirely within a single spectral block. Section~\ref{sec:snapshot-readout} gives the independent spectral measurements used to interpret a position snapshot.

\section{Local phase control and initial changes in block probabilities}\label{app:kick}
This appendix proves Proposition~\ref{prop:kick} and the readout relation in Sec.~\ref{sec:kick}. SM Sec.~\ref{SM-sec:kick} gives the finite-time estimator and its error budget. All projectors below are fixed at the original state's marginal decomposition.

\subsection{Phase reversal and the general phase response}\label{app:kick-phase}
Set $U_\alpha(\phi)=\exp(i\phi P_\alpha)$ and $\widetilde U_\alpha(\phi)=U_\alpha(\phi)\otimes\mathbf1_B$. Since $[P_\alpha,\rho_A]=0$, the transformed marginal on $A$ is unchanged. Invariance of the partial trace under a unitary on $A$ leaves $\rho_B$ unchanged as well. Write $\rho_{\alpha,\phi}(\tau)=e^{-iH\tau}\widetilde U_\alpha(\phi)\rho\widetilde U_\alpha(\phi)^\dagger e^{iH\tau}$ and $q_\beta^{(\alpha,\phi)}(\tau)=\Tr[\rho_{\alpha,\phi}(\tau)\Pi_\beta]$. For $\beta\ne\alpha$, define
\begin{equation}
z_{\alpha\beta}=\Tr(\rho\Pi_\alpha H\Pi_\beta),\qquad
R_{\alpha\beta}=2\Rel z_{\alpha\beta}.
\label{app:eq:kick-R}
\end{equation}
The transformed expectation is $z'_{\alpha\beta}=e^{-i\phi}z_{\alpha\beta}$, so its edge current is
\begin{equation}
J'_{\alpha\leftarrow\beta}
=\cos\phi\,J_{\alpha\leftarrow\beta}-\sin\phi\,R_{\alpha\beta}.
\label{app:eq:kick-edge}
\end{equation}
Only currents on edges incident on $\alpha$ can change at the pulse. In the probability balance for block $\beta$ [Eq.~\eqref{eq:continuity}], the contribution from $\alpha$ is $-J_{\alpha\leftarrow\beta}$ before the pulse and $-J'_{\alpha\leftarrow\beta}$ immediately afterward. Writing $b_\beta=\Tr[\rho i[H,\Pi_\beta]]$ for the pre-pulse rate of change of $q_\beta$, we obtain $\dot q_\beta^{(\alpha,\phi)}(0^+)=b_\beta+J_{\alpha\leftarrow\beta}-J'_{\alpha\leftarrow\beta}$. Substituting Eq.~\eqref{app:eq:kick-edge} gives
\begin{equation}
\dot q_\beta^{(\alpha,\phi)}(0^+)
=b_\beta+(1-\cos\phi)J_{\alpha\leftarrow\beta}
+\sin\phi\,R_{\alpha\beta}.
\label{app:eq:kick-general}
\end{equation}
For a stationary input, $b_\beta=0$. A $\pi$ pulse gives $\dot q_\beta^{(\alpha)}(0^+)=2J_{\alpha\leftarrow\beta}$ in the $\hbar=1$ units of this appendix, or $2J_{\alpha\leftarrow\beta}/\hbar$ in physical time [Eq.~\eqref{eq:kick}]. At block $\alpha$, the $\pi$ pulse reverses all incident currents, so their sum remains zero. For a nonstationary input, subtracting the pre-pulse rate still isolates $2J_{\alpha\leftarrow\beta}$ after a $\pi$ pulse.

For the stationary state and the same phase convention, the two quarter-turn pulses obey
\begin{equation}
\dot q_\beta^{(\alpha,\pi/2)}=J_{\alpha\leftarrow\beta}+R_{\alpha\beta},\qquad
\dot q_\beta^{(\alpha,-\pi/2)}=J_{\alpha\leftarrow\beta}-R_{\alpha\beta},
\label{app:eq:kick-quadrature}
\end{equation}
where both slopes are evaluated at $0^+$. Their mean gives $J_{\alpha\leftarrow\beta}$, and half their difference, taken in the order shown, gives $R_{\alpha\beta}$.

For a pulse with phase $\phi=\pi+\epsilon$,
\begin{equation}
\frac{\dot q_\beta^{(\alpha,\pi+\epsilon)}}2
=J_{\alpha\leftarrow\beta}\cos^2(\epsilon/2)
-\tfrac12R_{\alpha\beta}\sin\epsilon.
\label{app:eq:kick-phase-error}
\end{equation}
The first-order error in estimating $J_{\alpha\leftarrow\beta}$ from half the initial slope is $-\epsilon R_{\alpha\beta}/2$. If $R_{\alpha\beta}=0$, the error is exactly $-J_{\alpha\leftarrow\beta}\sin^2(\epsilon/2)$ and is quadratic to leading order for nonzero current.

\subsection{Binary dephasing and the quench representation}\label{app:kick-comparison}
Johansen expressed binary L\"uders dephasing for a projector of any rank as an equal mixture of the identity and a $\pi$ rotation [Eqs.~(16)--(19) of Ref.~\cite{Johansen2007}]. With the complete projectors of Proposition~\ref{prop:kick}, write $Q_\alpha=\mathbf1-\Pi_\alpha$ and $\widetilde U_\alpha=\mathbf1-2\Pi_\alpha$. Averaging over both outcomes without postselection gives
\begin{equation}
\begin{aligned}
\mathcal D_\alpha(\rho)
&=\Pi_\alpha\rho\Pi_\alpha+Q_\alpha\rho Q_\alpha\\
&=\tfrac12(\rho+\widetilde U_\alpha\rho\widetilde U_\alpha^\dagger).
\end{aligned}
\label{app:eq:binary-dephasing}
\end{equation}
The original and flipped states have identical marginals at the pulse. After evolution under $H$ for time $\tau$, let $q_\beta^0$, $q_\beta^{\mathcal D}$, and $q_\beta^{(\alpha)}$ denote the probabilities of the original block $\beta$ for the unperturbed, dephased, and phase-reversed inputs, respectively. At every time,
\begin{equation}
q_\beta^{\mathcal D}(\tau)
=\tfrac12\bigl[q_\beta^0(\tau)+q_\beta^{(\alpha)}(\tau)\bigr].
\label{app:eq:dephasing-trajectory}
\end{equation}
For stationary $\rho$, $q_\beta^0(\tau)=q_\beta(0)$. Equation~\eqref{app:eq:dephasing-trajectory} then shows that binary dephasing halves the flip-induced change in block probability at every delay. In particular, $\dot q_\beta^{\mathcal D}(0^+)=J_{\alpha\leftarrow\beta}$ for $\beta\ne\alpha$, half the phase-flip slope (Sec.~\ref{par:intro-dephasing}). The initial slope of block $\alpha$ is zero.

The term $Q_\alpha\rho Q_\alpha$ in Eq.~\eqref{app:eq:binary-dephasing} preserves the coherences between blocks other than $\alpha$, so the currents between those blocks are unchanged at $0^+$. Full dephasing $\mathcal D_A$ removes every interblock coherence. All block currents then vanish at $0^+$ [Eq.~\eqref{eq:J}], so the block probabilities in Sec.~\ref{par:dephasing-comparison} can change only at quadratic or higher order~\cite{Gessner2011,Gessner2013}.

For any phase $\phi$, the fixed-projector readout also admits a quench representation. Define
\begin{equation}
H_\alpha(\phi)=\widetilde U_\alpha(\phi)^\dagger H\widetilde U_\alpha(\phi).
\label{app:eq:kick-quench-H}
\end{equation}
Cyclicity of the trace and $[\widetilde U_\alpha(\phi),\Pi_\beta]=0$ give
\begin{equation}
q_\beta^{(\alpha,\phi)}(\tau)
=\Tr\!\left[\rho e^{iH_\alpha(\phi)\tau}\Pi_\beta
 e^{-iH_\alpha(\phi)\tau}\right].
\label{app:eq:kick-quench}
\end{equation}
At $\phi=\pi$ only the incident Hamiltonian blocks change sign. Equation~\eqref{app:eq:kick-quench} holds for any input. Stationarity gives the current readout in Eq.~\eqref{eq:kick}. This connects the protocol to current-to-density quenches~\cite{Killi2012,KilliTrotzky2012}. Implementation costs depend on whether the experiment controls the pulse or the conjugated Hamiltonian.

\subsection{Degenerate clusters and refined measurements}\label{app:kick-degenerate}
Consider an isolated $d_\beta$-fold eigenvalue $p_\beta$ of $\rho_A$. For each branch emerging after the pulse, differentiate the eigenvalue equation at $0^+$ and apply $P_\beta$ from the left. Since $P_\beta\rho_A(0^+)=p_\beta P_\beta$, the terms involving the derivative of the eigenvector cancel. The one-sided slopes are therefore the eigenvalues of $P_\beta\dot\rho_A(0^+)P_\beta$ on $\operatorname{ran}P_\beta$.

The sum of these slopes is $\Tr[P_\beta\dot\rho_A(0^+)P_\beta]=\dot q_\beta^{(\alpha)}(0^+)$ for the fixed projector in Sec.~\ref{par:kick-cluster}. A smoothly continued cluster projector gives the same initial slope because $\Tr[\rho_A\dot P_\beta]=0$ at the pulse, as shown in the proof of Proposition~\ref{app:prop:cont}. At finite delay, the two projectors can give different probabilities.

For disjoint groups $C,D$ of original blocks, flip $P_C=\sum_{\alpha\in C}P_\alpha$ and measure $P_D=\sum_{\beta\in D}P_\beta$. Stationarity and linearity give $\dot q_D^{(C)}(0^+)=2\sum_{\alpha\in C,\beta\in D}J_{\alpha\leftarrow\beta}$, which vanishes for complementary groups by Eq.~\eqref{eq:continuity}. Along a continuous marginal path, the group projector stays continuous across internal gap closures while its external gap stays open~\cite{DavisKahan1970}. Threshold-based reassignment can make it discontinuous.

For a stationary input, flip the complete block $\alpha$. The initial probability slopes for any orthogonal resolution of $P_\beta$ ($\beta\ne\alpha$) sum to $2J_{\alpha\leftarrow\beta}$. If only a subspace of $\alpha$ is flipped, the total slope for $\beta$ is twice the pre-pulse current from $\beta$ into that subspace.

After the complete-block flip, the slopes for rank-one outcomes in $\beta$ are the diagonal entries of $P_\beta\dot\rho_A(0^+)P_\beta$ in the measurement basis. An eigenbasis of this operator yields the individual branch slopes. If the operator is nonzero and traceless, some branches rise and others fall while the block probability is unchanged to first order (SM Sec.~\ref{SM-par:gibbs-slopes}). For a pure joint state, these eigenvalue branches form the corresponding part of the entanglement spectrum, expressed here as squared Schmidt coefficients.

At a kernel block, $\rho\Pi_0=0$ forces all incident currents and branch slopes to vanish at the pulse. Population can appear in this block only at second or higher order in the delay.

\phantomsection\label{app:kick-rates}For the entropy rate in Sec.~\ref{par:kick-entropy}, take a stationary input with full-rank $\rho_A$, flip block $\alpha$, and set $\hbar=1$. The branches emerging from $p_\beta$ have initial slopes that sum to $\dot q_\beta^{(\alpha)}(0^+)$. To obtain this block's contributions to the initial rates of $S_A=-\Tr\rho_A\ln\rho_A$ and the purity, multiply this sum by $-1-\ln p_\beta$ and $2p_\beta$, respectively. After substituting Eq.~\eqref{eq:kick}, we can replace $-1-\ln p_\beta$ by $-\ln(p_\beta/p_\alpha)$ in the entropy sum because stationarity gives $\sum_{\beta\ne\alpha}J_{\alpha\leftarrow\beta}=0$. We obtain
\[
\begin{aligned}
\dot S_A(0^+) &=-2\sum_{\beta\ne\alpha}J_{\alpha\leftarrow\beta}
                         \ln(p_\beta/p_\alpha),\\
\left.\frac{d}{d\tau}\Tr\rho_A^2\right|_{0^+}
 &=4\sum_{\beta\ne\alpha}p_\beta J_{\alpha\leftarrow\beta}.
\end{aligned}
\]
Both rates are weighted sums of signed edge currents. For a pure joint state, the entropy rate measures a change in entanglement.

For the two pure dark states, levels 2 and 3 have opposite initial slopes of equal magnitude after the flip of level 1. With the weights in Eq.~\eqref{eq:dark-weights}, the entropy and purity rates are $-\ln 2$ and $2(p_2-p_3)=5/14$ times the level-2 slope, respectively. Equation~\eqref{eq:dark-readout} then gives $\mp0.15879\Delta$ for the entropy rate and $\pm0.08181\Delta$ for the purity rate.\phantomsection\label{nav:app-end}

\addtocontents{toc}{\protect\ArxivTocSections}
\endgroup
\bibliography{references}
\onecolumngrid
\clearpage
\counterwithout*{equation}{section}
\setcounter{section}{0}
\setcounter{subsection}{0}
\setcounter{subsubsection}{0}
\setcounter{equation}{0}
\setcounter{figure}{0}
\setcounter{table}{0}
\renewcommand{\theHsection}{SM.\arabic{section}}
\renewcommand{\theHequation}{SM.\arabic{equation}}
\renewcommand{\theHfigure}{SM.\arabic{figure}}
\renewcommand{\theHtable}{SM.\arabic{table}}
\theoremstyle{plain}
\renewcommand{\theequation}{S\arabic{equation}}
\renewcommand{\thetable}{S\arabic{table}}
\renewcommand{\thefigure}{S\arabic{figure}}
\renewcommand{\thesection}{S\arabic{section}}
\newtheorem{supptheorem}{Theorem}
\newtheorem{supplemma}[supptheorem]{Lemma}
\newtheorem{suppproposition}[supptheorem]{Proposition}
\newtheorem{suppcorollary}[supptheorem]{Corollary}
\theoremstyle{definition}
\newtheorem{suppdefinition}[supptheorem]{Definition}
\theoremstyle{remark}
\newtheorem{suppremark}[supptheorem]{Remark}
\renewcommand{\thesupptheorem}{S\arabic{supptheorem}}
\let\theorem\supptheorem \let\endtheorem\endsupptheorem
\let\lemma\supplemma \let\endlemma\endsupplemma
\let\proposition\suppproposition \let\endproposition\endsuppproposition
\let\corollary\suppcorollary \let\endcorollary\endsuppcorollary
\let\definition\suppdefinition \let\enddefinition\endsuppdefinition
\let\remark\suppremark \let\endremark\endsuppremark

\phantomsection\label{nav:supplement}
\addtocontents{toc}{\protect\ArxivTocRange{nav:supplement}{nav:sm-end}}
\ArxivSupplementHeading
\addtocontents{toc}{\protect\ArxivTocSupplement}
\begin{center}
{\large\bfseries Supplemental Material:\texorpdfstring{\\}{ }Quantum Undercurrents: Hidden Schmidt Circulation in Stationary States\par}
\end{center}

\noindent The local phase-flip and triangle measurement protocols of main-text Secs.~\ref{sec:kick} and \ref{sec:snapshot-readout} are detailed in Sec.~\ref{SM-sec:protocol}. Section~\ref{SM-sec:numerics} gives the numerical methods and ring data. Table~\ref{SM-tab:ring-examples} lists the preparations and parameters for the main-text ring examples. Section~\ref{SM-sec:systematics} specifies the readout-error and preparation models. Section~\ref{SM-sec:pair-saturation} derives a lower bound on negativity from position-pair coherences, tests it on mixtures with zero complete-block current, and gives the equality condition for pure states. Section~\ref{SM-sec:table-i-discord} derives the optimized discord of the three preparations in main-text Table~\ref{tab:matched-states}. The numerical archive includes a table-to-source guide and expanded validation tables.

\ArxivSupplementContents
\ArxivDisplaySpacing

\section{Numerical methods and verification}\label{SM-sec:numerics}

\textit{Reproducibility.} Independent tests of the stationary states, phase-flip response and triangular ring used double precision with Python 3.12.13, NumPy 2.5.4 and SciPy 1.18.1. The \href{https://github.com/ToelUl/quantum-undercurrents/releases/tag/v0.29-r5}{numerical supplement (v0.29-r5)} describes the matrix constructions, inputs and program coverage. Both authors reviewed and revised the derivations and numerical code prepared with assistance from OpenAI ChatGPT (\mbox{GPT-6.2 Astra} and \mbox{GPT-6.3 Astra}).

\textbf{Quantities.} We set $\hbar=1$ unless a physical unit is shown explicitly. The physical particle current is $j_{\rm avg}=(j_A+j_B)/2$, with $j_X=-\langle\partial H/\partial\phi_X\rangle$. The current $J_{\alpha\leftarrow\beta}$ in Eq.~\eqref{eq:J} runs from complete marginal block $\beta$ to complete block $\alpha$. For a specified pair of Fourier modes, Eq.~\eqref{eq:Fourier-current} gives the signed readout for the calibration Hamiltonian $H_{\rm cal}$. On a translation-invariant ring with a translation-invariant state and $H_{\rm cal}=H$, this is the momentum-channel current $J^{(T)}_{k\leftarrow k'}$.

The position-pair witness is $W=\sum_{a<b}|c_{ab}|-\tfrac12 q_{\rm leak}$ [Eq.~\eqref{SM-eq:W}]. Here $c_{ab}=\langle aa|\rho|bb\rangle$ is a coherence in the site basis, and $q_{\rm leak}$ is the probability that the two particles have different site labels. By Lemma~\ref{SM-app:lem:Wbound}, $W$ is a lower bound on the negativity $\Neg=(\|\rho^{T_B}\|_1-1)/2$. A positive $W$ certifies entanglement. A nonpositive value is inconclusive.

In the tables, $D_X=\|\rho_X-\rho_X^*\|_1/2$ uses occupation-basis conjugation on $X=A,B$. The trace norm $\|\cdot\|_1$ is the sum of singular values. The operator norm $\|\cdot\|$ or $\|\cdot\|_\infty$ is the largest singular value.

\textbf{Scan ensembles.} For the scan in Table~\ref{SM-tab:scan}, we diagonalize the Hamiltonian in the occupation basis and obtain the Schmidt weights by squaring the singular values of each eigenstate's coefficient matrix. All hopping graphs in Table~\ref{SM-tab:scan} are nearest-neighbor cycles governed by Eq.~\eqref{eq:H}. In the translation-invariant classes, $t_A=t_B=t$ and the site energies vanish, except that the offset-mirror class uses $t_B=0.7t$. The five flux pairs are $(0,\pi)$, $(0.3,\pi)$, $(0.3,0.7)$, $(1.1,2.3)$ and $(0,0)$; the $n=2$ classes use the first, third and fourth pairs. Unlisted interaction separations have $V(r)=0$. For the offset-mirror class, each orbit $r\leftrightarrow1-r$ is assigned a Gaussian value of mean zero and standard deviation $t$, before setting $V(0)=V(1)=-8t$.

In the random-coupling classes, draw each hopping $t_{X,a}/t$ uniformly from $[0.5,1.5]$. Each site energy is Gaussian with mean zero and standard deviation $0.5t$. Set $V(a,b)=-8t\delta_{ab}+\xi_{ab}$, where $\xi_{ab}$ is Gaussian with mean zero and standard deviation $t$. Bond phases are uniform on $[-\pi,\pi]$ in the complex classes and zero in the real-$H$ class. In classes without an imposed mirror, draws are independent across species, sites, bonds and ordered $A/B$ site pairs. In the mirror classes, one draw per reflection orbit imposes $t_{X,a}=t_{X,-a-1}$, $\theta_{X,a}=\theta_{X,-a-1}$, $\epsilon_{X,a}=\epsilon_{X,-a}$ and $V(a,b)=V(-a,-b)$, with indices modulo $N$. Each instance draws $N$ uniformly from the integer ranges in the caption.

\textbf{States included in the scan.} We retain states resolved by energy alone or by energy and total momentum. We count singular values above $10^{-7}$ and require at least three, with their squares separated pairwise by more than $10^{-7}$. Candidate antiunitaries are $\Theta=(U_A\mathscr K)\otimes(U_B\mathscr K)$, where $U_A$ and $U_B$ range independently over $\mathbf{1}$ and all reflections $\mathcal R_c$, each optionally composed with that species' conjugation gauge. The two species may have different reflection centers, $c_A\neq c_B$. A state counts as invariant if $|\bra\Psi\Theta\ket\Psi|>1-10^{-8}$ for some enumerated $\Theta$ commuting with $H$. The label ``non-invariant'' means that none of the tested symmetries satisfies this criterion for that state.

\begin{table}[ht]
\caption{Test of Theorem~\ref{thm:1} on $27{,}046$ eigenstates. For each state we take the largest absolute current over all pairs of retained blocks, $J_{\max}=\max_{\alpha\ne\beta}|J_{\alpha\leftarrow\beta}|$. For invariant states we report the largest $J_{\max}/t$ in each row. The last column gives the fraction of non-invariant states in that row with $J_{\max}/t>10^{-6}$. For the four rows with non-invariant states, their median values of $J_{\max}/t$ are $0.33$, $0.045$, $0.24$ and $0.24$ in row order. On translation-invariant rings, $V(0)=-8t$. The even interaction has $V(\pm1)=0.7t$. The mirror-asymmetric interaction has $V(+1)=0.7t$ and $V(-1)=-0.3t$. Only $r=0$ has energy $-8t$ in this class, so a mirror would have to exchange the unequal energies at $r=\pm1$. The offset mirror has $V(r)=V(1-r)$, $V(0)=V(1)=-8t$ and $t_B=0.7t_A$. All 927 states in this class are invariant under an enumerated $(\mathcal R_c\mathscr K)\otimes(\mathcal R_{c+1}\mathscr K)$. Testing only coincident centers classifies all 927 as non-invariant (median $J_{\max}/t=9\times10^{-16}$). Translation-invariant rings use $N=3$--$8$ and five flux pairs for $n=1$, or $N=4$--$7$ and three pairs for $n=2$. Each random class uses 150 instances with $N=3$--$7$ for $n=1$ or 25 with $N=4$--$6$ for $n=2$.}
\label{SM-tab:scan}
\begin{ruledtabular}
\begin{tabular}{p{0.445\textwidth}rrcrr}
Class & Admissible & \multicolumn{2}{c}{Invariant} & \multicolumn{2}{c}{Non-invariant} \\ \cline{3-4}\cline{5-6}
 & states & Count & Largest $J_{\max}/t$ & Count & $J_{\max}/t>10^{-6}$ \\ \hline
translation-invariant ring, $n=1$, $V$ even & 778 & 778 & $9.3\times10^{-13}$ & 0 & -- \\
same, on-site $V$ only & 780 & 780 & $1.7\times10^{-14}$ & 0 & -- \\
same, mirror-asymmetric~$V$ & 781 & 0 & -- & 781 & 100\% \\
same, offset mirror $V(r)=V(1-r)$, $t_B=0.7t_A$ & 927 & 927 & $2\times10^{-13}$ & 0 & -- \\
random-coupling ring, mirror-symmetric, flux, $n=1$ & 4025 & 4025 & $1.5\times10^{-13}$ & 0 & -- \\
random-coupling ring, no spatial symmetry imposed, complex phases, $n=1$ & 4269 & 0 & -- & 4269 & 99.7\% \\
random-coupling ring, no spatial symmetry imposed, real $H$ (protected by $\mathscr K$), $n=1$ & 4080 & 4080 & $0$ & 0 & -- \\
ring, $n=2$ fermions, $V$ even & 2135 & 2135 & $2.6\times10^{-13}$ & 0 & -- \\
ring, $n=2$ fermions, mirror-asymmetric~$V$ & 2160 & 0 & -- & 2160 & 100\% \\
ring, $n=2$ hard-core bosons, $V$ even & 2140 & 2140 & $3.3\times10^{-12}$ & 0 & -- \\
ring, $n=2$ hard-core bosons, mirror-asymmetric~$V$ & 2159 & 0 & -- & 2159 & 100\% \\
\raggedright random-coupling ring, mirror-symmetric, flux, $n=2$~fermions & 2812 & 2812 & $8.7\times10^{-12}$ & 0 & -- \\
\end{tabular}
\end{ruledtabular}
\end{table}

At zero flux with $t_A=t$, $t_B=-t$ and $\mathbf V=(-8,0.5,-0.5)t$, the Gibbs state approaches the equal chiral mixture as $T\to0$. On the temperature grid of Fig.~\ref{SM-fig:thermal-witness}, $W$ changes sign between $T/t\simeq2.453$ and $2.513$. The negativity $\Neg$ is positive at $T/t\simeq2.757$ and numerically zero at $T/t\simeq2.818$.

\begin{table}[ht]
\caption{Values for main-text Table~\ref{tab:interaction_controls} and Supplemental Table~\ref{SM-tab:zero_current_mixtures} at $t_A=-t_B=t$. The four pure rows select the positive-$j_{\rm avg}$ ground state for interactions $\mathbf V/t=(0,0,0),(-8,0,0),(-8,-8,0),(-8,0.5,-0.5)$, respectively. The last interaction also gives the two mixed states. In both, $W>0$ certifies entanglement even though all complete-block currents vanish. Here $j_{\rm pair}=(2/3)\sum_a\Img\rho_{aa,(a+1)(a+1)}$ (indices modulo three); $J^{(T)}_\circ$ is oriented $0\leftarrow1$, $1\leftarrow2$, $2\leftarrow0$ in momentum-index order [Eq.~\eqref{SM-eq:Jest}]. Values below $10^{-14}$ are displayed as zero.}
\label{SM-tab:fig1}
\begin{ruledtabular}
\begin{tabular}{lcccccccc@{\hspace{1.2em}}l}
State & $j_{\rm avg}/t$ & $j_{\rm pair}$ & $\max|J|/t$ & $J^{(T)}_\circ/t$ & $\Neg$ & $W$ & $D_A$ & $D_B$ & spec.\ of $\rho_A$ \\ \hline
No interaction & 0.2887 & 0.1925 & 0 & 0 & 0 & 0 & 0 & 1 & (1) \\
On-site attraction & 0.1319 & 0.5302 & 0 & 0 & 0.8774 & 0.8774 & 0.115 & 0.342 & (0.599, 0.258, 0.143) \\
Offset-center mirror & 0.2236 & 0.2790 & 0 & 0 & 0.5874 & 0.2248 & 0.141 & 0.633 & (0.803, 0.169, 0.028) \\
Mirror asymmetric & 0.1322 & 0.5298 & 0.1547 & $-0.1547$ & 0.8768 & 0.8764 & 0.115 & 0.342 & (0.600, 0.258, 0.142) \\
equal chiral mixture & 0 & 0 & 0 & $-0.1547$ & 0.4196 & 0.4176 & 0 & 0 & (0.600, 0.200, 0.200) \\
Gibbs, $T=0.5t$ & 0 & 0 & 0 & $-0.1587$ & 0.2689 & 0.2671 & 0 & 0 & (0.572, 0.214, 0.214) \\
\end{tabular}
\end{ruledtabular}
\end{table}

\subsection{Additional checks of the analytical results}\label{SM-sec:additionalchecks}

Within each ground-state doublet used for the four controls in main-text Table~\ref{tab:interaction_controls} and the response scan, we diagonalize the species-averaged physical-current operator and select its positive-current eigenvector. The flux derivative uses the whole-ring phase and the forward direction $a\to a+1$.
The response scan retains 33 equally spaced samples over $|\lambda/t|\le0.8$; every second exact-current marker is drawn (17 markers), while the analytic line uses all samples. Equation~\eqref{app:eq:linresp} gives the slope. In Fig.~\ref{fig:2}(a) the block indices $1,2,3$ follow decreasing marginal weights. On the positive-$j_{\rm avg}$ branch near $\lambda=0$, blocks 1 and 2 are spanned by $k_0$ and $k_1$, respectively. Thus the plotted $J_{1\leftarrow2}$ follows $k_1\to k_0$.
Table~\ref{SM-tab:fig1} displays magnitudes below $10^{-14}$ as zero. We use a $10^{-9}$ eigenvalue-merging tolerance to assemble full spectral projectors; this tolerance is separate from display rounding and from the $10^{-10}$ numerical-zero acceptance bound used in the independent reconstruction. The fixed-$K$ residual in Fig.~\ref{fig:2}(b) is below $4\times10^{-16}t$.

In 2000 random pure states ($d_A,d_B\le4$) with random $H_{AB}$, the largest ratio of the current-based lower bound to the actual linear entropy was $0.454$. This is a sampled maximum, not an optimal constant.

\phantomsection\label{SM-case:fixedsector}
For $t_A=t_B=t$, bond phase 0.3 on both species and $\mathbf V=(0.2,1.7,-0.8)t$, all three $K=0$ eigenstates have two distinct marginal weights. In order of increasing energy their resolved current magnitudes are $0.0204t,0.0917t,0.0713t$. In every state the two currents incident on the degenerate block cancel. This cancellation illustrates why Theorem~\ref{thm:2}(iii) requires distinct Schmidt weights (Appendix~\ref{app:proof:converse}).

\leavevmode\phantomsection\label{SM-par:slope-errors}For $t_A=-t_B=t$, $V(0)=-8t$ and $V(\pm1)=\pm\lambda$, Eq.~\eqref{app:eq:linresp} gives the exact oriented slope $-0.309962$ at $\lambda=0$ for the ground member in each chiral sector. In order $K=+2\pi/3,-2\pi/3$, varying the coupling at fixed state gives $-0.337728,-0.453964$ (relative errors $8.96\%,46.46\%$). The change of eigenvector supplies the rest. At $\lambda=0.5t$ the exact magnitude is $0.1547t$ and the linear estimate is $0.1550t$.

Site-basis conjugation exchanges the two zero-flux states and maps each marginal block to the block with the same weight in the conjugate state (Proposition~\ref{app:prop:odd}). In decreasing-weight order the three block currents $J_{1\leftarrow2}=J_{2\leftarrow3}=J_{3\leftarrow1}$ therefore have opposite signs in the two states and common magnitude $0.154703t$ at $\lambda=0.5t$. At the fixed momentum edge $k_1\to k_0$, both states carry $-0.154703t$.
\phantomsection\label{SM-par:finite-size}\textit{Finite size (main-text Sec.~\ref{par:size-scan}).}
For $t_A=t_B=t$, $(\phi_A,\phi_B)=(0,\pi)$, $V(0)=-8t$, $V(+1)=0.7t$, $V(-1)=-0.3t$ and all remaining interactions zero, select the positive-$j_{\rm avg}$ member of the ground doublet. Diagonalizing the full $N^2$-dimensional Hamiltonian gives
\[
\begin{array}{c|rrrrrr}
N &3&4&5&6&7&8\\
\max_{\alpha,\beta}|J_{\alpha\leftarrow\beta}|/t
 &0.1562&0.1319&0.0943&0.0660&0.0468&0.0339
\end{array}
\]
These six finite rings use the same interaction and fluxes.

Across these six sizes on the selected mirror-asymmetric ground-state branch, $W/\Neg=0.9995$--$0.9996$.

\phantomsection\label{SM-sec:crosshistory}

For the triangle with $\mathbf V=(-8,0.5,-0.5)t$, Fig.~\ref{fig:2}(b) and Appendix~\ref{app:sec:anchoredcross} give the relative phase and current of one cross-sector superposition. We separately sample superpositions for an on-site attraction. Here mirror conjugation forces zero block current when it also preserves the state. In the contact model of main-text Sec.~\ref{par:contact-superpositions} with $t_B=-t_A$ and $V(0)=-8t$, equal-weight conjugate-sector superpositions have $|J|<2\times10^{-16}t$, whereas unequal weights give a sampled maximum of $0.0244t$. For the same contact interaction with $t_A=t_B=t$ and zero flux, the sampled maximum is $0.04593t$. Each maximum is over 543 superpositions of the lowest degenerate pair.

\subsection{Correlation bounds and spectral moments}\label{SM-sec:correlation-moments}
For the finite-flux thermal state in main-text Appendix~\ref{app:separable}, a $9\times9$ site-space matrix and three $3\times3$ momentum-sector matrices give the same Gibbs state to double precision with one partition function. Group marginal eigenvalues within $10^{-10}$.

Take $t_A=-t_B=t$, $\mathbf V/t=(-8,0.5,-0.5)$, $T=20t$ and $(\phi_A,\phi_B)=(0.2,0)$. Uniform forward bonds carry phases $(0.2/3,0)$. With $\langle a|k\rangle=e^{ika}/\sqrt3$, a nonzero momentum-transfer block of $H_{AB}$ has norm $|\sum_r V_r e^{2\pi i r/3}|/3=2.68225t$. All marginal weights are distinct and $\max|J|=0.00502183t$. Substitution into main-text Eq.~\eqref{eq:correlation-bound} gives $1.753\times10^{-6}$ nats for the edge bound, compared with $1.970\times10^{-7}$ nats for the global norm $8t$. The direct entropy differences give $C_{\rm spec}=0.01918049723$ and $I(A{:}B)=0.01918049792$ nats.

\begin{table}[ht]
\caption{Independent controls at $T=20t$, with $t_A=t$, $t_B=-t$ and zero site energies. Unless specified, $\mathbf{V}=(-8,0.5,-0.5)t$ and $\phi_B=0$. The current orientation is $0\leftarrow1$, $1\leftarrow2$, $2\leftarrow0$. Spectral ranks refer to complete eigenspaces. The last row deliberately changes the total flux by treating $0.2$ as a bond phase; it tests the convention and is not the primary state.}
\label{SM-tab:thermal-controls}
\begin{ruledtabular}
\begin{tabular}{lcccc}
Case & ranks & $\max|J|/t$ & $J^{(T)}_\circ/t$ & $\Tr\rho^2$ \\
\hline
$\phi_A=0.2$ & $(1,1,1)$ & $0.00502183187$ & $-0.00502183187$ & $0.11662437836$ \\
Zero flux & $(1,2)$ & $0$ & $-0.00502182818$ & $0.11662491387$ \\
Contact $\mathbf{V}=(-8,0,0)t$, $\phi_A=0.2$ & $(1,1,1)$ & $<9\times10^{-17}$ & $<10^{-16}$ (absolute) & $0.11659756446$ \\
Bond phase $0.2$, hence $\phi_A=0.6$ & $(1,1,1)$ & $0.00502186050$ & $-0.00502186050$ & $0.11662022144$ \\
\end{tabular}
\end{ruledtabular}
\end{table}

At zero added flux, $k_1$ and $k_2$ have equal probabilities and span a single block (Table~\ref{SM-tab:thermal-controls}, second row). Increasing the phase on each forward bond of ring $A$ from $0.2/3$ to $0.2$ raises the total flux $\phi_A$ from $0.2$ to $0.6$ (first and last rows). The marginal probabilities become $(0.36641,0.32219,0.31140)$, while the momentum circulation $J^{(T)}_\circ$ changes little. The coefficient of $1/T^2$ in the high-temperature expansion of $J^{(T)}_\circ$ depends only on the interaction [main-text Eq.~\eqref{eq:highT}].

For a marginal spectrum $(0.4,0.4,0.2)$ of a pure state, complete-block pinching gives $C_{\rm spec}=H(0.8,0.2)=0.5004$ nats, while $S(\rho_A)=1.0549$ nats. For a maximally entangled qutrit pair there is one block, so $C_{\rm spec}=0$.

For the white-noise dark pair at $\eta=1/8$ the oriented current magnitude is $0.014318\Delta$. Appendix~\ref{app:noisy-dark} gives the exact separable interval.

For $\mathbf V/t=(-8,0.5,-0.5)$ the high-temperature coefficient in Eq.~\eqref{app:eq:thermal-polynomial} is $-2.04478t^3$; at $T/t=400$ the scaled current $(T/t)^2J^{(T)}_\circ/t$ is $-2.04469$.

\subsection{Independent checks of the exact triangle and snapshot formulas}\label{SM-sec:triangle-snapshot-checks}

All differences reported here are absolute, in the units of the test matrices. To check the three-channel identity underlying Eq.~\eqref{eq:exact-triangle}, we reconstructed the eigenstate currents from energy moments of orders 0, 1, and 2 [Eq.~\eqref{app:eq:energy-moments}]. For 80 random Hermitian $3\times3$ matrices, these currents agreed with those computed directly from the eigenvectors to within $2.00\times10^{-15}$.

We tested the single-sector form of Eq.~\eqref{eq:thermal-exact} in 15 thermal boundary cases, including repeated energies. With Gibbs weights normalized within the sector, the currents obtained by matrix exponentiation and from the integral in Eq.~\eqref{app:eq:positive-divdiff} differed by less than $2.51\times10^{-16}$.

We compared the two sides of Eq.~\eqref{app:eq:snapshot-operator}, the fixed-mode operator identity underlying Eq.~\eqref{eq:snapshot}, in the site basis. Corresponding matrix elements differed by less than $1.34\times10^{-15}$ across ten cases covering offset mirrors, constant interactions, and zero hopping.

The snapshot error model of Sec.~\ref{SM-sec:snapshot} was tested for outcome-dependent retention and misassignment. Exact enumeration at $\mathbf P=(0.2,0.5,0.3)$, $\mathbf V=(-8,0.5,-0.5)t$ and 40 independent shots gives 0.9983 coverage for the nominal 95\% ideal interval.

\begin{table}[ht]
\caption{Parameters and preparations for the ring examples in main-text Secs.~\ref{sec:model} and~\ref{sec:snapshot-readout}. Each ring has one particle, zero site energies, and three sites except in the size scan. For finite hopping, $t_A=t>0$ and interactions are in units of $t$. Triples refer to $r=0,1,2$ unless other offsets are specified. Fluxes $(\phi_A,\phi_B)$ are the total added phases around the two rings, in radians. The $j_{\rm avg}>0$ branch is selected by diagonalizing $(I_A+I_B)/2$ within the ground doublet. Gibbs states include every total-momentum sector.}
\label{SM-tab:ring-examples}
\begin{ruledtabular}
\small
\begin{tabular}{@{}p{.202\linewidth}@{\hspace{.014\linewidth}}c@{\hspace{.014\linewidth}}p{.242\linewidth}@{\hspace{.014\linewidth}}p{.175\linewidth}@{\hspace{.014\linewidth}}p{.271\linewidth}@{}}
\raggedright Comparison & $t_B$ & Interaction & \raggedright Added flux and temperature & \raggedright Preparation and observable \tabularnewline
\hline
\raggedright Interaction controls (Table~\ref{tab:interaction_controls})
 & $-t$ & \raggedright $(0,0,0)$, $(-8,0,0)$, $(-8,-8,0)$, $(-8,0.5,-0.5)$
 & \raggedright $(0,0)$
 & \raggedright Ground branch with $j_{\rm avg}>0$. Compare $j_{\rm avg}$, $\Neg$, and $\max |J|$. \tabularnewline\addlinespace[2.2pt]
\raggedright Mirror breaking [Fig.~\ref{fig:2}(a)]
 & $-t$ & \raggedright $(-8,\lambda/t,-\lambda/t)$
 & \raggedright $(0,0)$
 & \raggedright Ground branch with $j_{\rm avg}>0$. Near $\lambda=0$, $J_{1\leftarrow2}$ uses blocks ranked by decreasing marginal weight. \tabularnewline\addlinespace[2.2pt]
\raggedright Equal-energy preparations [Fig.~\ref{fig:2}(b)]
 & $t$ & \raggedright $(-8,0.5,-0.5)$
 & \raggedright $(0,0)$
 & \raggedright Compare $\boldsymbol{\phi}_1$ with $(\boldsymbol{\phi}_1+\sqrt{3}e^{0.4i}\boldsymbol{\phi}_2)/2$. The components have $K_1=2\pi/3$, $K_2=4\pi/3$. Use each state's complete blocks for $J$. \tabularnewline\addlinespace[2.2pt]
\raggedright Mixtures and temperature scan (Table~\ref{SM-tab:zero_current_mixtures}, Fig.~\ref{SM-fig:thermal-witness})
 & $-t$ & \raggedright $(-8,0.5,-0.5)$
 & \raggedright $(0,0)$\newline $T/t=0.5$ and $0.02\le T/t\le3$
 & \raggedright Equal chiral ground-state mixture ($T\to0$) and Gibbs states. Compare $W$, $\Neg$, and $|J^{(T)}_\circ|$ at $J=0$. \tabularnewline\addlinespace[2.2pt]
\raggedright Exact block splitting (Sec.~\ref{sec:converse}, Appendix~\ref{app:mixed})
 & $-t$ & \raggedright $(-8,0.5,-0.5)$
 & \raggedright $(0,0)$, $(0,10^{-6})$\newline $T=0.5t$
 & \raggedright Gibbs state. Compare the same momentum edge with the current between exact blocks. \tabularnewline\addlinespace[2.2pt]
\raggedright Snapshot and spectral resolution (Sec.~\ref{sec:snapshot-readout})
 & $0.7t$ & \raggedright $(-8,-1,-0.5)$
 & \raggedright $\phi_B=0$, $T=t$\newline $\phi_A=0,1$ or $0.02$
 & \raggedright Gibbs snapshot means give $J^{(T)}_\circ$ at $0$ and $1$. The $0.02$ case tests the resolution of $p_k$ on separate copies. \tabularnewline\addlinespace[2.2pt]
\raggedright Separable thermal states (Sec.~\ref{sec:converse}, Appendix~\ref{app:separable})
 & $-t$ & \raggedright $(-8,0.5,-0.5)$
 & \raggedright $(0,0)$ at $12.74t$\newline $(0.2,0)$ at $20t$
 & \raggedright Both Gibbs states satisfy the separability bound on purity. At $12.74t$, $J=0$. At $20t$, $J_\circ=J^{(T)}_\circ$. \tabularnewline\addlinespace[2.2pt]
\raggedright Classical site mixture (Appendix~\ref{app:snapshot})
 & $0$ & \raggedright Distinct $V_0,V_1,V_2$
 & \raggedright Any flux, $0<T<\infty$
 & \raggedright Set $t_A=0$ also. The site-diagonal Gibbs state has one marginal block and finite $J^{(T)}_\circ$. \tabularnewline\addlinespace[2.2pt]
\raggedright Equal weights at $K=0$ (Sec.~\ref{sec:converse})
 & $t$ & \raggedright $(0.2,1.7,-0.8)$
 & \raggedright $(0.9,0.9)$\newline ($0.3$ per bond)
 & \raggedright Each of the three sector eigenstates has finite $J^{(T)}_\circ$ and zero complete-block current. \tabularnewline\addlinespace[2.2pt]
\raggedright Size scan (Sec.~\ref{SM-sec:additionalchecks})
 & $t$ & \raggedright $(-8,0.7,-0.3)$ at $r=0,+1,-1$, respectively. All other $V_r=0$.
 & \raggedright $(0,\pi)$
 & \raggedright Ground branch with $j_{\rm avg}>0$. Track $\max |J|$ for $N=3,\ldots,8$. \tabularnewline\addlinespace[2.2pt]
\raggedright Atomic implementation (Sec.~\ref{SM-sec:thermal-readout})
 & $-t$ & \raggedright $\simeq(-3.097,-0.998,-1.590)$
 & \raggedright $(0,0)$
 & \raggedright Ground branch with $j_{\rm avg}>0$. The extrapolated interlayer interaction gives a prediction for $J^{(T)}_{0\leftarrow1}$. \tabularnewline
\end{tabular}
\end{ruledtabular}
\end{table}

\subsection{Weighted cycle decomposition}\label{SM-sec:capacity}
The cycle-space and entropy-rate identities are given in Appendix~\ref{app:cycles}.
Fix a graph with symmetric weights $w_{nm}>0$ on its edges and zero weights elsewhere. For antisymmetric edge arrays, use $(\operatorname{div}J)_n=\sum_mJ_{n\leftarrow m}$, $(\nabla\mathbf g)_{n\leftarrow m}=g_n-g_m$ and $\langle J,K\rangle_{w^{-1}}=\sum_{n<m:w_{nm}>0}J_{n\leftarrow m}K_{n\leftarrow m}/w_{nm}$. The weighted Laplacian is $(L_w\mathbf g)_n=\sum_mw_{nm}(g_n-g_m)$. Solving $L_w\mathbf g=\operatorname{div}J$ with zero mean on each connected component defines $J^{\nabla}=w\nabla\mathbf g$ and $J^{\rm cyc}=J-J^{\nabla}$; the latter has zero divergence. The squared cycle norm is $\|J^{\rm cyc}\|_{w^{-1}}^2=\sum_{n<m:w_{nm}>0}(J^{\rm cyc}_{n\leftarrow m})^2/w_{nm}$. The graph and weights are part of this decomposition's definition.

Append an uncorrelated, uncoupled ancilla to subsystem $A$ and extend $H$ by the identity on it. Let $u_\alpha$ be the positive eigenvalues of the ancilla state and assume that the occupied products $p_nu_\alpha$ are pairwise distinct. The edges then split into copies with $J_{n\alpha\leftarrow m\alpha}=u_\alpha J_{n\leftarrow m}$. With capacity weights $w_{nm}=2\sqrt{q_nq_m}\|\Pi_n H\Pi_m\|_\infty$ on the coupling graph, each copy has weights $u_\alpha w_{nm}$. Hence $\sum_{n<m}(J_{n\leftarrow m}^{\rm cyc})^2/w_{nm}$ is unchanged after summing over copies. Uniform weights instead multiply the squared norm of a divergence-free flow by $\sum_\alpha u_\alpha^2$.

\section{Measurement protocols and statistical validation}\label{SM-sec:protocol}
Sections~\ref{SM-sec:kick}--\ref{SM-sec:kickchecks} treat the local response and the joint coherence control on the dark pair. Sections~\ref{SM-sec:snapshot} and~\ref{SM-sec:thermal-readout} give the joint-position readout. The remaining triangle protocols use calibrated species-resolved joint rotations.

\subsection{Local phase-flip estimator and error budget}\label{SM-sec:kick}
For a stationary input under $H$, flip one complete marginal block $P_\alpha$ and measure another original block $P_\beta$ after a delay $s=0,\tau$ [Proposition~\ref{prop:kick}]. Use independent ensembles at each delay. Of the $N_s$ trials at delay $s$, let $n_s$ be the number in which the detector reports block $\beta$. The fraction $\widehat q_\beta(s)=n_s/N_s$ estimates the report probability. Under ideal detection its expectation is $q_\beta^{(\alpha)}(s)$ of Eq.~\eqref{eq:kick-state}. With $\alpha$ fixed, use
\begin{equation}
\widehat J_{\alpha\leftarrow\beta}
=\frac{\widehat q_\beta(\tau)-\widehat q_\beta(0)}{2\tau},\qquad
h_s=\sqrt{\frac{\ln(4/\delta)}{2N_s}},\quad s=0,\tau.
\label{SM-eq:kick-estimator}
\end{equation}
The two Hoeffding intervals hold together with probability at least $1-\delta$. In the ideal model,
\begin{equation}
|\widehat J_{\alpha\leftarrow\beta}-J_{\alpha\leftarrow\beta}|
\le \frac{h_0+h_\tau}{2\tau}
+\frac{\tau}{4}\|[H,[H,\Pi_\beta]]\|_\infty.
\label{SM-eq:kick-ideal-bound}
\end{equation}
Indeed, the second derivative of the probability is bounded by the double-commutator norm; integrating Taylor's remainder and dividing by $2\tau$ gives the second term. Shorter evolution reduces this bias and amplifies counting noise. With comparable shot counts $N$ and nonzero curvature bound, balancing these terms gives $\tau\propto N^{-1/4}$ at fixed confidence. A simultaneous analysis of $L$ edges replaces $\delta$ by $\delta/L$; the union bound does not require independent estimates across edges.

\textit{Calibrated control model.} Let $\sigma$ be the actual pre-pulse state with trace distance $D(\sigma,\rho)=\tfrac12\|\sigma-\rho\|_1\le e_\rho$. The ideal reference pulse has phase $\pi+\epsilon$, with $|\epsilon|\le\epsilon_{\max}$; the actual unitary $V$ satisfies $\|V-\widetilde U_\alpha(\pi+\epsilon)\|_\infty\le e_U$. A time-independent local effect $0\le M\le\mathbf1$, lifted to the joint space, is used for both binary measurements and satisfies $\|M-\Pi_\beta\|_\infty\le e_M$. Both ensembles have the same preparation and pulse statistics and evolve under the target $H$. Define
\begin{equation}
K_\beta=\|[H,\Pi_\beta]\|_\infty,\qquad
L_M=\|[H,[H,M]]\|_\infty.
\label{SM-eq:kick-norms}
\end{equation}
For the real quadrature $R_{\alpha\beta}=2\Rel\Tr(\rho\Pi_\alpha H\Pi_\beta)$ and a known bound $|R_{\alpha\beta}|\le R_{\max}$, the phase contribution can be bounded by
\begin{equation}
B_\phi=\frac{\epsilon_{\max}^2}{4}|J_{\alpha\leftarrow\beta}|
+\frac{\epsilon_{\max}}{2}R_{\max}.
\label{SM-eq:kick-phase-bound}
\end{equation}
The phase bound in Eq.~\eqref{SM-eq:kick-phase-bound} follows from main-text Eq.~\eqref{app:eq:kick-phase-error}. An a priori bound $|J_{\alpha\leftarrow\beta}|,|R_{\alpha\beta}|\le2\|\Pi_\alpha H\Pi_\beta\|_\infty$ makes $B_\phi$ independent of the unknown current. Alternatively, calibrated quadrature measurements give tighter inputs. The finite-time confidence interval is
\begin{equation}
\begin{split}
|\widehat J-J|\le{}&\frac{h_0+h_\tau}{2\tau}+B_\phi
+K_\beta(e_\rho+e_U)\\
&+\tfrac12\|[H,M-\Pi_\beta]\|_\infty
+\frac{\tau L_M}{4}.
\end{split}
\label{SM-eq:kick-error}
\end{equation}
On a joint calibration event with failure probability at most $\delta_{\rm cal}$, Eq.~\eqref{SM-eq:kick-error} holds with total probability at least $1-\delta-\delta_{\rm cal}$. This union bound includes any additional quadrature or stationarity-estimation failures in the calibration allocation. All norms refer to the calibrated target and the same-$H$ implementation model. A measured block error contributes at most $\|H\|_\infty e_M$. For a pulse generated by an approximate projector $\widetilde P_\alpha$ with $\|\widetilde P_\alpha-P_\alpha\|_\infty\le e_P$, its unitary error at the same phase is at most $2e_P$. Additional unitary errors can be added by the triangle inequality. A finite-duration control sequence enters through $e_U$ after its complete propagator is compared with the target pulse; its duration alone does not specify the error. Norm bounds on the uncontrolled generator in the control interaction frame yield a conservative time-integrated bound on $e_U$.

To prove Eq.~\eqref{SM-eq:kick-error}, write $\omega=V\sigma V^\dagger$ and $\omega_\phi=\widetilde U_\alpha(\pi+\epsilon)\rho\widetilde U_\alpha^\dagger(\pi+\epsilon)$. Unitary invariance and the trace-distance triangle inequality give $D(\omega,\omega_\phi)\le e_\rho+e_U$. The derivative observable for the ideal projector is $i[H,\Pi_\beta]$, so half its expectation error is at most $K_\beta(e_\rho+e_U)$. Replacing $\Pi_\beta$ by $M$ adds the commutator term; Taylor's bound for the actual probability adds $\tau L_M/4$. The phase identity and the two sampling intervals complete the bound. With the same post-pulse reference at both times, a common state or readout offset enters through derivatives, avoiding an artificial $1/\tau$ penalty.

For a nonstationary target, let $b_\beta=\operatorname{tr}[\rho\,i[H,\Pi_\beta]]$ be the initial probability slope without the pulse [main-text Eq.~\eqref{app:eq:kick-general}]. If the current estimate in Eq.~\eqref{SM-eq:kick-estimator} is left uncorrected, add $|b_\beta|/2$ to the error bound in Eq.~\eqref{SM-eq:kick-error}. Alternatively, subtract half the independently estimated value of $b_\beta$ from $\widehat J$ and add half the uncertainty in that estimate to the error bound. Preparation variation between the two ensembles and time-dependent detector drift require additional endpoint probability bounds: biases bounded by $a_0,a_\tau$ contribute $(a_0+a_\tau)/(2\tau)$. With actual elapsed time $\tau_a$ and a calibrated error $|\tau_a-\tau|\le e_t$, the use of nominal $\tau$ contributes at most $e_t\|[H,M]\|_\infty/(2\tau)$ relative to evolution for time $\tau$. This follows by integrating the bounded first derivative between the two times. Retaining every binary trial, including a defined failure outcome, makes $M$ a fixed effect. State-dependent postselection requires a separate bound on discarded probability and cannot be absorbed into the shot count.

\textit{Spectral resolution.} When internal splittings are unresolved, choose two disjoint groups of complete marginal blocks, $C$ and $D$, whose gaps to the rest of the spectrum can be calibrated. Flip the phase of group $C$ as a whole and monitor the total probability of group $D$ with its pre-pulse projector $P_D$. For a stationary input, the initial slope of this probability is twice the signed sum of the pre-flip currents from $D$ to $C$ (Appendix~\ref{app:kick-degenerate}). A change of basis within either group leaves both projectors unchanged and hence preserves the sum. Resolving a single complete-block current requires isolating both endpoint blocks.

The external spectral gap controls the sensitivity of each group projector to small perturbations of $\rho_A$~\cite{DavisKahan1970}. For an isolated eigenvalue $p$ separated from the rest of $\rho_A$ by $g>0$, suppose $\|\widetilde\rho_A-\rho_A\|_\infty\le e_A<g/2$. Let $\widetilde P$ collect all perturbed eigenvalues inside the circle $|z-p|=g/2$. The contour representation of the spectral projectors and the resolvent identity give
\begin{equation}
\|\widetilde P-P\|_\infty\le\min\left\{1,\frac{2e_A}{g-2e_A}\right\}.
\label{SM-eq:kick-projector}
\end{equation}
On this contour, the two resolvent norms are bounded by $2/g$ and $(g/2-e_A)^{-1}$; multiplying their product by $e_A$ and the contour length divided by $2\pi$ yields the fraction. The cluster rank is preserved along the perturbation. This bound controls a whole isolated eigenspace even when it splits internally. It supplies $e_P$ or the projector component of $e_M$ when the marginal calibration and external gap are established.

\subsection{A finite-resource sign readout with calibration errors}\label{SM-sec:kick-budget}
For the dark pair in main-text Appendix~\ref{app:sec:dark}, the estimator in Eq.~\eqref{eq:kick-readout} has a finite operating window even with nonzero calibration errors. Take $\hbar=\Delta=1$, pulse $\alpha=1$, and measure $\beta=2$. On the paired subspace, the matrix of $H$ is $h=\mathbf v\mathbf v^{\mathsf T}$ with $\mathbf v=(1,2,3)^T/\sqrt{14}$; the full operator $H=|V\rangle\langle V|$ of main-text Eq.~\eqref{eq:dark-H} vanishes on its complement. Thus
\begin{equation}
|J_{1\leftarrow2}|=\frac{3}{7\sqrt{14}},\qquad
\|\Pi_1H\Pi_2\|_\infty=\frac17,\qquad
K_2=L_2=\frac{\sqrt{10}}7,
\label{SM-eq:kick-budget-norms}
\end{equation}
where $L_2=\|[H,[H,\Pi_2]]\|_\infty$ and $\|H\|_\infty=1$. Since $H$ is a projector, its commutator and double commutator with $\Pi_2$ have the same off-diagonal singular values in the energy decomposition. These norms are those of the full bipartite operators.

Assume a joint calibration event, with failure probability at most $\delta_{\rm cal}=0.01$, on which the bounds in Table~\ref{SM-tab:kick-budget} hold. Both endpoints use the same preparation and pulse statistics, the same fixed effect, and evolution under the target $H$, as in Eq.~\eqref{SM-eq:kick-error}. All trials are retained. These calibration bounds are inputs to the sign guarantee. Section~\ref{SM-sec:chip-design} evaluates a specific circuit with its own modeled errors. Independent copies give $N_{\rm end}=N_0=N_\tau=10^6$ binary trials at each endpoint, with $\tau=0.15$ and $\delta_{\rm read}=0.04$.

\begin{table}[htbp]
\caption{Assumed calibration bounds and error budget for a short-time test of the sign of $J_{1\leftarrow2}$. The budget applies to either pure dark state tested separately. The allowed failure probabilities are $\delta_{\rm cal}=0.01$ for the joint calibration and $\delta_{\rm read}=0.04$ for the readout. The projector error bound $e_P=0.005$ enters both the pulse and the fixed measurement effect. The last column gives contributions to the half-width $B$ of the current interval [Eq.~\eqref{SM-eq:kick-budget-radius}]. Time and current are in units of $\Delta^{-1}$ and $\Delta$, respectively ($\hbar=1$).}
\label{SM-tab:kick-budget}
\begin{tabular}{lll}
\toprule
Source & Bounds and design parameters & Half-width contribution\\
\midrule
Counting & $N_0=N_\tau=10^6$, $\delta_{\rm read}=0.04$ & $0.01011618$\\
Phase & $\epsilon_{\max}=0.01$ rad & $0.00143571$\\
Preparation and pulse & $e_\rho=0.003$, $e_U=2(0.005)+0.002=0.012$ & $0.00677631$\\
Measurement & $e_M=0.005+0.002=0.007$ & $0.00700000$\\
Finite evolution & $\tau=0.15$, $L_M\le K_2+4e_M$ & $0.01799077$\\
Timing & $e_t=10^{-4}$ & $0.00015525$\\
\midrule
\multicolumn{2}{l}{Total (computed before rounding)} & $B=0.04347423$\\
\bottomrule
\end{tabular}
\end{table}

Using $|J|,|R|\le2/7$ makes the phase allowance independent of the unknown signal. The bounds $L_M\le K_2+4e_M$ and $\|[H,M]\|_\infty\le K_2+2e_M$ follow from $\|H\|_\infty=1$. Equation~\eqref{SM-eq:kick-error}, including the timing term, then gives
\begin{equation}
\begin{split}
B={}&\frac{\sqrt{\ln(4/\delta_{\rm read})/(2N_{\rm end})}}{\tau}
+\frac27\left(\frac{\epsilon_{\max}^2}{4}+\frac{\epsilon_{\max}}2\right)
+K_2(e_\rho+e_U)+e_M\\
&+\frac{\tau}{4}(K_2+4e_M)
+\frac{e_t}{2\tau}(K_2+2e_M).
\end{split}
\label{SM-eq:kick-budget-radius}
\end{equation}
The resulting $2B=0.08694846$ is smaller than $|J|=0.11454053$. On the joint calibration and readout event, $|\widehat J-J|\le B$ implies $|\widehat J|>B$, so the interval $[\widehat J-B,\widehat J+B]$ excludes zero with the correct sign. The union bound gives probability at least $1-\delta_{\rm read}-\delta_{\rm cal}=0.95$. This is a sufficient guarantee for either member in one experiment using $2\times10^6$ readout copies. For a simultaneous guarantee on both members, allocate failure probability $0.02$ to each readout and $0.01$ to the joint calibration. This gives $B=0.04420887$ per member and requires $4\times10^6$ target readouts in total. The calibration and readout events need not be independent.

\textit{Projector calibration and its cost.} The original selected eigenvalues have external gap $g=3/28$. Equation~\eqref{SM-eq:kick-projector} certifies $e_P=0.005$ if the target-marginal error satisfies
\begin{equation}
e_A\le\frac{e_Pg}{2(1+e_P)}=2.6652452\times10^{-4}.
\label{SM-eq:kick-budget-gap}
\end{equation}
The known target fixes this gap and its projectors. A calibration based on a separately prepared target-marginal reference can supply the stated error event; its reference error must be included in $e_A$. Tomography of the imperfect preparation instead estimates $\sigma_A$, and its difference from the target must also enter that error. In particular, the global preparation cap $e_\rho=0.003$ alone is too large to imply Eq.~\eqref{SM-eq:kick-budget-gap}. Local tomography provides no certificate of the global trace-distance bound $e_\rho$.

For an explicit conservative calibration count, suppose exact target-marginal reference copies and characterized ideal tomography observables are available. Measure the three $|a\rangle\langle a|$ and the six pair observables $X_{ab}=|a\rangle\langle b|+|b\rangle\langle a|$, $Y_{ab}=-i|b\rangle\langle a|+i|a\rangle\langle b|$, $a<b$, on separate copies. Reconstruct upper entries as $(\langle X_{ab}\rangle+i\langle Y_{ab}\rangle)/2$. If all nine mean errors are at most $a$, the Hermitian reconstruction has operator error at most its Frobenius error $\sqrt6a$. Hoeffding's bound for outcomes in $[-1,1]$ therefore gives the sufficient count per setting
\begin{equation}
n_{\rm tom}=\left\lceil\frac{12\ln(18/\delta_{\rm tom})}{e_A^2}\right\rceil.
\label{SM-eq:kick-tomography-count}
\end{equation}
For $\delta_{\rm tom}=0.005$, this is $1\,383\,315\,647$ per setting, or $12\,449\,840\,823$ reference copies; one tomography event controls both selected projectors. The remaining $0.005$ of $\delta_{\rm cal}$ covers the other joint calibration certificates. This deliberately conservative construction separates the finite projector-calibration overhead from the two-million-copy readout. Global preparation, pulse, detector, phase, clock and tomography-apparatus certification require their own resources. The count is a sufficient planning bound rather than an optimized experimental requirement.

For the white-noise mixtures in main-text Eq.~\eqref{eq:noisy-dark} at $\eta=1/8$, the phase, preparation, pulse and detector terms in Eq.~\eqref{SM-eq:kick-budget-radius} already sum to $0.01521$ under the bounds in Table~\ref{SM-tab:kick-budget}. This exceeds half the current magnitude, $0.01432/2$, so increasing the number of readout trials alone cannot satisfy the sufficient condition $2B<|J|$. The external gap falls to $3/224$. At fixed $e_P$, Eq.~\eqref{SM-eq:kick-budget-gap} then reduces the allowed target-marginal error $e_A$ by a factor of eight, increasing the reference-copy count in Eq.~\eqref{SM-eq:kick-tomography-count} by a factor of about 64.

\subsection{Two-transmon compilation and experimental budgets}\label{SM-sec:chip-design}
Table~\ref{SM-tab:trial-costs} gives the trial counts and calibrations for the phase-flip tests in main-text Sec.~\ref{sec:kick-calibration}. Section~\ref{SM-sec:kick-budget} derives the short-time guarantee under independently bounded control errors. Here we evaluate how the three tests perform in the circuit model of main-text Sec.~\ref{sec:chip}.

\begin{table}[htbp]
\caption{Phase-flip tests on the pure dark states $|\Psi_\pm\rangle$ in main-text Fig.~\ref{fig:dark-readout}(b). The trial counts suffice under the stated calibrations and distribution-free Hoeffding sampling bounds.}\label{SM-tab:trial-costs}
\begin{tabular}{@{}p{0.235\linewidth}p{0.215\linewidth}p{0.48\linewidth}@{}}
\toprule
Experimental test & Trials in this design & Calibration and model result \\
\midrule
\raggedright Distinguish the two preparations at $u=\pi/2$
 & \raggedright 512 target trials per state
 & \raggedright With differential detection and drift bias bounded by 0.02, the lower confidence bound on the preparation contrast is at least 0.0576 in at least 95\% of repetitions under the nominal model. \tabularnewline[3pt]
\raggedright Determine the sign from the short-time slope at $u=0,0.15$
 & \raggedright 2 million target trials for one state, 4 million for both signs jointly
 & \raggedright The control bounds in Sec.~\ref{SM-sec:kick-budget} give 95\% sign coverage. The nominal circuit biases of about 0.016 exceed the sufficient bound of 0.00844 for each probability difference, and even its infinite-count limit of 0.01273. \tabularnewline[3pt]
\raggedright Test each program's ideal sign at $u=\pi/2,3\pi/2$
 & \raggedright 96 million reference trials and 80,000 fresh target trials for both programs
 & \raggedright With an independently certified systematic allowance $b_{\rm sys}\le0.00025$, the nominal synthetic reference counts pass the 0.210 bias cap [Eq.~\eqref{SM-eq:cal-certificate}] for both programs. At doubled decoherence both modeled biases exceed the cap. \tabularnewline
\bottomrule
\end{tabular}
\par\smallskip
\begin{minipage}{\linewidth}
\footnotesize\textit{Independent controls.} Testing both marginals for agreement within a trace distance of 0.05 uses 64 million trials. A conservative projector calibration for the short-time test uses 12.45 billion reference copies (Sec.~\ref{SM-sec:kick-budget}). The two-delay counts exclude the cost of certifying $b_{\rm sys}$.
\end{minipage}
\end{table}

The transmon hardware levels $0_{\mathrm{hw}},1_{\mathrm{hw}},2_{\mathrm{hw}}$ encode logical levels $1,2,3$, respectively. A hardware subscript on a ket or dyad applies to every digit inside. Let $a,b\in\mathbb Z_3$ label the digits in a hardware ket. A local unitary $L$ prepares the three bright amplitudes from $|0\rangle_{\mathrm{hw}}$. With $S|a,b\rangle_{\mathrm{hw}}=|a,(b+a)\bmod 3\rangle_{\mathrm{hw}}$ and $U_{\rm enc}=S(L\otimes I)$, the nine-dimensional evolution at $u=\Delta\tau/\hbar$ is
\[
U_{\rm enc}\,\exp\!\left[-iu(|00\rangle\langle00|)_{\mathrm{hw}}\right]\,U_{\rm enc}^\dagger .
\]
To prepare either dark state, use two adjacent rotations and a diagonal frame on $A$ to set its complex amplitudes, then apply $S$. Apply the phase flip to the prepared state. The joint evolution then begins with $U_{\rm enc}^\dagger$, the rightmost factor in the expression above.

\textit{Native operations.} The Q5/Q6 gate is $CZ^\dagger|a,b\rangle_{\mathrm{hw}}=e^{-2\pi iab/3}|a,b\rangle_{\mathrm{hw}}$~\cite{Goss2022}. Fourier conjugation on $B$ gives either direction of $S$. To synthesize the central phase, use $a,b,b+a,b-a$ over $\mathbb Z_3$. Their zero indicators sum to $1+3\,\mathbf1_{a=b=0}$. Apply $-u/3$ to each zero indicator, computing and uncomputing each sum or difference on $B$ with $S$ or $S^\dagger$. The product gives the joint phase up to a scalar. After its removal the compiled operator agreed with the matrix exponential within $1.1\times10^{-14}$ in operator norm over 65 angles. Counts below include the local Fourier rotations.

\begin{center}
\begin{tabular}{lrrrr}
Stage & $CZ^\dagger$ & Rotations & Frames & Time ($\mu$s)\\ \hline
Preparation & 1 & 8 & 3 & 0.82\\
Local reversal & 0 & 0 & 1 & 0\\
Evolution at $u=\pi/2$ & 6 & 40 & 16 & 4.68
\end{tabular}
\end{center}
Using the measured 580 ns entangler and an assumed 30 ns per rotation gives the sequential times above, before reset and detection. The programmed phase sets $u$. Even at $u=0$, we retain all entangling gates and basis changes, so the evolution stage still takes $4.68\,\mu\mathrm{s}$ under these timing assumptions. Diagonal frames take zero time and propagate to subsequent drives relative to the interaction phase.

\textit{Direct measurement of the same edge.} In the paper's level convention, write $\sigma_+=|2\rangle\langle1|$, $\sigma_-=\sigma_+^\dagger$ and $Y_{12}=-i(\sigma_+-\sigma_-)$ on $A$. Logical levels 1 and 2 correspond to $0_{\mathrm{hw}}$ and $1_{\mathrm{hw}}$. The current operator on the two-qutrit space is $O_{12}=(\Pi_1 H\Pi_2-\Pi_2 H\Pi_1)/i$. The inverse controlled sum $S^\dagger$ takes $|a,a\rangle_{\mathrm{hw}}$ to $|a,0\rangle_{\mathrm{hw}}$ by subtracting the digit on $A$ from that on $B$ modulo three. In particular, $|00\rangle_{\mathrm{hw}}$ stays fixed and $|11\rangle_{\mathrm{hw}}$ maps to $|10\rangle_{\mathrm{hw}}$. Consequently
\begin{equation}
 S^\dagger O_{12}S=-\Delta v_1v_2\,Y_{12}\otimes(|0\rangle\langle0|)_{\mathrm{hw},B} .
 \label{SM-eq:direct-score}
\end{equation}
On copies of the unflipped input apply $S^\dagger$, rotate the $A$ quadrature to a measured basis, and read both sites. Score the $Y$ eigenvalue $+1$ or $-1$ when $B$ reports $0_{\mathrm{hw}}$ and $A$ lies in the measured two-level subspace. All other outcomes score zero. Average over \emph{all} trials. The ideal means for $|\Psi_+\rangle,|\Psi_-\rangle$ are $-0.80178,+0.80178$, respectively, giving $J_{1\leftarrow2}/\Delta=+0.11454,-0.11454$. Counting preparation and measurement on the prepared input separately, this control uses two entanglers, 15 rotations and six zero-duration frames (1.61~$\mu$s under the timing assumptions above). The evolved-state protocol uses seven entanglers. With the gate-noise model below and ideal joint four-level detection, the predicted direct scores are $(-0.73352,+0.73351)$ at nominal decoherence and $(-0.67254,+0.67258)$ at doubled rates. Certifying the device result requires a separate calibration of the inverse sum, quadrature rotation and joint outcome assignment, including leakage. The single-site binary detection cap for the phase-flip circuit applies only to that circuit. For the positive dark state, the nominal two-delay difference is 0.25066 with single-site detection error. The decoded measurement gives $4\widehat J_{\rm dir}/\Delta\simeq0.419$ with ideal joint detection. These responses fall 45.3\% and 8.5\% below their common ideal value of 0.45816, respectively, and their ratio is about 0.60. Each detector requires its own calibration to interpret the ratio on a device.

With independent rotations on the two sites, set $X=|1\rangle\langle2|+|2\rangle\langle1|$ and $Y=Y_{12}$ in paper levels. On one ensemble measure $X$ on $A$ and $Y$ on $B$. On a second ensemble interchange the axes. In each setting rotate the two eigenkets to distinct detection levels and assign $+1,-1$ to their respective outcomes. The other logical level and detected leakage score zero. Multiply the two local scores in each trial, retain every trial, and average the two setting means with equal weight. Multiplication by $-\Delta v_1v_2$ gives Eq.~\eqref{eq:direct-dark}. This comparison requires calibrated rotations on both sites, stable relative axes and joint outcome assignment, and uses only local rotations after preparation. The decoded method uses one setting and an entangling measurement gate. For imperfect preparations both estimate the same fixed operator. Interpreting it as a spectral-block current requires these projectors to be the marginal eigenspaces of that preparation.

\textit{Illustrative noise model.} After each timed operation apply independent four-level relaxation and Markovian dephasing. For the transition $0_{\mathrm{hw}}\leftrightarrow1_{\mathrm{hw}}$, Q5 and Q6 have relaxation times $(45,58)\,\mu{\rm s}$ and Ramsey times $(36,76)\,\mu{\rm s}$. For $1_{\mathrm{hw}}\leftrightarrow2_{\mathrm{hw}}$ the corresponding pairs are $(33,28)$ and $(10,18)\,\mu{\rm s}$ (Supplementary Table~2 of Ref.~\cite{Goss2022}). Independent phase diffusion on the projectors onto levels at or above $1_{\mathrm{hw}}$ and $2_{\mathrm{hw}}$ reproduces the adjacent coherences and specifies the higher ones. Each entangler adds a $2_{\mathrm{hw}}\to3_{\mathrm{hw}}$ leakage probability of 0.002 and a $0.015$-rad phase error on $|22\rangle_{\mathrm{hw}}$. Preparation adds a $0.02$-rad adjacent-level rotation. The paired component along $\mathbf x=(2,-1,0)^T/\sqrt5$ acquires phase $-0.01u$ before evolution. If $p$ is the simulated probability of finding $A$ in $1_{\mathrm{hw}}$, the detector reports that level with probability $0.96p+0.02\pm0.002$, with sign set by preparation. The modeled quarter-period contrast is 0.252425 at nominal decoherence and 0.14984 at doubled rates.

\textit{Distinguishing two inputs at a common delay.} At $u=\pi/2$, subtract the fraction of $1_{\mathrm{hw}}$ reports for $|\Psi_-\rangle$ from that for $|\Psi_+\rangle$. Denote this difference by $\widehat D_{\rm prep}$ and its mean by $D_{\rm prep}$. For $n=512$ independent copies per arm, the two-sided Hoeffding half-width for this difference is $h=\sqrt{\ln(2/0.04)/n}=0.087411$. An independent calibration bounds the differential detection and drift bias by 0.02 with failure probability at most 0.01. The lower confidence endpoint for the bias-corrected contrast is $L(\widehat D_{\rm prep})=\widehat D_{\rm prep}-h-0.02$. At the nominal mean $D_{\rm prep}=D_0=0.252425$, this gives $L(D_0)=0.14501$. On the counting event, $\widehat D_{\rm prep}\ge D_0-h$, so $L(\widehat D_{\rm prep})\ge D_0-2h-0.02\simeq0.05760$. The first row of Table~\ref{SM-tab:trial-costs} gives this repeated-experiment bound. Counting and calibration succeed jointly with probability at least $1-0.04-0.01=0.95$.

\textit{Two finite delays on each preparation.} At each delay measure only $A$ and record whether the detector reports level $1_{\mathrm{hw}}$. For program $s\in\{+,-\}$, let $D_s$ be its report probability at $u=\pi/2$ minus that at $u=3\pi/2$. The ideal difference is $D_{*,s}=4J_{1\leftarrow2}/\Delta$ for the corresponding dark state. Interleave both delays and both preparations. The simulated probability pairs $(0.48010,0.22944)$ and $(0.22767,0.48151)$ give $D_+=0.25066$ and $D_-=-0.25384$, respectively. The absolute biases $|D_s-D_{*,s}|$ are 0.20750 and 0.20432. Doubling the decoherence rates gives differences $+0.14551,-0.14863$ and biases 0.31265 and 0.30954. The programmed angle changes between delays. Ideal periodicity imposes no periodicity on device errors.

\textit{Bias calibration for two specified preparations.}\phantomsection\label{SM-sec:target-cert}
First consider an input presented after preparation. Let $F$ and $F_*$ be the physical and ideal differences of the endpoint effects at this input. In the nominal model, $\|F-F_*\|_\infty=0.39325$ on the nine logical levels. For example, the reference $(|22\rangle+i|33\rangle)/\sqrt2$ in paper levels gives differences 0.48043 and 0.85714. Even perfect preparation cannot make this uniform bound smaller than 0.210.

For a bound specific to the two programs, insert trusted reference states \emph{before} running each complete preparation, pulse, evolution and detection sequence. The target reset is $R_0=(|00\rangle\langle00|)_{\mathrm{hw}}$. Reset $A$ to $0_{\mathrm{hw}}$ and prepare $B$ in $(\sqrt3|0\rangle_{\mathrm{hw}}\pm|1\rangle_{\mathrm{hw}})/2$ or in $|1\rangle_{\mathrm{hw}}$. Their joint projectors $R_+,R_-,R_1$ obey
\begin{equation}
 R_0=\sum_{j=+,-,1}w_jR_j,\qquad
 (w_+,w_-,w_1)=(2/3,2/3,-1/3).
 \label{SM-eq:cal-input}
\end{equation}
These weights reconstruct the target expectation by linearity. The references enter through the same input port with no intervening reset. For each program and delay, the target and reference states must undergo the same subsequent physical map up to independently bounded drift. This map includes preparation error and leakage.

Let $D_{sj}$ be the physical report-probability difference for program $s$ and reference $j$, and $D^*_{sj}$ the difference calculated from the complete ideal circuit on that reference. Auxiliary inputs need not produce stationary states. For each program the signed bias $b_s=D_s-D_{*,s}$ on the target reset satisfies
\begin{equation}
 b_s=\sum_j w_j(D_{sj}-D^*_{sj}).
 \label{SM-eq:cal-bias}
\end{equation}
With the matched maps and ideal inputs of Eq.~\eqref{SM-eq:cal-input}, the two sums in Eq.~\eqref{SM-eq:cal-bias} reconstruct the target differences separately. Thus $\sum_jw_jD_{sj}=D_s$ and $\sum_jw_jD^*_{sj}=D_{*,s}$. The weighted ideal differences are $+0.458162$ and $-0.458162$. The weighted synthetic reference counts give $+0.25064$ and $-0.25362$. The calibration therefore compares each specified program's reconstructed response with an ideal value whose sign is already fixed. Fresh target samples independently measure the same program response.

Three probes, two delays and two programs give twelve calibration settings. Use $n_c$ independent shots per setting. Since $\sum_j w_j^2=1$, the two bias estimates have joint Hoeffding radius $h_c=\sqrt{\ln(4/\delta_c)/n_c}$. Let $b_{\rm sys}$ bound the total reference, reset, ideal-reference and drift errors in each reconstructed difference. For example, with trace-distance errors $d_j$ of the reference inputs and $d_0$ of the test reset, the input contribution is at most $2d_0+2\sum_j|w_j|d_j$. A difference of binary effects has spectral diameter at most two. If all probes share one calibration map per program and delay, an effect drift of at most $\epsilon$ per endpoint from that map to the target map contributes at most $2\epsilon$. Probe-specific departures from the shared map enter with $|w_j|$ for each endpoint. Any error in the ideal auxiliary differences enters with the absolute weights. These bounds assume that the subsequent device operation does not depend on which reference was selected. Correlated drift or a reference-dependent device memory requires a separate bound.

Take $n_c=8\times10^6$, $\delta_c=0.005$, and a separately certified $b_{\rm sys}=0.00025$ with joint failure probability at most 0.005. Set
\begin{equation}
 C=\max_s|\widehat b_s|+h_c+b_{\rm sys},\qquad h_c=0.00091410 .
 \label{SM-eq:cal-certificate}
\end{equation}
The upper bound covers both target biases with at least 99\% probability. Accept the calibration if $C\le0.210$. The 96 million auxiliary shots estimate the six reference differences (Table~\ref{SM-tab:trial-costs}). For comparison, directly sampling the target reset $8\times10^6$ times per program and delay uses 32 million trials. Under the same independent sampling assumptions, these four groups give the same simultaneous counting radius $h_c$. Drift and systematic errors require separate bounds in either design. The reference trial count excludes the cost of certifying $b_{\rm sys}$. For example, if reset and reference inputs exhaust this allowance equally in trace-distance tolerance, each must have $d\le4.6875\times10^{-5}$. Additional drift or reference-model error reduces that allowance.

At nominal model means the signed biases are $-0.207501$ and $+0.204324$. Even the adverse value $\max_s|b_s|+2(h_c+b_{\rm sys})=0.209830$ is below the cap. One synthetic binomial record (PCG64, seed 250021) gives upper bounds of 0.20869 and 0.20571, rounded up, with the assumed systematic allowance. The archive supplies the ideal reference predictions and all twelve counts. These are simulated calibration results. A device test requires an independent bound on $b_{\rm sys}$ and measured reference counts. With doubled decoherence the target biases exceed the cap.

\textit{Held-out target readouts.} For an accepted calibration use $n=20{,}000$ independent target trials per program and delay. Write $\widehat D_s$ for the two observed fraction differences. Their simultaneous counting error is at most $h=\sqrt{\ln(4/0.04)/n}=0.0151743$ with probability at least 0.96. Using $c=0.210$, the two ideal target-current intervals are
\[
 \frac{\Delta}{4}\,[\widehat D_s-(c+h),\,\widehat D_s+(c+h)] .
\]
The joint calibration and counting events have probability at least 0.95. On this event an accepted calibration gives intervals covering both ideal currents. Since $|D_{*,s}|=0.458162>2(c+h)$, both exclude zero with the correct sign. Their half-width is $0.05629\Delta$. The design margin $|D_{*,s}|-2(c+h)=0.00781$ is 1.7\% of the ideal difference. Across complete repetitions the chance of accepting and reporting an incorrect sign is at most 5\%. When the calibration bound exceeds the cap the test withholds a sign assignment. After calibration passes, 80,000 held-out target readouts bring the total to 96,080,000 trials. The resulting intervals test agreement with the two ideal program signs under the stated bias cap. Certifying $b_{\rm sys}=0.00025$ and checking both marginals require separate trials. For an independent measurement of the prepared current, compare the joint observable in main-text Eq.~\eqref{eq:direct-dark} with the local response on separate copies. Interpreting the measured edge requires the original marginal projectors and stationarity under the physical evolution. For the equal mixture, report the offset and interval for each measurement. A claim of agreement with zero to a prescribed tolerance requires the interval to lie within that tolerance.

\textit{Short-time test of this circuit.} For each preparation, subtract the modeled report probability at zero delay from that at $u=0.15$ and divide the difference by $2u$. The smaller of the two estimated current magnitudes is $j_{\min}=0.05938$ in units of $\Delta$. With $10^6$ trials per input per endpoint, $h_s=\sqrt{\ln(4/0.04)/10^6}$ simultaneously bounds the counting errors in both probability differences. The ideal finite-time curvature allowance is $u\sqrt{10}/28$ in current units. The observed difference can lie $h_s$ closer to zero than its mean, and the counting interval extends another $h_s$ toward zero. At these model means the sufficient absolute bias cap per probability difference is therefore $2u(j_{\min}-u\sqrt{10}/28)-2h_s\simeq0.00844$. The modeled biases 0.01608 and 0.01603 exceed even the infinite-count allowance of 0.01273. Section~\ref{SM-sec:kick-budget} gives the separate short-time guarantee conditional on independently bounded control errors.

\textit{Marginal-equivalence and drift controls.} Include the leakage level. On both subsystems of each preparation measure four level probabilities and both Hermitian quadratures of the six coherences. At $10^6$ shots per setting ($64\times10^6$ trials), the 32 arm differences have simultaneous half-width $h_m=2\sqrt{\ln(64/0.04)/10^6}$. Converting by the Frobenius bound gives trace-distance radius $\sqrt{10}h_m=0.01718$. For modeled distance 0.00288 and joint differential trace bias cap 0.005, the adverse-direction upper endpoint is at most $0.00288+2(0.01718)+2(0.005)<0.04725$, below a prespecified equivalence margin of 0.05.

For the drift control, omit the phase flip and compare the $1_{\mathrm{hw}}$ report frequencies on $A$ at $u=0$ and $u=\pi/2$ separately for each preparation. Use 200,000 trials per arm per endpoint. With a residual difference cap of 0.004, the upper bound on the drift in the probability of finding $A$ in level $1_{\mathrm{hw}}$ is 0.02198 at the design means. Each task has its own confidence allocation.

A joint stationarity control measures the bright probability $p_V$ by applying calibrated $U_{\rm enc}^\dagger$ and detecting the pair $|00\rangle_{\mathrm{hw}}$. Under the rank-one target a purification gives the trace-distance displacement bound $2|\sin(u/2)|\sqrt{p_V(1-p_V)}$. Within the paired subspace, joint superpositions of the two dark basis vectors also test residual splittings. Applying the bound to the device requires independently characterized evolution.

\subsection{Independent checks of the phase-flip identities}\label{SM-sec:kickchecks}
We tested Eq.~\eqref{app:eq:kick-general} at five pulse phases, including the $\pi$ flip of Eq.~\eqref{eq:kick}. We used 60 random stationary inputs ($d_A=2,3,4$, $d_B=2,3$) and 24 nonstationary inputs ($d_A=2,3,4$, $d_B=2$). For the latter, we subtracted the unpulsed rate $b_\beta$.

Across these inputs and the additional control states, the initial rates from Eq.~\eqref{app:eq:kick-general} and the commutator differed by less than $8.89\times10^{-16}$ in the respective matrix units. For $\pi$ pulses, we also propagated the state by matrix exponentiation. Centered differences of the block probabilities with a time step of $10^{-5}$ agreed with the commutator rates to within $7.33\times10^{-11}$.

\leavevmode\phantomsection\label{SM-par:gibbs-slopes}For the zero-flux Gibbs state discussed in main-text Sec.~\ref{par:zero-current-entanglement} (Table~\ref{SM-tab:zero_current_mixtures}), $t_A=t$, $t_B=-t$ and $T=0.5t$. The weights at $k_0,k_1,k_2$ are $(0.57180,0.21410,0.21410)$. Flipping the phase of the $k_0$ block gives initial slopes $(0,-0.31742,+0.31742)t/\hbar$ in this order. The opposite slopes at $k_1$ and $k_2$ sum to zero in their common block (main-text Sec.~\ref{par:kick-cluster} and Appendix~\ref{app:kick-degenerate}). The separable Gibbs preparation of Eq.~\eqref{app:eq:separable-true} has three distinct weights. The same flip gives initial slopes $-0.01004t/\hbar$ at $k_1$ and $+0.01004t/\hbar$ at $k_2$.

\subsection{One-setting position-snapshot estimator}\label{SM-sec:snapshot}
In the uniform three-site Hamiltonian, the mean of the three signed current operators for the fixed momentum edges is diagonal in position [main-text Eq.~\eqref{app:eq:snapshot-operator}]. Its expectation is $\sum_rw_rP_r$ for every joint state. For the stationary, translation-invariant state of main-text Eq.~\eqref{eq:snapshot}, the three edge currents agree and this expectation equals $J^{(T)}_\circ$. Each detected pair contributes one relative displacement $r_s$. With calibrated interactions $\widehat V_r$, compute scores $\widehat w_r$ from Eq.~\eqref{eq:snapshot} and let $R_w=\max_r\widehat w_r-\min_r\widehat w_r$. For $M$ independent outcomes from accepted pairs, define
\begin{equation}
\widehat J=\frac1M\sum_{s=1}^M\widehat w_{r_s},\qquad
\epsilon_{\rm stat}=R_w\sqrt{\frac{\ln(2/\delta)}{2M}}.
\label{SM-eq:snapshot-estimator}
\end{equation}
For ideal calibrated scores and independently sampled pairs from the target ensemble, this estimator is unbiased for $\sum_rw_rP_r$ and has variance $\operatorname{Var}_{\mathbf{P}}(w)/M$. Hoeffding's inequality bounds its statistical error by $\epsilon_{\rm stat}$ with probability at least $1-\delta$. All pairs are measured in the same position basis.

Assume the calibrated interactions satisfy $\max_r|\widehat V_r-V_r|\le\epsilon_V$. Among accepted pairs, the conditional probability of misassignment is at most $\eta$. At most a fraction $\ell$ of the target ensemble is discarded. The accepted outcomes are independent draws from one fixed preparation and detection process. Arbitrary outcome-dependent loss is allowed within the bound $\ell$. If $\mathbf{Q}$ is the observed accepted-outcome distribution, its total-variation distance from the target $\mathbf{P}$ satisfies $\operatorname{TV}(\mathbf{Q},\mathbf{P})\le\min(1,\eta+\ell)$. The score calibration gives $\max_r|\widehat w_r-w_r|\le2\sqrt3\epsilon_V/9$. Therefore
\begin{equation}
\begin{split}
 \left|\widehat J-\sum_rw_rP_r\right|\le B_J
={}&\epsilon_{\rm stat}+R_w\min(1,\eta+\ell)\\
&+\frac{2\sqrt3}{9}\epsilon_V
\end{split}
\label{SM-eq:snapshot-error}
\end{equation}
with confidence at least $1-\delta$, conditional on those calibration bounds. If their joint calibration event has failure probability $\delta_{\rm cal}$, the unconditional confidence is at least $1-\delta-\delta_{\rm cal}$. The interval excludes zero when $|\widehat J|>B_J$. Let $B_{\rm sys}=B_J-\epsilon_{\rm stat}$ be the sum of the two systematic terms. For a requested half-width $\epsilon>B_{\rm sys}$, it suffices to take $M\ge R_w^2\ln(2/\delta)/[2(\epsilon-B_{\rm sys})^2]$.

The loss bound follows by writing $\mathbf{P}=(1-\ell')\mathbf{P}_{\rm acc}+\ell'\mathbf{P}_{\rm lost}$ with $\ell'\le\ell$. Coupling correctly and incorrectly assigned accepted outcomes gives $\operatorname{TV}(\mathbf{Q},\mathbf{P}_{\rm acc})\le\eta$. The expectation of a score with range $R_w$ changes by at most $R_w\operatorname{TV}$. These statements prove Eq.~\eqref{SM-eq:snapshot-error} without assuming outcome-independent detection. When the discarded fraction is unbounded, the declared target must be the accepted ensemble. Setting-dependent drift, correlated pair outcomes and unknown calibration errors require their own bounds (see Sec.~\ref{SM-sec:thermal-readout} for shared fluctuations within an image).

\textit{From an average to a resolved edge.} With $k_m=2\pi m/3$ and $H_{\rm cal}=H$, let $I_0,I_1,I_2$ denote the readouts of Eq.~\eqref{eq:Fourier-current} for $k_1\to k_0$, $k_2\to k_1$ and $k_0\to k_2$, respectively. Their mean is $\bar I=(I_0+I_1+I_2)/3=\sum_rw_rP_r$. For the fixed mode probabilities $p_k=\Tr(\rho\hat Q_k)$, continuity gives $\dot p_{k_0}=I_0-I_2$, $\dot p_{k_1}=I_1-I_0$ and $\dot p_{k_2}=I_2-I_1$ in units with $\hbar=1$. If independent measurements bound $\max_k|\dot p_k|\le\epsilon_{\rm bal}$, then $|I_m-\bar I|\le2\epsilon_{\rm bal}/3$ for each edge. Add this term to $B_J$ when estimating one edge. The snapshot mean alone does not give the imbalance. The correlator protocol of Sec.~\ref{SM-sec:protJ} measures each edge separately.

\textit{From a momentum edge to a spectral block.} For a translation-invariant marginal and calibrated Fourier projectors, $M_p$ independent ideal momentum measurements give simultaneous intervals of radius $\epsilon_p=\sqrt{\ln(6/\delta_p)/(2M_p)}$. Observed gaps larger than $2\epsilon_p$ distinguish the corresponding weights with failure probability at most $\delta_p$. Combine this allocation with the snapshot and balance errors for a complete-block interpretation. If two weights are unresolved, the current from one specified group to another is the signed sum of all edges between them [Appendix~\ref{app:kick-degenerate}]. Spectral gaps around the chosen groups are needed to identify their projectors. The snapshot by itself gives the average over fixed modes. Mode-projector uncertainty requires its own calibration.

\subsection{A thermal masking test with independent readouts}\label{SM-sec:thermal-readout}
For the Gibbs comparison in main-text Sec.~\ref{sec:snapshot-readout}, take $t_A=t$, $t_B=0.7t$, $(V_0,V_1,V_2)=(-8,-1,-0.5)t$, $T=t$, and $\phi_B=0$. In the order $(k_0,k_1,k_2)$, the marginal weights at $\phi_A=0$ are $(0.56757,0.21621,0.21621)$. The predicted snapshot mean is $+0.07959t$ and the signed sum between the two complete blocks is zero. At $\phi_A=1\,\mathrm{rad}$ the weights are $(0.54971,0.25742,0.19287)$ with minimum gap $0.0646$ to four decimal places. The mean is $+0.08041t$, equal to the current obtained by direct block projection. Site and momentum-sector calculations of $J^{(T)}_{k_0\leftarrow k_1}$ agree within $2\times10^{-12}t$ at both fluxes. With blocks labeled by decreasing weight, the $k_1\to k_0$ edge is $J_{1\leftarrow2}$ at $\phi_A=+1\,\mathrm{rad}$ and $J_{1\leftarrow3}$ at $-1\,\mathrm{rad}$, where $k_1$ and $k_2$ exchange ranks.

In the rotated-triangle interaction of Sec.~\ref{SM-sec:geometry}, $\alpha=-13.898^\circ$, $\xi/R=1.09563$ and $U/t=8.39987$ give the three target $V_r$. Here $R$ is the geometric radius. With the same hoppings and interactions, a closed-system protocol targets the ground state at $\phi_A=2$, where the smallest gap between momentum probabilities is 0.08225. The smooth interaction ramp from the free ground state takes $5\hbar/t$ and gives fidelity 0.99994. For exponential survival with a single effective pair lifetime, keeping loss during this ramp below 1\% requires a lifetime above $497.5\hbar/t$. Loading, imaging and holds require additional time.

Consider again the Gibbs state at $T=t$ and $\phi_A=1\,\mathrm{rad}$. With ideal readout, 8,885 independent position samples give a two-sided 95\% Hoeffding half-width below half the predicted signal. The accompanying synthetic example includes calibration and uses 50,000 accepted joint position measurements and 40,000 accepted momentum measurements. For each of the three edges in each of the three momentum sectors, we use four joint rotation settings ($XX$, $YY$, $XY$ and $YX$). Each of the 36 settings uses an independent sample of 140,000 accepted shots, with no postselection on momentum sector. Measuring only the selected edge would use twelve rotation settings. The assignments and interactions are independently calibrated using $9\times30{,}000$ labeled detector trials and $3\times10^6$ binary phase-reference trials. Under the stated stable readout and calibrated rotation axes, the simultaneous intervals for the snapshot and independently reconstructed $k_0\leftarrow k_1$ edge are $[0.05163,0.10827]t$ and $[0.00602,0.13940]t$. The simultaneous lower bound on the smallest gap between momentum probabilities is 0.04023. The detector example gives upper bounds 0.001131 on loss and 0.001226 on misassignment, and the three interaction references bound each $V_r$ to $0.003718t$. The joint failure allocation assigns 0.004 to the detector, 0.006 to interaction calibration, 0.01 each to the snapshot estimate and the momentum probabilities, and 0.02 to all three correlator estimates. Both estimates resolve the positive sign. Identifying the common edge additionally requires stationarity, translation symmetry and resolved marginal gaps.

As a check on the spectral identification, consider the $\phi_A=1$~rad Gibbs preparation above with the 1\% bond variation specified in the numerical supplement. In the momentum basis the Frobenius norm of the off-diagonal part of $\rho_A$ is $1.44\times10^{-3}$. The largest complete-block current magnitude changes from $0.080414t$ for uniform bonds to $0.080397t$ for these bonds. Its small change in this preparation coexists with a rotation of the marginal eigenspaces, which the three momentum counts alone cannot determine.

For a translation-invariant marginal and $g=\langle1|\rho_A|0\rangle$ in the site basis, $p_k=1/3+2\Rel(e^{-ik}g)$. Thus $p_{k_1}-p_{k_2}=2\sqrt3\,\Img g$; the remaining differences also use $\Rel g$. Calibrated bond rotations provide an alternative way to measure the momentum probabilities, with the rotation phases referred to the chosen gauge. At nominal zero flux a symmetry certificate is required for the exact doublet; finite data can place an upper bound on a splitting. Shared shot-to-shot variation in parallel triangles requires independent image frames as the sampling units for a distribution-free guarantee. With 5,000 independent frames of ten cells and a shared outcome in 20\% of frames, the frame-level snapshot interval widens to $[0.00162,0.14611]t$. In the independent-trial design, an additional total-variation error of approximately 0.000392 per correlator setting reduces the lower confidence bound on the selected edge current to zero. Changing the twist by $\pm0.1^\circ$ and the range by $\pm0.5\%$ changes a $V_r$ by up to $0.02418t$ over the four corners, so independent interaction calibration after alignment is material. Nonuniform bonds can also change the marginal eigenvectors. The accompanying count record gives all settings and perturbation tests.

\textit{A finite-range atomic interaction scale.} In a square lattice of spacing $a=0.752\,\mu{\rm m}$, Rydberg-dressed lithium-6 gave attractive interaction magnitudes $|V(a)|/h=4.2(2)$ and $|V(\sqrt2a)|/h=1.37(6)$ kHz, and tunneling up to $|t|/h=1.7$ kHz~\cite{Guardado2021}. To translate those two in-plane central values into a trial geometry, interpolate with $V(d)/h=-5.958\,{\rm kHz}/[1+(d/0.8695\,\mu{\rm m})^6]$. Take two separately addressable triangles of side $a$, circumradius $R=a/\sqrt3$, separation $z=0.8a$ and twist $\alpha=20^\circ$. Then $d_r^2=z^2+2R^2[1-\cos(\alpha+2\pi r/3)]$ gives $V_r/h=(-5.265,-1.696,-2.702)$ kHz for $r=0,1,2$. This extrapolation assumes the same radial interaction between layers. Direction-dependent dressing and interlayer confinement require calibration at the three actual separations. These values describe a different interaction from the Gaussian scan and from the Gibbs comparison in Sec.~\ref{sec:snapshot-readout}.

At $t_A=-t_B=t$, $t/h=1.7$ kHz and zero flux, the resulting interaction is $\mathbf V/t=(-3.09685,-0.99773,-1.58962)$. The member of the ground-state doublet with positive $j_{\rm avg}$ has marginal weights $(0.94425,0.04279,0.01296)$ in decreasing order and negativity $0.33517$. The scores $\mathbf w/t=(-0.11391,-0.29007,0.40398)$ and relative-displacement probabilities $(P_0,P_1,P_2)=(0.55208,0.19525,0.25267)$ give $J^{(T)}_\circ=-0.017452t$ in the orientation of Eq.~\eqref{eq:snapshot}. All three marginal weights are distinct, so this gives a quantum undercurrent from $k_0$ to $k_1$. For calibrated scores and ideal detection, 11,669 independent relative-displacement outcomes from accepted atom pairs suffice for a two-sided 95\% Hoeffding half-width below $|J^{(T)}_\circ|/2$. This count excludes marginal spectroscopy, calibration and losses.

At the stated hopping, $5\hbar/t=0.47$ ms. Combining $|V(a)|/h=4.2$ kHz with the separately measured scale $|V(a)|\tau_{\rm loss}/\hbar\sim20$~\cite{Guardado2021} gives $\tau_{\rm loss}\sim8.10\hbar/t$. If this scale applies to exponential pair survival, a sequence of duration $5\hbar/t$ retains about $e^{-5/8.10}=0.54$ of the pairs. A 1\% loss budget requires $\tau_{\rm pair}>5\hbar/[t(-\ln0.99)]\simeq497.5\hbar/t$, about 61 times the proxy lifetime. Measure the joint survival and coherence in the proposed geometry. For heralded runs, the snapshot describes the accepted ensemble unless a selection-bias bound relates it to the prepared one. The ramp tests in Sec.~\ref{SM-sec:prep} use a different Hamiltonian.

\subsection{The 13-setting protocol for \texorpdfstring{$W$}{W}}\label{SM-sec:protW}

To estimate the bound in Eq.~\eqref{SM-eq:W}, we measure the coherences of each pair of equal-site configurations and the probability that the site labels differ.

\textit{Settings.} For each species and each pair of sites $(a,b)$, $a<b$, a tunneling pulse acts on bond $(a,b)$ only. Its generator is $G(\varphi)=e^{-i\varphi}\ket a\bra b+{\rm h.c.}$ and its area is $\pi/4$. With $\sigma_+=\ket b\bra a$, $\sigma_-=\sigma_+^\dagger$, $X_{ab}=\sigma_++\sigma_-$ and $Y_{ab}=-i(\sigma_+-\sigma_-)$, the pulse maps $Z_{ab}=\ket a\bra a-\ket b\bra b$ onto $X_{ab}$ for $\varphi=3\pi/2$ and onto $Y_{ab}=-i(\sigma_+-\sigma_-)$ for $\varphi=\pi$. Site-resolved imaging then records $o=+1$ (atom on $a$), $-1$ (on $b$) or $0$ (on the third site, or lost). For each joint rotation setting, estimate the correlator by averaging $o_Ao_B$ over all shots, including those with zero scores. The settings $(X,X)$, $(Y,Y)$, $(X,Y)$ and $(Y,X)$ give $c_{ab}=\tfrac14[\langle X_AX_B\rangle-\langle Y_AY_B\rangle+i\langle X_AY_B\rangle+i\langle Y_AX_B\rangle]$. One further setting uses no pulses. Here $\hat q_{\rm leak}$ is one minus the fraction of all shots in which both atoms are detected with the same site label. In the loss model of Sec.~\ref{SM-sec:Werrors}, any shot with one or both atoms missing counts toward $\hat q_{\rm leak}$. The triangle thus needs $m=13$ settings. In the ideal model the protocol reproduces $W$ to $5\times10^{-16}$.

\textit{Certificate.} With $M$ independent shots per setting and joint confidence $1-\alpha$,
\begin{equation}
W_{\rm lower}=\sum_{a<b}\max\big(0,|\hat c_{ab}|-\delta\big)-\tfrac12\min\big(1,\hat q_{\rm leak}+\delta_{\rm leak}\big),\qquad
\delta=\sqrt{\frac{2\ln(2m/\alpha)}{M}},\quad \delta_{\rm leak}=\sqrt{\frac{\ln(2m/\alpha)}{2M}},
\label{SM-eq:Wlower}
\end{equation}
satisfies $W_{\rm lower}\le W\le\Neg$ with probability at least $1-\alpha$ for ideal calibrated operators. A union bound on the four bounded correlators for each pair gives simultaneous errors at most $\delta$, implying $|\hat c_{ab}-c_{ab}|\le\delta/\sqrt2$. Equation~\eqref{SM-eq:Wlower} uses the looser $\delta$.

In Table~\ref{SM-tab:Wshots}, $\alpha=0.05$ sets the nominal joint confidence level at 95\%. Power is the probability of obtaining a positive lower endpoint for the specified state. For nominal power $1/2$, the planning threshold is the shot count at which the lower endpoint evaluated at the model means reaches zero. To target 90\% power, both the Hoeffding and Gaussian plans also account for fluctuations in $\hat W$ using a normal approximation based on single-shot variances. The Gaussian columns use Bonferroni intervals with known variances.

\begin{table}[ht]
\caption{Shots per setting, with totals over 13 settings in parentheses. For ideal readout, the counts target powers of $1/2$ and $0.9$ for obtaining $W_{\rm lower}>0$ at 95\% joint confidence. The last column gives the standard deviation of $\hat W$ times $\sqrt M$.}
\label{SM-tab:Wshots}
\begin{ruledtabular}
\begin{tabular}{lcccccc}
State & $W$ & Hoeffding, $1/2$ & Hoeffding, $0.9$ & Gaussian, $1/2$ & Gaussian, $0.9$ & ${\rm sd}(\hat W)\sqrt M$ \\ \hline
On-site attraction, $U=8t$ & 0.8774 & 172 (2236) & 188 (2444) & 27 (351) & 34 (442) & 0.413 \\
Mirror asymmetric, $\lambda=0.5t$ & 0.8764 & 173 (2249) & 189 (2457) & 27 (351) & 34 (442) & 0.413 \\
equal chiral mixture & 0.4176 & 758 (9854) & 840 (10920) & 151 (1963) & 188 (2444) & 0.473 \\
Gibbs, $T=0.5t$ & 0.2671 & 1852 (24076) & 2060 (26780) & 381 (4953) & 479 (6227) & 0.492 \\
\end{tabular}
\end{ruledtabular}
\end{table}

\textit{Hardware-robust variant.} If calibration bounds the error of each measured observable, $\|\tilde M_s-M_s\|\le\epsilon_s$, the bias of each correlator is at most $\epsilon_s$ and the bias of $|c_{ab}|$ at most $b_{ab}=(\epsilon_{XX}+\epsilon_{YY}+\epsilon_{XY}+\epsilon_{YX})/4$. Let $b_{\rm leak}$ bound the bias of $\hat q_{\rm leak}$ under the calibrated leakage measurement. Replacing $\delta$ by $\delta+b_{ab}$ for each pair and $\delta_{\rm leak}$ by $\delta_{\rm leak}+b_{\rm leak}$ in Eq.~\eqref{SM-eq:Wlower} then gives a certificate that holds for every error within the calibrated bounds. The calibration and statistical failure probabilities must be added. This variant requires the experiment's own calibration data and remains numerically unevaluated here.

\subsection{Readout of the symmetry-resolved current}\label{SM-sec:protJ}

For one particle per species on a translation-invariant ring, let $Q_k$ be the projector onto momentum $k$ of species $A$ and $\hat Q_k=Q_k\otimes\mathbf{1}$. For a translation-invariant state, $\rho_A$ is diagonal in momentum and every nonzero refined projector of Eq.~\eqref{app:eq:Jsym} is a $Q_k$. Hence
\begin{equation}
J^{(T)}_{k\leftarrow k'}[\rho]=2\Img\Tr\big(\rho\,\hat Q_kH\hat Q_{k'}\big)=\sum_K2\Img\big[(H_K)_{kk'}\,\rho^{(K)}_{k'k}\big],\qquad
\rho^{(K)}_{k'k}=\bra{k',K-k'}\rho\ket{k,K-k},
\label{SM-eq:Jest}
\end{equation}
which is linear in $\rho$. The blocks are unnormalized: $\Tr\rho^{(K)}$ is the sector probability and $\sum_K\Tr\rho^{(K)}=1$. Only coherences that conserve the total momentum enter, because $H$ conserves it.

The symmetry transformation laws are proved in Appendix~\ref{app:mixed}; the thermal expansion is derived in Appendix~\ref{app:thermal}. 

\textit{Protocol.} For sector $K$, let $U_{\rm pre}(K)$ be the ideal species-resolved Fourier transform and relabeling that maps the $A$ mode $k_m$ and the $B$ mode $K-k_m$ onto the common site label $m=0,1,2$. The 12 correlator settings of Sec.~\ref{SM-sec:protW} (four per edge) reconstruct the complex coherences $\rho^{(K)}_{k'k}$ for $k'\ne k$. The thirteenth setting, with no pair rotations after $U_{\rm pre}(K)$, gives the joint probabilities $p^{(K)}_k=\rho^{(K)}_{kk}$. These sum to the probability of sector $K$, which can be less than one. Only the unnormalized coherences enter Eq.~\eqref{SM-eq:Jest}. The estimator is the mean over the three edges,
\begin{equation}
\hat J_{\rm circ}=\tfrac13\big[\hat J^{(T)}_{0\leftarrow1}+\hat J^{(T)}_{1\leftarrow2}+\hat J^{(T)}_{2\leftarrow0}\big],
\label{SM-eq:Jcirc}
\end{equation}
with $\hat J^{(T)}$ from Eq.~\eqref{SM-eq:Jest} and the calibrated sector matrices. Measuring the full cycle takes 12 correlator settings for one occupied sector and 36 for a thermal state spanning all three sectors. \phantomsection\label{SM-par:single-edge}The single-edge check in main-text Sec.~\ref{par:single-edge-test} requires four settings per occupied sector. Checking the $k_1\to k_0$ edge alone in a Gibbs state occupying all three sectors thus takes 12 settings in total.

The estimator is linear in the correlator means, $\hat J_{\rm circ}=\sum_sw_s\langle o_Ao_B\rangle_s$, where $s$ labels sector, local pair and joint $X/Y$ setting. Its coefficient $w_s$ is obtained by setting correlator $s$ to one and all other correlators to zero in the coherence reconstruction of Sec.~\ref{SM-sec:protW}, then inserting that vector in Eqs.~\eqref{SM-eq:Jest} and \eqref{SM-eq:Jcirc}. These weights differ from the relative-position scores $w_r$ in Sec.~\ref{SM-sec:snapshot}. With $M$ shots per correlator setting, all taken on independent copies, Hoeffding's inequality gives the half-width $\delta_J=[2\sum_sw_s^2\ln(2/\alpha_J)/M]^{1/2}$ for a single circulation test with failure probability at most $\alpha_J$. Table~\ref{SM-tab:Jshots} lists the budgets for excluding $J^{(T)}=0$. A proposal for lattice Fourier transforms is given in Ref.~\cite{Roth2026}.

Identifying a single momentum edge of $J^{(T)}$ directly with a complete-block current requires both modes to span complete eigenspaces of the marginal.
For the gap test below, $\alpha_{\rm gap}$ bounds the familywise false-distinction probability and $\beta_{\rm gap}$ is the target upper bound on the missed-detection probability at the specified gap. For the three ideal momentum probabilities $p_{k_i}$, $i=0,1,2$, measured in $M$
independent shots, write $\hat p_{k_i}=n_i/M$, where
$(n_0,n_1,n_2)\sim\operatorname{Multinomial}(M;\mathbf p)$ with $\mathbf p=(p_{k_0},p_{k_1},p_{k_2})$. Define
\begin{equation}
\epsilon_\eta(M)=\sqrt{\frac{\ln(6/\eta)}{2M}},\qquad
E_M=\left\{\min_{i<j}|\hat p_{k_i}-\hat p_{k_j}|>2\epsilon_{\alpha_{\rm gap}}(M)\right\}.
\label{SM-eq:gaptest}
\end{equation}
The event $E_M$ occurs when the confidence intervals for all three momentum probabilities are separated. Under the stated translation and state assumptions, the test then declares all three marginal weights distinct. For
$\Delta p=\min_{i<j}|p_{k_i}-p_{k_j}|>0$, a sufficient number of momentum measurements for
$\Pr_{\mathbf{p}}(E_M)\ge1-\beta_{\rm gap}$ is
\begin{equation}
\begin{aligned}
M&>\frac{2\big[\sqrt{\ln(6/\alpha_{\rm gap})}+
\sqrt{\ln(6/\beta_{\rm gap})}\big]^2}{(\Delta p)^2},\\
M_{\rm suff}&=\left\lfloor
\frac{2\big[\sqrt{\ln(6/\alpha_{\rm gap})}+
\sqrt{\ln(6/\beta_{\rm gap})}\big]^2}{(\Delta p)^2}
\right\rfloor+1.
\end{aligned}
\label{SM-eq:gappower}
\end{equation}
A union bound over the three Bernoulli marginal estimates gives
$\Pr_{\mathbf{p}}(\max_i|\hat p_{k_i}-p_{k_i}|\le\epsilon_\eta)\ge1-\eta$, so at
$\eta=\alpha_{\rm gap}$ the simultaneous intervals control any false pairwise
distinction at familywise level $\alpha_{\rm gap}$.
With probability at least $1-\beta_{\rm gap}$, all three estimates lie within $\epsilon_{\beta_{\rm gap}}$ of their true values.
On this event, every empirical pair gap is at least $\Delta p-2\epsilon_{\beta_{\rm gap}}$.
If $\Delta p>2(\epsilon_{\alpha_{\rm gap}}+\epsilon_{\beta_{\rm gap}})$, this lower bound exceeds the threshold in Eq.~\eqref{SM-eq:gaptest}, so $E_M$ occurs.
Solving the strict inequality for $M$ gives Eq.~\eqref{SM-eq:gappower}.

For the resolution test in main-text Sec.~\ref{par:gap-resolution}, setting $\alpha_{\rm gap}=\beta_{\rm gap}=0.05$ gives the sufficient count
$\lfloor8\ln(120)/(\Delta p)^2\rfloor+1$.
We use the unrounded model gap to obtain this sufficient count. For example, in the Gibbs family of Sec.~\ref{SM-sec:thermal-readout} at $\phi_A=0.02\,\mathrm{rad}$, the smallest gap is $\Delta p\simeq0.00126$. About $2.4\times10^7$ independent ideal momentum outcomes suffice to separate all three weights with both error probabilities bounded by 5\%. The position sample for Eq.~\eqref{eq:snapshot} is collected separately.
The nominal width counts
$M_{\rm nom}=\lceil2\ln(120)/(\Delta p)^2\rceil$
set $2\epsilon_{\alpha_{\rm gap}}\le\Delta p$.
Power also depends on the sampling fluctuations.
The guarantee assumes ideal, known measurement operators and independent
shots; systematic readout errors require a separate calibration bound.

For a specified model distribution, the ideal detection probability is
\begin{equation}
\Pr_{\mathbf{p}}(E_M)=
\sum_{\substack{n_0+n_1+n_2=M\\n_i\ge0}}
\frac{M!}{n_0!n_1!n_2!}\prod_{i=0}^{2}p_{k_i}^{n_i}\,
\mathbf{1}\!\left\{\min_{i<j}|n_i-n_j|>
2M\epsilon_{\alpha_{\rm gap}}(M)\right\}.
\label{SM-eq:gappowerexact}
\end{equation}
This exact multinomial expression is evaluated numerically; its numerical
accuracy is separate from the finite-repeat uncertainty of the empirical
success fractions and their marginal $95\%$ binomial intervals.
The gap test and the circulation test have separate error levels;
their individual guarantees do not imply a joint $95\%$ success guarantee.

Table~\ref{SM-tab:twolayer} gives shot counts for pure chiral ground states of definite total momentum. The first row uses the $j_{\rm avg}>0$ state for the mirror-asymmetric interaction in main-text Table~\ref{tab:interaction_controls}. The twist rows use two triangles of radius $R$, a relative angle $\alpha$ and interaction range $\xi>0$, with $V(r)=-U\exp[-(2-2\cos(2\pi r/3+\alpha))R^2/\xi^2]$, $U>0$, $t_B=-t_A=-t$ and zero added flux. For both rows, $\xi=1.3R$. The caption of Table~\ref{SM-tab:twolayer} gives the two angles. Sections~\ref{SM-sec:geometry} and \ref{SM-sec:twistscan} describe the geometry and the parameter scan, respectively.

Table~\ref{SM-tab:twolayer} separates the nominal width counts from the sufficient power counts. In row order, numerical evaluation of Eq.~\eqref{SM-eq:gappowerexact} gives nominal-budget powers $0.51257$, $0.49475$ and $0.49218$; each sufficient-budget power exceeds $0.999999$. Thus the width plans give roughly one-half detection probability here, whereas the sufficient bound is conservative.

For each state in Table~\ref{SM-tab:twolayer} and each of its two gap budgets, we simulated 400 repetitions per seed using 20 independent seeds. The observed detection fractions ranged from 0.49 to 0.52 at the nominal budgets. At each sufficient budget, all 8000 repetitions satisfied $E_M$.

As null controls use the uniform distribution and the equal pair $\mathbf p=(0.4003981,0.4003981,0.1992037)$ of the $K=2\pi/3$ state at $t_A=t_B=t$, $\mathbf V/t=(-8,0.5,-0.5)$ and zero flux. Across the six budgets each equal-pair condition gave at most 6 false distinctions in 8000 trials, and each uniform condition gave zero.

\begin{table}[ht]
\caption{Shot counts for measuring circulation and resolving the marginal weights for the three specified states. The circulation column retains the existing Hoeffding planning convention (95\% confidence, nominal power $0.9$; Table~\ref{SM-tab:Jshots} and Sec.~\ref{SM-sec:twistscan}). We use a separate momentum measurement setting for the weight gaps. $M_{\rm nom}$ fixes interval width, while $M_{\rm suff}$ obeys Eq.~\eqref{SM-eq:gappower} for $\alpha_{\rm gap}=\beta_{\rm gap}=0.05$. The twist angles are $0.65(\pi/3)$ at $U=8t$ and $0.75(\pi/3)$ at $U=16t$. Budgets use unrounded model gaps. Each sufficient count guarantees at least 95\% ideal gap-detection power; it is not a minimum-shot claim or a joint guarantee with the circulation test.}
\label{SM-tab:twolayer}
\begin{ruledtabular}
\begin{tabular}{lccccc}
State & $|J^{(T)}|/t$ & \shortstack{shots for\\$J^{(T)}\neq0$} & $\Delta p$ & $M_{\rm nom}$ & $M_{\rm suff}$ \\ \hline
Mirror asymmetric, $\lambda=0.5t$, $U=8t$ & 0.155 & 8496 & 0.11546 & 719 & 2873 \\
twist, $\xi=1.3R$, $U=8t$ & 0.205 & 1596 & 0.09644 & 1030 & 4118 \\
twist, $\xi=1.3R$, $U=16t$ & 0.698 & 444 & 0.12577 & 606 & 2422 \\
\end{tabular}
\end{ruledtabular}
\end{table}

\begin{table}[ht]
\caption{Shots per setting, with totals in parentheses. For ideal readout, the counts target powers of $1/2$ and $0.9$ for excluding $J^{(T)}=0$ with a two-sided 95\% confidence interval. The weights $w_s$ follow from Eqs.~\eqref{SM-eq:Jest} and \eqref{SM-eq:Jcirc}.}
\label{SM-tab:Jshots}
\begin{ruledtabular}
\begin{tabular}{lccccccc}
State (mirror-asymmetric interaction) & $J^{(T)}/t$ & settings & $\sum_sw_s^2$ & ${\rm sd}(\hat J)\sqrt M/t$ & Hoeffding, $1/2$ & Hoeffding, $0.9$ & Gaussian, $0.9$ \\ \hline
chiral state & $-0.1547$ & 12 & 1.199 & 0.891 & 370 (4440) & 708 (8496) & 349 (4188) \\
Gibbs, $T=0.5t$ & $-0.1587$ & 36 & 3.597 & 1.264 & 1054 (37944) & 1821 (65556) & 666 (23976) \\
\end{tabular}
\end{ruledtabular}
\end{table}

\subsection{Twenty-seed statistical validation}\label{SM-sec:statistics}

The readout simulations used 20 independent seeds and 1,787,040 trials across 309 conditions. Each trial yielded one estimate of the witness or the current. At the nominal 90\%-power Hoeffding budgets of Tables~\ref{SM-tab:Wshots} and~\ref{SM-tab:Jshots}, the observed detection fractions for $W$ were 0.917 (mixture) and 0.903 (Gibbs). The corresponding fractions for $J^{(T)}$ were 0.898 (chiral state) and 0.900 (Gibbs). In the zero-flux Gibbs state of Table~\ref{SM-tab:Jshots}, the momentum circulation is nonzero even though the complete-block current vanishes (Table~\ref{SM-tab:zero_current_mixtures}). For the Gibbs state with contact interaction, we observed no false detections in 8000 control trials. The lowest empirical coverage among the 39 finite-shot current-error conditions was $7633/8000$ for the combined-error chiral example. These are simulated performance measures of the specified estimators and noise models. The numerical archive supplies the tabulated results and marginal binomial intervals; Eq.~\eqref{SM-eq:gaptest} describes the separate momentum test.

\section{Systematic errors, preparation, and parameter scans}\label{SM-sec:systematics}
The simulations below vary the operations used to measure the triangle currents (main-text Sec.~\ref{sec:snapshot-readout}) and the position-pair coherences (Sec.~\ref{SM-sec:protW}).

\subsection{Errors in the pair-coherence readout}\label{SM-sec:Werrors}

For a two-site pulse with local generators $G_X(\varphi_X)$ of Sec.~\ref{SM-sec:protW}, use
\[
 U_{\rm err}=\exp\{-i(\pi/4)[(1+\eta_A)G_A(\varphi_A+\delta\varphi_A)
 +(1+\eta_B)G_B(\varphi_B+\delta\varphi_B)-\kappa P_{\rm pair}]\}.
\]
Here $\eta_X$ and $\delta\varphi_X$ are area and phase errors, $P_{\rm pair}=\sum_a|aa\rangle\langle aa|$ and $\kappa$ is the residual interaction in units of the readout tunneling. Each species is lost independently with probability $\ell$; a lost atom scores zero on a correlator and contributes to the different-site count in the leakage setting. A retained site is reported correctly with probability $1-r$ and as either other site with probability $r/2$.

Phase offsets fixed across the pair-rotation settings preserve $|c_{ab}|$. Drift between settings can mix $\langle ab|\rho|ba\rangle$ into the reconstructed coherence and increase $W$. We drew independent zero-mean Gaussian phase offsets (0.1 rad rms) for $A$ and $B$ once per setting. Using exact outcome probabilities, we reconstructed $W$ for 8000 drift realizations per separable input. Both inputs have $W=0$. The largest upward shifts were 0.0584 (free product state) and 0.0354 ($|+\rangle_A|+\rangle_B$, $|+\rangle=(|0\rangle+|1\rangle)/\sqrt2$). Section~\ref{SM-sec:protW} gives a certificate under bounded observable errors.

\subsection{Errors in the current readout and site disorder}\label{SM-sec:Jerrors}

In the Fourier output-phase model the calibrated transformation $U_{\rm pre}(K)$ is followed by independent diagonal phases $e^{i\zeta_{X,m}}$ with $\zeta_{X,m}\sim\mathcal N(0,s^2)$ in the relabeled site basis. For the unitary-error model, draw a $3\times3$ matrix $Z_X$ with independent standard-normal real and imaginary entries. Set $G_X=(Z_X+Z_X^\dagger)/(2\|(Z_X+Z_X^\dagger)/2\|_\infty)$ and apply $e^{-isG_X}$. Draws are independent across species, sectors and realizations, and fixed across the correlator settings of each sector. Pair rotations follow the Fourier stage; site confusion and loss act at detection. A phase offset fixed across the pair-rotation settings preserves $|c_{ab}|$ but can rotate the reconstructed coherences relative to $H_K$ in Eq.~\eqref{SM-eq:Jest}, producing a false current even in the contact control. A 0.02-rad offset on all pair rotations of $A$, with no offset on $B$, shifts the chiral-state estimate by about $0.010t$. With $r=0.01$ and $\ell=0.02$, uniform misassignment and loss reduce the estimated current by about 7\%. They scale all three edges equally, while Fourier errors generally produce unequal edges. Thus edge imbalance and a contact zero reference test different parts of the calibration.

\textit{Site disorder.} Independent site energies drawn from $\mathcal N(0,\sigma^2)$ on both species break translation symmetry. Applying Eq.~\eqref{eq:Fourier-current} with $H_{\rm cal}=H_{\rm clean}$ to the prepared disordered state gives a fixed-mode readout with the clean coupling. The actual complete blocks and their currents are calculated from the disordered state and Hamiltonian. At zero flux the split ground states are real and all their complete-block currents vanish. For the mirror-asymmetric interaction at $\sigma=0.1t$, the fixed-mode three-edge average with the clean calibration has mean $-0.15544t$ and standard deviation $0.00157t$ over 4000 draws. At $\phi_B=0.3$ the ground-state complete-block current has mean magnitude $0.1430t,0.1061t,0.0409t$ at $\sigma/t=0.01,0.03,0.1$, respectively.

\subsection{Preparation}\label{SM-sec:prep}

\textit{Adiabatic ramp.} We ramp the interaction to $(V_0,V_1,V_2)=(-8,0.5,-0.5)t$ with $t_A=-t_B=t$ and $\phi_A=0$. We hold $\phi_B$ fixed at $0$ or $0.3$ throughout each ramp. Translation symmetry conserves $K$. At both fluxes we start from the $V(r)=0$ ground state of the $K=-2\pi/3$ sector, the product state with $k_A=0$ and $k_B=K$. At $\phi_B=0.3$ this product state can be prepared as the ground state of the full noninteracting Hamiltonian, and the final clean ground state lies in the same sector.

We ramp all $V(r)$ as $s(\tau)V(r)$ with $s:0\to1$. At zero flux the in-sector gap is smallest at $s=0$, where it equals $3t$, and grows to $7.3t$. For each flux we use a linear ramp and a smooth ramp $s=\sin^2(\pi\tau/2\tau_{\rm r})$, each with durations $\tau_{\rm r}t/\hbar=2,5,10,20,40$. For all 20 clean conditions we compare midpoint-exponential evolution with 400, 800 and 1600 equal steps. The fidelity is the squared overlap with the final ground state in the selected sector. At zero flux and 1600 steps, the linear and smooth ramps give fidelities of $0.99536$ and $0.99938$ at $5\hbar/t$. The smooth ramp gives $0.99998$ at $10\hbar/t$.

For the 20 clean conditions the clean-target fidelity differs by less than $5\times10^{-6}$ between the finest midpoint grid and an independent adaptive DOP853 integration. The expanded numerical archive gives the step-refinement, disorder and reference comparisons.

\leavevmode\phantomsection\label{SM-par:branch-selection}\textit{Branch selection.} For a mirror-symmetric interaction a flux preserves the product antiunitary of Corollary~\ref{app:cor:ring}. Adding flux breaks site-basis conjugation and can split the two chiral branches. Main-text Table~\ref{tab:interaction_controls} specifies the choice of branch at zero added flux. The example below also breaks the interaction mirror, allowing a branch to carry a nonzero complete-block current.

At $t_A=-t_B=t$, $\mathbf V/t=(-8,0.5,-0.5)$ and $\phi_A=0$, the zero-flux branches and their equal mixture share $J^{(T)}_\circ$. The witness decreases from $0.876$ on one branch to $0.418$ on the mixture. At $\phi_B=0.3,1$ the doublet splittings are $0.118t,0.382t$. At $T=0.05t$, $W=0.750,0.837$ and $J^{(T)}_\circ/t=-0.152,-0.145$, respectively. At $T=0.1t$ the two witnesses are $0.573,0.809$.

\textit{Disorder during the ramp.} For $\phi_B=0$ and $0.3$, we start from the clean product state with $k_A=0$ and $k_B=-2\pi/3$. The static site energies of Sec.~\ref{SM-sec:Jerrors} are present throughout the smooth $20\hbar/t$ ramp. A single PCG64 stream (seed 1107) draws both species' energies in flux, disorder-strength and realization order, including the zero-disorder draws. At each flux we use one clean control and 200 realizations at each $\sigma/t=0.01,0.03,0.1$. We evolve the same 1202 realizations in the full nine-dimensional space using 200, 400 and 800 midpoint-exponential steps.

At 800 steps, the mean final weights in the target sector $K=-2\pi/3$ are $0.9837,0.8579,0.3560$ without flux and $0.9964,0.9663,0.8230$ at $\phi_B=0.3$, in order of increasing nonzero $\sigma$. Mean $W$ exceeds 0.70 in each group.

For each realization we average the three signed fixed-mode readouts evaluated with the clean Hamiltonian (Sec.~\ref{SM-sec:Jerrors}). In each group the disorder average stays within about 1\% of the clean endpoint value at the same flux. This agreement alone does not establish a quantum undercurrent. The final state need not be stationary, and its marginal spectral projectors need not coincide with the Fourier projectors.

\subsection{Geometric mirror breaking}\label{SM-sec:geometry}

\textit{Geometric realization.} Rotate two triangles of radius $R$ by a relative angle $\alpha$. For $V(r)=-8t\exp[-(2-2\cos(2\pi r/3+\alpha))R^2/\xi^2]$ and $0<R/\xi<\infty$, a mirror exchanges distinct $r,s$ with equal $V$. Equating their cosines requires $\sin[\alpha+\pi(r+s)/3]=0$, so a mirror exists exactly for $\alpha\in(\pi/3)\mathbb Z$. At $\xi=0.6R$, $t_B=-t_A$ and zero flux, the chiral ground doublet persists at all 41 sampled angles in $[0,\pi/3]$. The current vanishes at the endpoints and reaches $3.3\times10^{-3}t$ near $0.63(\pi/3)$. Across this interval $j_{\rm avg}/t$ increases from 0.132 to 0.288 and $\Neg$ decreases from 0.877 to 0.081. For $\xi\gtrsim R$ some scan points attain $|J|$ of $0.2$--$0.8t$ with $\Neg>0.5$ (Sec.~\ref{SM-sec:twistscan}).

\subsection{Mirror breaking by a twist: parameter scan}\label{SM-sec:twistscan}

We replace the fixed interaction strength $8t$ in Sec.~\ref{SM-sec:geometry} by $U$. At zero flux with $t_A=t>0$ and $t_B<0$, we scan nine ranges $\xi/R=0.3,0.4,0.5,0.6,0.8,1.0,1.3,1.6,2.0$ and 19 angles $\alpha=(m/20)(\pi/3)$, $m=1,\ldots,19$. We combine these ranges and angles with $U/t=2,4,8,16$ and $|t_B|/t_A=0.4,0.7,1.0,1.3,1.6$. At each point we select a ground state of definite total momentum $K$. At $|t_B|=t_A$, $\xi=1.3R$ and the angles in Table~\ref{SM-tab:twolayer}, $U=8t$ and $16t$ give $|J|=0.205t$ and $0.698t$, respectively. Section~\ref{SM-sec:thermal-readout} treats the atomic example separately.

\section{Entanglement from position-pair coherences}\label{SM-sec:pair-saturation}

The zero-flux Gibbs state at $T=0.5t$ in main-text Sec.~\ref{par:zero-current-entanglement} is entangled even though its complete-block current vanishes. To test its entanglement on independent copies, local rotations and joint site measurements compare the coherence between $|aa\rangle$ and $|bb\rangle$ with the probability that the site labels differ. Section~\ref{SM-sec:protW} gives the measurement settings and finite-sample confidence bound.

\subsection{A lower bound on negativity}\label{SM-app:wbound}

Fix a pairing of local basis states $|a\rangle_A\leftrightarrow|a\rangle_B$, for example equal site occupations. Define
\begin{equation}
\begin{aligned}
c_{ab}&=\bra{aa}\rho\ket{bb},\\
q_{\rm leak}&=1-\sum_a\bra{aa}\rho\ket{aa},\\
W(\rho)&=\sum_{a<b}|c_{ab}|-\tfrac12q_{\rm leak}.
\end{aligned}
\label{SM-eq:W}
\end{equation}
In a lattice experiment $|c_{ab}|=|\langle c^\dagger_{A,a}c_{A,b}c^\dagger_{B,a}c_{B,b}\rangle|$ is a pair-tunneling coherence and $q_{\rm leak}$ is the probability that the particles have different site labels. $W>0$ certifies entanglement. A nonpositive value is inconclusive. For example, the zero-hopping Gibbs state is diagonal in the site basis and gives $W=-q_{\rm leak}/2$.

\begin{lemma}[Lower bound]\label{SM-app:lem:Wbound}
$W(\rho)\le\Neg(\rho)$ for every state, where $\Neg=(\|\rho^{T_B}\|_1-1)/2$.
\end{lemma}
\begin{proof}
For $a\neq b$, the compression of $\rho^{T_B}$ to ${\rm span}\{|ab\rangle,|ba\rangle\}$ is $\left(\begin{smallmatrix}u&c_{ab}\\c_{ab}^*&v\end{smallmatrix}\right)$ with $u=\bra{ab}\rho\ket{ab}$ and $v=\bra{ba}\rho\ket{ba}$. Its lowest eigenvalue is at most $(u+v)/2-|c_{ab}|$. For each pair $a<b$ whose compression has a negative eigenvalue, choose a corresponding unit eigenvector. These vectors are mutually orthogonal because distinct pairs use disjoint sets of product basis states. Using the projector onto their span in the variational characterization of the negative part of $\rho^{T_B}$ gives $\Neg\ge\sum_{a<b}[|c_{ab}|-(u+v)/2]_+$. Finally $\sum_{a<b}(u+v)\le q_{\rm leak}$.
\end{proof}

Keeping the smaller eigenvalue of each compression gives a stronger certificate. For the $u,v,c_{ab}$ of the proof, write $[x]_+=\max(x,0)$ and sum the negative parts over the orthogonal pairs:
\[
 \widetilde W=\sum_{a<b}\left[\sqrt{(u-v)^2/4+|c_{ab}|^2}-(u+v)/2\right]_+ .
\]
Thus $\max(W,0)\le\widetilde W\le\Neg$. Each term is positive precisely when the corresponding principal minor of the partial transpose is negative, $|c_{ab}|^2>uv$. For the offset-center mirror state of main-text Table~\ref{tab:interaction_controls}, $W=0.22485$, $\widetilde W=0.27459$ and $\Neg=0.58736$. In the mirror-asymmetric control the first two values are 0.87638 and 0.87639. In the unrotated position measurement, count $(a,b)$ and $(b,a)$ separately to estimate $u$ and $v$. For a finite-sample lower bound on $\widetilde W$, use upper confidence limits for $u$ and $v$ and lower confidence limits for $|c_{ab}|$, with simultaneous coverage across all quantities and pairs. Replace any negative lower limit by zero before squaring it. Each summand is nonincreasing in $u$ and $v$ and nondecreasing in $|c_{ab}|$.

\subsection{Stationary mixtures with zero complete-block current}\label{SM-sec:witness}

At zero flux, time reversal gives the mirror-asymmetric Gibbs state two equal single-particle momentum probabilities. The two resulting marginal blocks exchange zero net current, although the modes carry the circulation $J^{(T)}_\circ=-0.1587t$ at $T=0.5t$ (main-text Sec.~\ref{sec:converse}). On fresh copies, four local rotation settings per site pair determine $c_{ab}$ and one unrotated setting gives $q_{\rm leak}$. The predicted bound is $W=0.2671$, close to the calculated negativity $\Neg=0.2689$. A positive lower confidence limit on $W$ after readout calibration would certify entanglement. The equal mixture of the two chiral ground states, reached as $T\to0$, also has a positive bound (Table~\ref{SM-tab:zero_current_mixtures}).

\begin{table}[htbp]
\centering
\caption{Entanglement in two stationary mixtures with zero complete-block current. Both states have $j_{\rm avg}=J=0$. The witness $W$, negativity $\Neg$, and magnitude of the momentum circulation are calculated for the Hamiltonian in the last row of main-text Table~\ref{tab:interaction_controls} ($t_A=-t_B=t$, $(V_0,V_1,V_2)=(-8,0.5,-0.5)t$, zero site energies, and zero added flux).}
\label{SM-tab:zero_current_mixtures}
\begin{ruledtabular}
\begin{tabular}{lrrr}
State & $W$ & $\Neg$ & $\lvert J^{(T)}_\circ\rvert/t$ \\
\hline
Equal chiral ground-state mixture & 0.4176 & 0.4196 & 0.1547 \\
Gibbs state, $T/t=0.5$ & 0.2671 & 0.2689 & 0.1587
\end{tabular}
\end{ruledtabular}
\end{table}

\begin{figure}[htbp]
\centering
\includegraphics[width=0.57\linewidth]{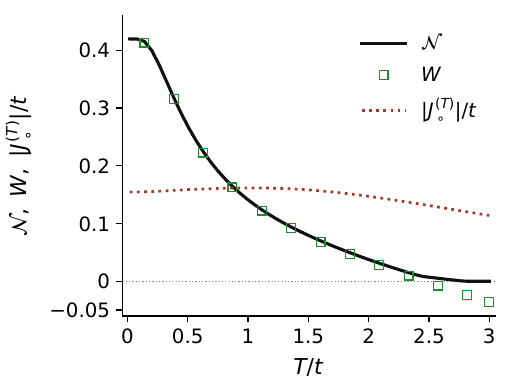}
\caption{Thermal entanglement and momentum circulation at zero complete-block current. We consider Gibbs states on the triangle with one particle per species, $t_A=-t_B=t$, $\mathbf V=(-8,0.5,-0.5)t$, zero site energies, and zero added flux (Table~\ref{SM-tab:zero_current_mixtures}). The complete-block current $J$ vanishes throughout the scan. The black solid line shows the negativity $\Neg$, and the red dotted line shows the magnitude of the momentum circulation $\lvert J^{(T)}_\circ\rvert/t$. Both lines connect 50 sampled temperatures. The open squares show the position-pair witness $W$ at 13 of them. Since $W\le\Neg$, a positive $W$ certifies entanglement. At the first square below zero, $\Neg$ is still positive, so $W\le0$ does not imply separability. Momentum circulation persists even where $\Neg$ is numerically zero.}
\label{SM-fig:thermal-witness}
\end{figure}

Do $W$ and the negativity vanish at the same temperature? The complete-block current vanishes throughout the zero-flux Gibbs scan in Fig.~\ref{SM-fig:thermal-witness}. At the sampled point $T/t\simeq2.513$, $W\simeq-0.0032$ while $\Neg\simeq0.0067$, so the state is still entangled after $W$ crosses zero. The negativity remains positive at $T/t\simeq2.757$ and is numerically zero at the next sample, $T/t\simeq2.818$, where momentum circulation persists. Exact zero negativity establishes a positive partial transpose. Deciding separability for these two qutrits requires an additional criterion.

At $T=12.74t$, beyond the range of Fig.~\ref{SM-fig:thermal-witness}, the joint purity satisfies the separability criterion $\operatorname{Tr}\rho^2\le1/8$ (main-text Appendix~\ref{app:separable}). This separable Gibbs state still carries $J^{(T)}_\circ=-0.01205t$. Both the entangled low-temperature state and this higher-temperature separable state have zero current between their complete marginal blocks.

\subsection{Saturation for a fixed pairing in a pure state}\label{SM-app:saturation}
When does the position readout of Eq.~\eqref{SM-eq:W} give the full negativity of a pure state?

\begin{proposition}[Tightness for pure states]\label{SM-app:prop:tight}
In two $d$-dimensional spaces with fixed paired bases, write a normalized pure state as $\ket\Psi=\sum_{ab}M_{ab}|a\rangle_A|b\rangle_B$. Then
\begin{equation}
\begin{aligned}
W&=\tfrac12\Big[\big(\textstyle\sum_a|M_{aa}|\big)^2-1\Big]\\
&\le\Neg=\tfrac12\big(\|M\|_1^2-1\big),
\end{aligned}
\label{SM-app:eq:WN}
\end{equation}
with equality if and only if $ME$ is positive semidefinite for some diagonal unitary $E$.
\end{proposition}
\begin{proof}
For a pure state, $c_{ab}=M_{aa}M_{bb}^*$ and $q_{\rm leak}=1-\sum_a|M_{aa}|^2$ give the expression for $W$ in Eq.~\eqref{SM-app:eq:WN}. The singular values $s_\mu$ of $M$ are the Schmidt amplitudes, so $\Neg=\sum_{\mu<\nu}s_\mu s_\nu$. Choosing column phases gives $\sum_a|M_{aa}|=\max_E|\Tr(ME)|$ over diagonal unitaries. In the polar decomposition $X=U|X|$, $|\Tr X|\le\Tr|X|$, with equality exactly when $U$ acts by a single phase on the support of $|X|$. Taking $X=ME$ and absorbing that phase into $E$ gives the equality condition, since $\|ME\|_1=\|M\|_1$.
\end{proof}

Since $\rho_A=MM^\dagger$, saturation means that rephasing the sites on $B$ brings $M$ to $\sqrt{\rho_A}$ in the chosen site pairing. For the on-site attraction in main-text Table~\ref{tab:interaction_controls}, the momentum-pair amplitudes of the selected ground state have a common phase and add constructively at equal site labels. This gives $W=\Neg\simeq0.8774$ (Table~\ref{SM-tab:fig1} and Corollary~\ref{SM-app:cor:PF}).

\textit{Fidelity bounds.} The position-pair witness of Eq.~\eqref{SM-eq:W} can be compared with the fidelity bounds of Refs.~\cite{Eisert2007,Guhne2007}. For a fixed pairing in $d$ dimensions, let $E=\operatorname{diag}(e^{i\chi_a})$, $|\Phi_E\rangle=d^{-1/2}\sum_a e^{-i\chi_a}|aa\rangle$, and $F_E=\langle\Phi_E|\rho|\Phi_E\rangle$. With $c_{ab}=\langle aa|\rho|bb\rangle$,
\[
\tfrac12(dF_E-1)
=\sum_{a<b}\operatorname{Re}\!\left[e^{i(\chi_a-\chi_b)}c_{ab}\right]-\tfrac12q_{\rm leak}.
\]
Maximizing over these phases gives $\max_E(dF_E-1)/2\le W$. Equality holds exactly when one choice of phases makes $e^{i(\chi_a-\chi_b)}c_{ab}$ real and nonnegative for every nonzero $c_{ab}$. For a pure state the phases of $c_{ab}=M_{aa}M_{bb}^*$ can always be aligned this way. Proposition~\ref{SM-app:prop:tight} then gives the condition for this optimized fidelity bound to attain the full negativity.

\begin{corollary}[Perron--Frobenius sectors]\label{SM-app:cor:PF}
Consider a normalized pure state $\sum_k c_k|k\rangle_A|K-k\rangle_B$ with one particle of each species on a translation-invariant ring of $N$ sites. If all nonzero $c_k$ have a common phase in the site Fourier convention $\langle a|k\rangle=e^{ika}/\sqrt{N}$, then $W=\Neg$. When the off-diagonal elements of the sector Hamiltonian $H_K$ [main-text Eq.~\eqref{app:eq:HK}] are real and nonpositive, a ground-state eigenvector can be chosen with nonnegative amplitudes, as for an attractive on-site interaction. For real nonnegative off-diagonal elements, an eigenvector at the highest sector energy can be chosen with nonnegative amplitudes, as in the repulsive doublon band.
\end{corollary}
\begin{proof}
In the fixed site pairing $M=C D_K$, where $(D_K)_{bb}=e^{iKb}$ and $C_{ab}=N^{-1}\sum_k c_k e^{ik(a-b)}$. The circulant matrix $C$ has eigenvalues $c_k$. If $c_k=e^{i\theta}|c_k|$, the diagonal unitary $E=e^{-i\theta}D_K^\dagger$ makes $ME=e^{-i\theta}C$ positive semidefinite. Proposition~\ref{SM-app:prop:tight} then gives equality. For nonpositive off-diagonal couplings, replacing each ground-state amplitude by its modulus can only lower its Rayleigh quotient or leave it unchanged. Extremality therefore makes the modulus vector a ground state. For nonnegative couplings the modulus can only raise the quotient or leave it unchanged, which gives the corresponding highest-energy result.
\end{proof}
For a nondegenerate extremal sector energy, the eigenvector is thus nonnegative up to a common phase. In a degenerate extremal eigenspace this argument guarantees the existence of such a choice. Other superpositions in that space may have different relative phases.

\section{Optimized discord of the three stationary preparations}\label{SM-sec:table-i-discord}

The one-sided entropic discord $D_A^{\rm opt}$ is the minimum loss of mutual information with $B$ when we replace $A$ by the classical outcome of a local measurement. Minimizing this loss is equivalent to minimizing the average conditional entropy of $B$. For the three states in main-text Table~\ref{tab:matched-states}, we show that measuring $A$ in its level basis attains this minimum over all positive operator-valued measures (POVMs) on $A$. We compare the conditional state for each outcome with the states conditioned on the three levels. All entropies below use natural logarithms.

Write $p_i\sigma_i={}_A\langle i|\rho|i\rangle_A$, where $p_i$ is the level probability and $\sigma_i$ is the corresponding state of $B$. The preparations in main-text Appendix~\ref{app:matched-states} share these diagonal blocks. In level order $1,2,3$,
\[
 (p_1,p_2,p_3)=(53,50,47)/150,\qquad
 \sigma_1=\frac{\operatorname{diag}(47,47,65)}{159},\quad
 \sigma_2=\frac{\operatorname{diag}(56,47,47)}{150},\quad
 \sigma_3=\frac{\mathbf1_3}{3}.
\]
Let $c_{ij}=\|{}_A\langle i|\rho|j\rangle_A\|_{\mathrm F}$, with $\|\cdot\|_{\mathrm F}$ the Frobenius norm. For the state with coherence between $|12\rangle$ and $|23\rangle$, $(c_{12},c_{13},c_{23})=\epsilon(1,0,0)$, where $\epsilon=1/50$. For each paired dark preparation the triple is $\epsilon(3,2,1)/\sqrt{14}$. Each contributing level pair occupies a distinct pair of off-diagonal entries on $B$.

Consider a rank-one effect $s|u\rangle\langle u|$ on $A$ with $\langle u|u\rangle=1$. Put $t_i=|\langle i|u\rangle|^2$, $p=\sum_i t_i p_i$, and $w_i=t_i p_i/p$. This outcome has probability $sp$. Its conditional state on $B$ has diagonal part $m$ and off-diagonal part $E$ given by
\[
 \tau={}_A\langle u|\rho|u\rangle_A/p=m+E,\qquad
 m=\sum_i w_i\sigma_i,\qquad
 p^2\|E\|_{\mathrm F}^2=2\sum_{i<j}t_i t_j c_{ij}^2 .
\]
The last identity follows by summing the squared magnitudes of the distinct entries. For each outcome, mixing the diagonal states gives an entropy gain of $S(m)-\sum_i w_i S(\sigma_i)$. We show that this gain is at least as large as the entropy reduction $S(m)-S(\tau)$ due to $E$.

All $\sigma_i$ have eigenvalues at most $M=65/159$. Each joint state has minimum eigenvalue $\lambda-\epsilon$, where $\lambda=47/450$. Compression onto $u$ and division by $p\le\max_i p_i$ give $\tau\succeq\mu\mathbf1$ with $\mu=(\lambda-\epsilon)/\max_i p_i=38/159$. The same lower bound holds for its diagonal part $m$. For $F(X)=\Tr(X\ln X)$ and Hermitian $Y$, the second derivative in an eigenbasis of $X$ is
\[
 d^2F_X[Y,Y]=\sum_{k,l}|Y_{kl}|^2\frac{\ln x_k-\ln x_l}{x_k-x_l},
\]
where the quotient takes the value $1/x_k$ for equal eigenvalues. Along each segment from $m$ to $\sigma_i$ the quotient is at least $1/M$. Along the segment from $m$ to $\tau$ it is at most $1/\mu$. In the first comparison the linear terms sum to zero because $\sum_i w_i(\sigma_i-m)=0$. In the second, $\Tr[(\mathbf1+\ln m)E]=0$ because $E$ has zero diagonal. Taylor's formula and the weighted variance identity therefore give
\begin{align*}
 S(m)-\sum_i w_i S(\sigma_i)&\ge\frac{1}{2M}\sum_i w_i\|\sigma_i-m\|_{\mathrm F}^2
 =\frac{1}{2M}\sum_{i<j}w_iw_j\|\sigma_i-\sigma_j\|_{\mathrm F}^2,\\
 S(m)-S(\tau)&\le\frac{\|E\|_{\mathrm F}^2}{2\mu}.
\end{align*}

Substituting $w_i$ and $\|E\|_{\mathrm F}^2$ shows that $S(\tau)\ge\sum_i w_i S(\sigma_i)$ if every pair satisfies
\[
 r_{ij}=\frac{2c_{ij}^2}{p_i p_j\|\sigma_i-\sigma_j\|_{\mathrm F}^2}
 \le\frac{\mu}{M}=\frac{38}{65}.
\]
In the order $(12,13,23)$ these ratios are $(7950/18109,0,0)$ for the first preparation and $(35775/126763,159/658,75/329)$ for each of the other two. The largest ratio, $7950/18109$, is below $38/65$.

Multiply the single-outcome bound by its probability $sp$ and sum over a complete rank-one POVM. Completeness gives $\sum_x s_x t_{i,x}=1$ for each $i$, so the average conditional entropy is at least $\sum_i p_i S(\sigma_i)$. The level measurement attains this value. Refining a higher-rank effect into rank-one effects can only lower the average conditional entropy by concavity, which proves optimality over arbitrary POVMs.

The one-sided entropic discord equals $S(\rho_A)-S(\rho)$ plus this minimum. Since the three $p_i$ are distinct, each level spans a complete eigenspace of $\rho_A$. The dephased state $\mathcal D_A\rho$ has blocks $p_i\sigma_i$ and hence entropy $S(\rho_A)+\sum_i p_i S(\sigma_i)$, where $S(\rho_A)=-\sum_i p_i\ln p_i$. It follows that $D_A^{\rm opt}=S(\mathcal D_A\rho)-S(\rho)$. Each preparation shifts two eigenvalues of the common dephased state from $\lambda,\lambda$ to $\lambda+\epsilon,\lambda-\epsilon$. Thus all three have
\[
 D_A^{\rm opt}=C_{\rm spec}=(\lambda+\epsilon)\ln\frac{\lambda+\epsilon}{\lambda}
                  +(\lambda-\epsilon)\ln\frac{\lambda-\epsilon}{\lambda}
                  =0.00385354264450\ldots\ \text{nats}.
\]
\phantomsection\label{nav:sm-end}

\end{document}